\documentclass[fleqn,usenatbib]{mnras}

\usepackage{fix-cm}      
\usepackage{newtxtext,newtxmath}
\usepackage{bm}           

\usepackage{amsmath} 
\usepackage{multirow}
\usepackage{adjustbox}
\usepackage{float}
\usepackage{caption}
\usepackage{subcaption}
\usepackage{array}
\usepackage{makecell}   
\usepackage[T1]{fontenc}
\usepackage{graphicx}		
\usepackage{booktabs}
\usepackage{hyperref}
\usepackage[nameinlink]{cleveref}
\usepackage{orcidlink}
\usepackage{CJKutf8}
\usepackage[normalem]{ulem}
\usepackage{longtable, supertabular, afterpage}
\usepackage{pdflscape}

\newcommand{\kepler}{{\em Kepler\/}}

\newcommand{\tess}{{\em TESS\/}}
\newcommand{\gaia}{{\em Gaia\/}}
\newcommand{\echelle}{\'{e}chelle}

\newcommand{\AC}[1]{{{\textcolor{black}{#1}}}}

\crefname{equation}{equation}{equations}

\newcommand{\eqnref}[1]{%
  \textup{equation~(\ref{#1})}%
}
\newcommand{\figref}[1]{%
  \textup{Fig.~\ref{#1}}%
}
\newcommand{\tabref}[1]{%
  \textup{Table~\ref{#1}}%
}
\newcommand{\secref}[1]{%
  \textup{Section~\ref{#1}}%
}

\newcommand{\upsand}{$\upsilon$\,And}
\newcommand{\gamtau}{$\gamma$\,Tau}

\newcommand{\epstau}{$\epsilon$\,Tau}

\newcommand{\delboo}{$\delta$\,Boo}

\newcommand{\muher}{$\mu$\,Her}
\newcommand{\etaser}{$\eta$\,Ser}
\newcommand{\betaql}{$\beta$\,Aql}
\newcommand{\etacep}{$\eta$\,Cep}
\newcommand{\mupeg}{$\mu$\,Peg}
\newcommand{\muleo}{$\mu$\,Leo}
\newcommand{\lmi}{46\,LMi}

\newcommand{\etaher}{$\eta$\,Her}
\newcommand{\kapcyg}{$\kappa$\,Cyg}
\newcommand{\betboo}{$\beta$\,Boo}

\newcommand{\xiher}{$\xi$\,Her}

\defcitealias{Huber2012}{H12}
\defcitealias{Baines2014}{B14}

\title[Limb darkening with CHARA]{Limb Darkening of 18 \tess{} Solar-like Oscillators with CHARA Interferometry}

\newcommand{\CNnames}[1]{{\begin{CJK}{UTF8}{gbsn}(#1)\end{CJK}}}

\author[Chowhan et al.]{Arnab Chowhan\orcidlink{0009-0006-5394-8331}$^{1}$\thanks{E-mail: acho0151@uni.sydney.edu.au},
Timothy R. Bedding\orcidlink{0000-0001-5222-4661}$^{1}$,
Daniel Huber\orcidlink{0000-0001-8832-4488}$^{2}$,
Narsireddy Anugu\orcidlink{0000-0002-2208-6541}$^{3}$, 
Timothy R. White\orcidlink{0000-0002-6980-3392}$^{4}$, \and
J. M. Joel Ong \CNnames{王加冕}\orcidlink{0000-0001-7664-648X}$^{1,2}$
\\
$^{1}$Sydney Institute for Astronomy, School of Physics, University of Sydney,
Sydney, NSW 2006, Australia\\
$^{2}$Institute for Astronomy, University of Hawai‘i,
2680 Woodlawn Drive, Honolulu, HI 96822, USA\\
$^{3}$The CHARA Array of Georgia State University, Mount Wilson Observatory, Mount Wilson, CA 91023, USA\\
$^{4}$Sydney Informatics Hub, Core Research Facilities, University of Sydney, NSW 2006, Australia
}

\date{Accepted 2026 December 16. Received 2026 December 15; in original form 2026 October 30}

\pubyear{\the\year{}}

\begin{document}
\label{firstpage}
\pagerange{\pageref{firstpage}--\pageref{lastpage}}
\maketitle

\begin{abstract}
Limb darkening (LD) describes the centre-to-limb variation of the intensity across a stellar disc. It is important when measuring stellar angular diameters and for exoplanet transits and is generally inferred from atmospheric models. However, there are several reports that model predictions disagree with observations. Using PAVO at the CHARA Array, we measure visibilities beyond the first null for 18 \tess{} solar-like oscillators, constraining the LD and angular diameters independently of atmospheric models. We find that 3D STAGGER models systematically predict stronger LD than observed in both the $R$ and $I$ bands, with the largest discrepancy occurring for red giants around $T_{\rm eff}\sim5000$~K. Adopting the model LD coefficients would increase the inferred angular diameters by $1.10\pm0.15$ per cent on average. We propose an empirical correction to the modelled LD coefficients using results from our analysis and previous transit studies. Applying this correction brings the interferometric radius of the benchmark K dwarf HD~219134 into agreement with published asteroseismic estimates. We also combine our interferometric angular diameters with broadband photometry to determine bolometric fluxes and effective temperatures, finding agreement with spectroscopic values to within $1\sigma$. We use $\nu_{\rm max}$ from \tess{} light curves to obtain precise $\log g$ for all 18 stars, agreeing with spectroscopic values to within $0.25$~dex. For eight stars with measurable $\Delta\nu$, the interferometric and asteroseismic scaling radii agree to within $\sim3$ per cent. Finally, we roughly quadruple the sample of giant stars with interferometric measurements to validate the $V-K$ colour-temperature scale used in APOKASC-3 and calibrate a $V-K$ surface-brightness--colour relation from the interferometric angular diameters. 
\end{abstract}




\section{Introduction}






As we look closer to the edge of a stellar disc, the emergent line-of-sight grows more oblique, sampling progressively higher and cooler layers of the stellar atmosphere. This results in a monotonic decrease in brightness from the centre of a stellar disc to its edge (limb), a phenomenon known as limb-darkening (LD). LD is a fundamental consideration whenever the intensity profile of a stellar disc affects observable quantities, including interferometric angular diameters \citep[e.g.,][]{HanburyBrown1974}, transiting exoplanet and eclipsing-binary light curves \citep[e.g.,][]{Charbonneau2000,Claret2022,Maxted2023}, and the disc-integrated visibility of stellar oscillation modes \citep[e.g.,][]{Dziembowski1977}. Despite its ubiquity, LD can only be measured directly from spatially resolved photometry for the Sun \citep[e.g.,][]{Pierce1977a,Pierce1977b,Neckel1994}. Therefore, LD is commonly incorporated into stellar models with analytic laws of varying complexity, with the choice of parameterization itself being a non-trivial source of systematic differences between studies \citep[e.g.,][]{Southworth2008,Espinoza2015,Sing2026}.

State-of-the-art 3D radiative-hydrodynamic simulations are tested against the solar centre-to-limb intensity variation (CLV) and provide a good description of it \citep{Pereira2013}. However, for other stars, the photosphere cannot be spatially resolved in the same manner. Instead, the LD coefficients are typically inferred from model atmospheres, including 1D LTE models such as ATLAS \citep{Kurucz1979} and MARCS \citep{Gustafsson2008}, PHOENIX extending to cool dwarfs \citep{Allard2011}, and 3D radiative-hydrodynamic simulations such as CO5BOLD \citep{Freytag2012} and STAGGER \citep{Magic2013, Magic2015}. Predictions can differ substantially between atmosphere models and LD parameterizations, even for nominally identical stellar parameters \citep[e.g.,][]{Espinoza2016}. These differences are particularly relevant for evolved stars, where convection and surface granulation become increasingly important and are not homogeneously represented by all modelling approaches \citep[e.g.,][]{Chiavassa2010}.

LD has been constrained observationally using transits, eclipsing binaries, and microlensing events, where the geometry of the observation samples different regions of the stellar disc \citep[e.g.,][]{Southworth2007,Fitzpatrick2025}. Interestingly, several exoplanet transit studies have inferred LD different from model predictions \citep[e.g.,][]{Howarth2011, Patel2022, Maxted2023, Kostogryz2024, Verma2024, Sing2026}. Long-baseline optical interferometry provides a complementary approach by measuring the Fourier transform of the stellar intensity distribution. LD is directly accessible from high spatial frequency visibility measurements beyond the first null \citep[e.g.,][]{Wittkowski2001,Aufdenberg2005,Bigot2006,Merand2010}. Even with high spatial frequency interferometry, models have been shown to predict LD different from what is observed \citep[e.g.,][]{Kervella2017,Chowhan2026,Anugu2026}.

An accurate characterization of LD is essential for precise interferometric angular diameters. Combined with the bolometric flux from the broadband spectral energy distribution, the angular diameter provides an effective temperature ($T_{\rm eff}$) via the Stefan--Boltzmann relation \citep{vanBelle1999}, independent of spectroscopic line analysis. This is useful because spectroscopic $T_{\rm eff}$ scales are known to differ systematically between pipelines and methods \citep{Hinkel2016}, and it also allows a direct test of colour-$T_{\rm eff}$ relations \citep[e.g.,][]{gonzalez_hernandez_new_2009,Casagrande2021}. Accurate angular diameters from interferometry also allow us to calibrate surface-brightness--colour relations \citep[e.g.,][]{Kervella2004,Boyajian2014,piet2019}, which can then be used to estimate angular diameters only from broadband photometry for stars too faint or small for direct interferometric measurements. Finally, combined with the \gaia{} parallax ($\varpi$) \citep{Gaia2022}, the interferometric angular diameter yields a physical stellar radius.

An accurate interferometric radius provides an independent benchmark for asteroseismology. The power spectra of solar-like oscillators yield the frequency of maximum oscillation power, $\nu_{\rm max}$, and the large frequency separation, $\Delta\nu$, related through the standard asteroseismic scaling relations to stellar surface gravity and mean density, respectively \citep{Brown1991,Kjeldsen1995,Hekker2020}. These relations are known to require corrections associated with evolutionary state and metallicity \citep{Stello2008,Sharma2016,Li2023}, but the resulting seismic radius remains an indirect estimate rather than a direct measurement. Therefore, it is essential to test such indirect inferences, and the physical assumptions underlying them, against radii derived purely from angular diameters and parallaxes. In this paper, we target 18 solar-like oscillators observed by \tess{} \citep{Ricker2015} for exactly this comparison. Using the PAVO beam combiner at the CHARA Array, we measure their wavelength-dependent visibility profiles beyond the first null. Unlike previous combined analyses \citep[e.g.,][]{Huber2012,White2013,Baines2014}, we constrain LD and angular diameter directly from the data rather than adopting atmosphere-model LD coefficients.

\section{Observations and Analysis}
\label{sec:obs}

\subsection{Sample Selection}
\label{sec:target_sample}

\begin{table*}
    \centering
    \renewcommand{\arraystretch}{1.2} 
    \setlength{\tabcolsep}{8pt} 
    \begin{tabular}{c c c c c c c c}
        \hline
        Common Name & TIC & $T_{\rm eff}/K$ & log $g$ & [Fe/H] & $\varpi$/mas & $L/$L$_\odot$\\
        \hline
109 Her & 342319296 & 4469 & 2.56 & $-0.05$ & 26.96(10) & $51.52(232)$ \\
$\mu$ Leo & 82204610 & 4660 & 2.37 & 0.27 & 26.10(20) & $38.62(159)$ \\
46 LMi & 85321185 & 4698 & 2.89 & $-0.13$ & 32.92(18) & $35.67(175)$ \\
$\delta$ Boo & 16270265 & 4843 & 2.54 & $-0.35$ & 27.07(13) & $56.87(223)^{*}$ \\
$\epsilon$ Tau & 17554529 & 4916 & 2.69 & 0.14 & 22.37(17) & $80.32(321)^{*}$\\
$\eta$ Ser & 168775356 & 4917 & 3.05 & $-0.20$ & 52.44(20) & $18.91(79)^{*}$\\
$\delta$ Tau & 435926868 & 4943 & 2.71 & 0.09 & 20.31(23) & $88.57(357)$ \\
$\gamma$ Tau & 435911332 & 4952 & 2.71 & 0.10 & 21.66(18) & $70.51(285)$ \\
$\eta$ Cep & 372682437 & 4971 & 3.40 &$ -0.13$ & 69.60(13) & $9.26(32)^{**}$\\
$\eta$ Her & 57192070 & 4980 & 2.75 & $-0.18$ & 29.26(14) & $48.25(189)^{*}$\\
$\kappa$ Cyg & 299214508 & 4989 & 2.98 & 0.06 & 26.49(11) & $43.20(201)$ \\
$\theta$ Tau & 245792850 & 4999 & 2.91 & 0.10 & 24.77(44) & $65.60(266)$ \\
$\mu$ Peg & 44155570 & 5021 & 2.82 & $-0.03$ & 28.93(19) & $50.38(203)$ \\
$\beta$ Boo & 262880505 & 5022 & 2.65 & 0.04 & 13.88(13) & $158.65(678)$ \\
$\xi$ Her & 158752691 & 5058 & 2.86 & 0.00 & 23.85(11) & $52.22(237)$ \\
$\beta$ Aql & 375621179 & 5163 & 3.64 & $-0.16$ & 73.52(14) & $5.89(26)$ \\
$\mu$ Her & 460067868 & 5513 & 3.97 & 0.25 & $120.07(9)^{***}$ & $3.05(16)$ \\
$\upsilon$ And & 189576919 & 6154 & 4.17 & 0.08 & 74.19(21) & $3.35(33)$ \\
        \hline
    \end{tabular}
    
    {\footnotesize
 $^{*}$ from CELESTA \citep{Chandler2016}, $^{**}$ from Extended \textit{HIPPARCOS} (XHIP; \citealt{Anderson2013}), $^{***}$ from \citealt{Marcussen2026}
}
\caption{Fundamental properties of the target stars from available literature (sorted by increasing $T_{\rm eff}$). The spectroscopic parameters ($T_{\rm eff}, \log g$, [Fe/H]) are taken from \citet{Soubiran2022}.
The parallaxes ($\varpi$) are from \citet{Gaia2022}. The luminosities ($L$) are adopted from the TESS Input Catalog (TIC; \citealt{Strassun2019}) when available. We have adopted nominal uncertainties of 100~K, 0.08 dex, and 0.07 dex on $T_{\rm eff}, \log g$, and [Fe/H]. }
    \label{tab:target_sample}
\end{table*}

\begin{figure*}
    \includegraphics[width=\textwidth]{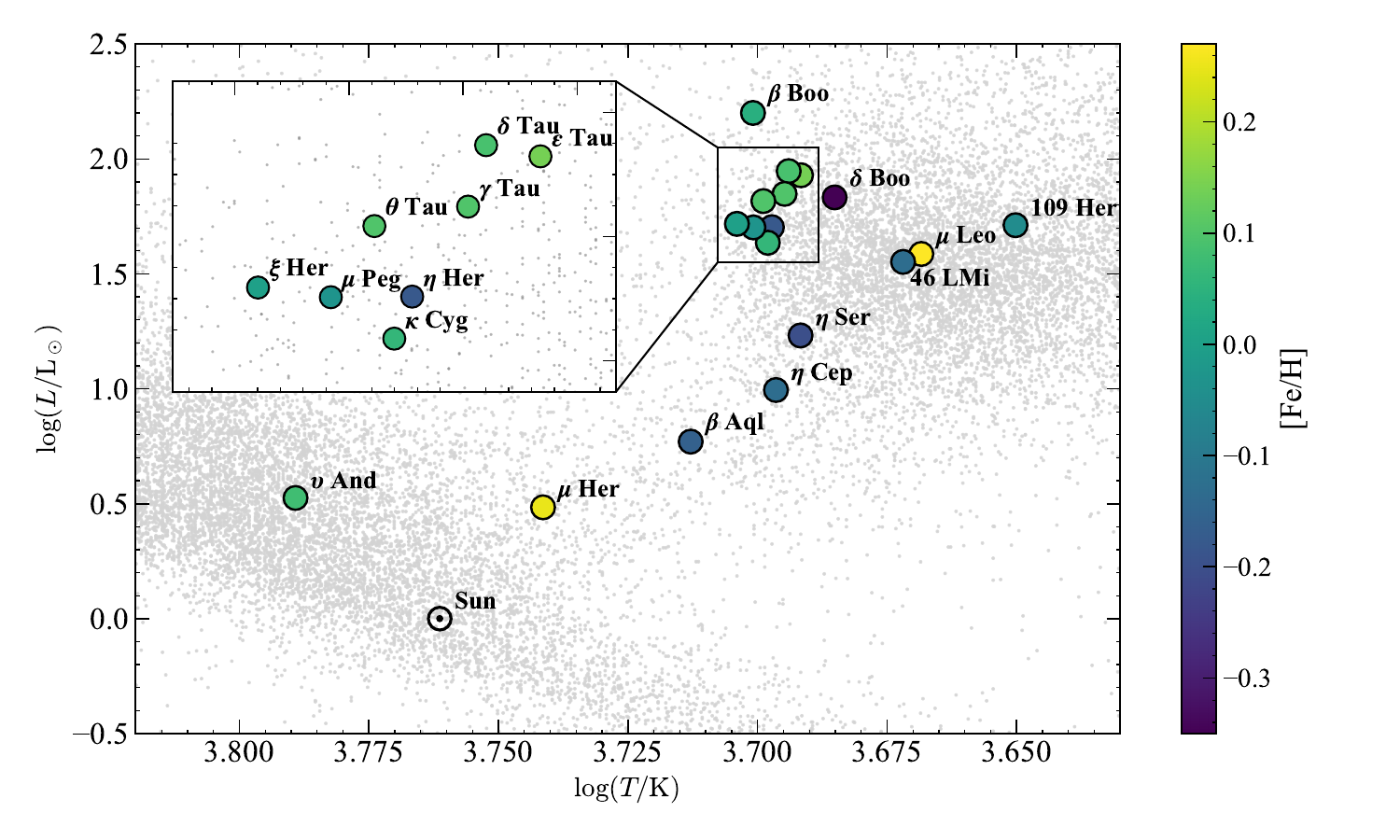}
    \caption{The HR diagram of our target sample, colour-coded by their metallicity, with \textit{HIPPARCOS} stars in the background.}
    \label{fig:hrd}
\end{figure*}

Our primary selection criterion was the ability to sufficiently resolve the stellar disc to constrain LD with PAVO. While angular diameters can be measured precisely from visibility measurements within the first lobe, the CLV information is primarily encoded at higher spatial frequencies. We therefore selected bright stars with sufficiently large angular diameters to obtain high-fidelity visibility measurements beyond the first null. The resulting sample comprises 15 red giants, two subgiants, and one main-sequence star. 

The positions of our targets in the Hertzsprung--Russell diagram are shown in \figref{fig:hrd}. The stars span a range in spectroscopic parameters, with $T_{\rm eff}$ from 4469~K to 6154~K, $\log g$ from 2.37 to 4.17, and $[\mathrm{Fe/H}]$ from $-0.35$ to 0.27. The spectroscopic values of the targets from the PASTEL catalogue \citep{Soubiran2022} are presented in ~\tabref{tab:target_sample}. We have taken conservative uncertainties of 100~K for $T_{\rm eff}$, 0.07~dex for [Fe/H] and 0.08~dex for $\log g$, consistent with typical spectroscopic analyses \citep{bruntt2010, Tayar2022}. We also list the Gaia parallax for each target \citep{Gaia2022}. We have taken the luminosities from the \tess{} Input Catalog (TIC; \citealt{Strassun2019}), where available. For targets lacking a TIC luminosity, we adopted luminosities from the CELESTA catalogue \citep{Chandler2016}, which are based on observed optical and infrared fluxes. Where neither was available, we used the luminosities from the Extended \textit{HIPPARCOS} Compilation (XHIP; \citealt{Anderson2013}). 


\subsection{Interferometry}
\label{sec:obs-interf}

We analysed interferometric observations obtained for 18 stars made with the Precision Astronomical Visible Observations (PAVO; \citealt{Ireland2008}) beam combiner at the Center for High Angular Resolution Astronomy (CHARA; \citealt{Brummelaar2005}) Array on Mount Wilson, California. PAVO is a pupil-plane beam combiner operating at visible wavelengths ($630$--$880$~nm), with the light spectrally dispersed into 38 independent wavelength channels. The six 1-m telescopes of the CHARA Array provide baselines of up to 330~m, enabling high-angular-resolution observations. 

The targets were observed over multiple nights with PAVO in two-telescope mode, using baseline configurations that sampled the stellar visibility curves both within and beyond the first null. Since accurate calibration of the interferometric transfer function is essential for reliable visibility measurements, we bracketed our target observations with calibrator observations immediately before and after. We selected bright early-type stars close to the target object on the sky as calibrators. We chose them to have angular diameters too small to be resolved by PAVO. \AC{We estimated the angular diameters of these calibrators using the empirical $V - K$ surface-brightness relation from \citet{Boyajian2014}. For the calibrators with $V-K<-0.15$, outside of the validation region of \citet{Boyajian2014}, we used the relation from \cite{Challouf2014}.} We assumed a $5$ per cent uncertainty on these diameter estimates and propagated this uncertainty through the visibility calibration. The observing log, including telescope configurations and calibrator stars, can be found at \href{https://doi.org/10.5281/zenodo.23657577}{https://doi.org/10.5281/zenodo.23657577}. The full list of calibrators with their colours and estimated angular diameters is provided in \tabref{tab:calibrator_stars}. 

Following \citet{Karovicova2022a}, we used all 38 wavelength channels in our analysis and employed the PAVO data-reduction pipeline, which has been used for two-telescope visibility measurements \citep[e.g.,][]{Bazot2011, Huber2012, White2013, Maestro2013}. The resulting calibrated squared visibilities for each source are shown as a function of normalized spatial frequency, colour-coded by wavelength, in Appendix~\ref{sec:vis_ps}. 

The interferometric visibility is sensitive to the stellar CLV, but simultaneous inference of the angular diameter and the CLV is a partially degenerate problem. For instance, within the first null of the visibility curve, a limb-darkened stellar disc's visibility profile closely resembles that of a slightly smaller uniform disc (UD) \citep{HanburyBrown1974}. Measurements at higher spatial frequencies, beyond the first null, provide additional sensitivity to the CLV through the amplitude of the visibility sidelobes \citep[e.g.,][]{Kervella2017}. We therefore fitted the angular diameter and LD coefficients simultaneously to the visibility measurements extending into the first sidelobe.

We parameterized the CLV using the linear LD law, first introduced by \citet{Schwarzschild1906}. It is written as
\begin{equation}
\frac{I_\lambda(\mu)}{I_\lambda(1)}
= 1-u_\lambda(1-\mu),
\label{eq:limb_darkening_linear}
\end{equation}
where $\mu=\cos\gamma$, $\gamma$ is the angle between the line of sight and the normal to the stellar surface, and $u_\lambda$ is the linear LD coefficient at wavelength $\lambda$. The wide PAVO bandpass also requires that the wavelength dependence of the LD coefficients is accounted for. We fitted for the coefficients $u_R$ and $u_I$ at the $R$- and $I$-band reference wavelengths, and assumed a linear dependence of $u_\lambda$ on wavelength across the PAVO bandpass (see \figref{fig:linear} for reliability check). 

We do not intend to produce the detailed CLV of a stellar atmosphere using the linear LD prescription. Higher-order laws are known to provide a more accurate representation of model atmosphere intensity profiles \citep[e.g.,][]{Claret2000}. Instead, we use the linear law as a compact parameterization of the CLV information to which our visibility data extending up to the first sidelobe are sensitive \citep{Kervella2017}. This avoids introducing additional poorly constrained coefficients, while still capturing the CLV information present in our data. See Appendix \ref{sec:synthetic_test} for $\theta_{\rm LD}$ recovery tests using a linear formalism of LD.

The fringe visibility of a source is related to its corresponding intensity distribution via a Fourier transform (the van~Cittert--Zernike theorem; \citealt{Cittert1934}, \citealt{Zernike1938}). \citet{HanburyBrown1974} showed that taking a Fourier transform of \eqnref{eq:limb_darkening_linear} gives:
\begin{equation}
    \begin{aligned}
    V(x) =
    \dfrac{
    \begin{aligned}
    \left(1-u_\lambda\right)\frac{J_1(x)}{x}
    + u_\lambda(\pi/2)^{1/2}
    \frac{J_{3/2}(x)}{x^{3/2}}
    \end{aligned}
    }{
    \begin{aligned}
  \left(
            \dfrac{1-u_\lambda}{2}+\dfrac{u_\lambda}{3}\right)
    \end{aligned}
    }.
    \end{aligned}
    \label{eq:visibility_polynomial}
\end{equation}
Here, $x = \pi\theta_{\rm LD} \dfrac{B}{\lambda}$, with $B$ the projected baseline, $\theta_{\rm LD}$ the limb-darkened angular diameter, $\lambda$ the observing wavelength,  and $J_\nu(x)$ the ordinary Bessel function of the first kind. The quantity ${B}/{\lambda}$ is the spatial frequency. 

We estimated the parameter uncertainties using a scan-based bootstrap Monte Carlo procedure \citep{Tycner2010}, in which complete interferometric scans were randomly resampled and refitted to \eqnref{eq:visibility_polynomial}. Unlike formal uncertainties from a $\chi^2$ minimisation, this approach propagates the scatter between interferometric scans and calibration uncertainties into the fitted angular diameter and LD coefficients. The results are presented in \tabref{tab:interf_res}. See Appendix~\ref{sec:vis_ps} for the best-fitting visibility curves to the observations. We also present the angular diameters calculated using a power law to model the CLV profiles in Appendix~\ref{sec:power-law}. 

\begin{figure}
    \centering
    \includegraphics[width=\linewidth]{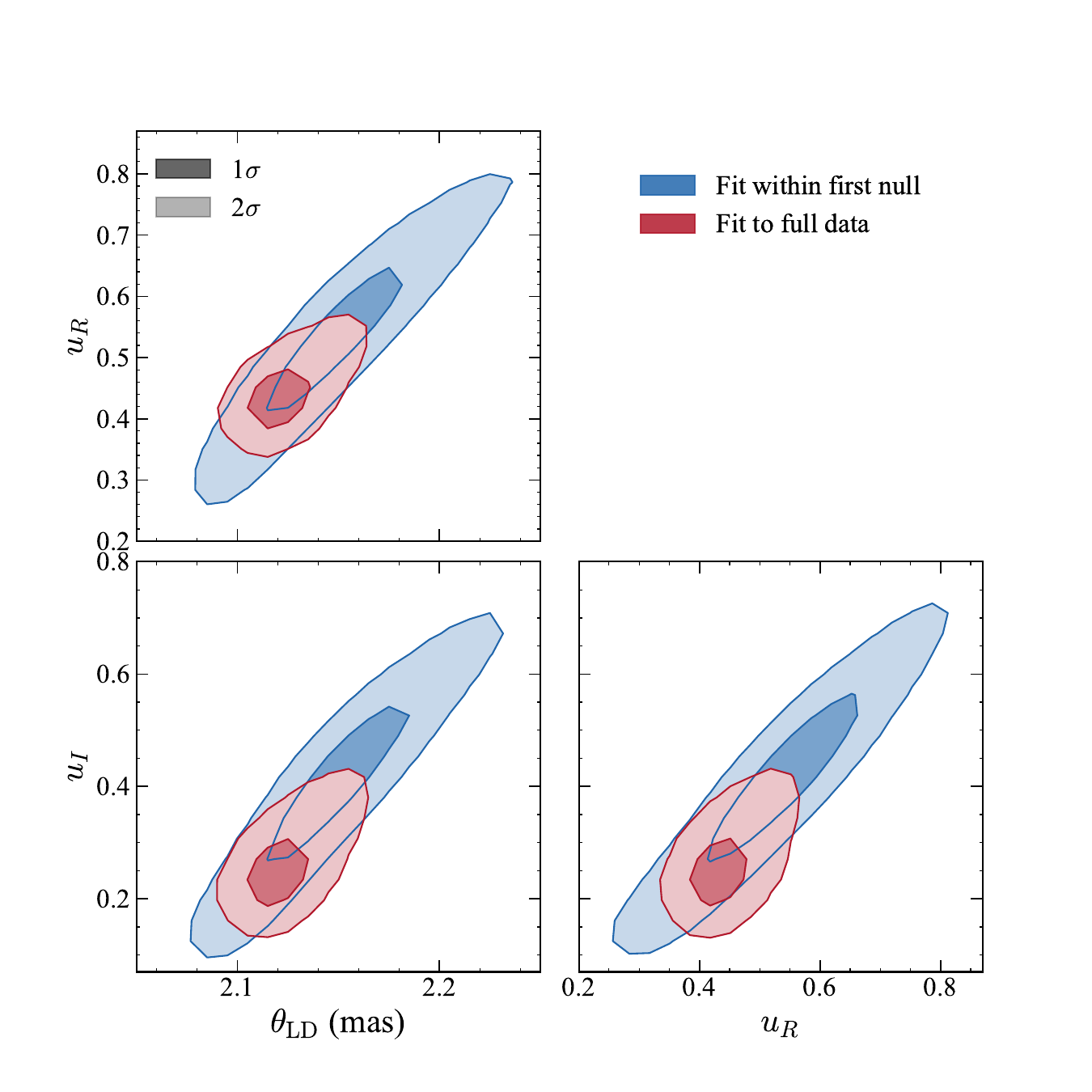}
    \caption{Joint bootstrap distributions of $\theta_{\rm LD}$, $u_R$ and $u_I$ for $\kappa$~Cyg, fitted using only visibilities within the first null (blue) and the full data set (red).}
    \label{fig:degeneracy}
\end{figure}

\AC{To illustrate how the visibilities beyond the first null constrain the CLV,
\figref{fig:degeneracy} shows the bootstrap distributions of $\theta_{\rm LD}$, $u_R$ and $u_I$ for $\kappa$~Cyg, fitted using only the visibilities within the first lobe (blue)
and using the full data set (red). With the first lobe alone, $\theta_{\rm LD}$ and the LD coefficients are almost perfectly correlated, and LD coefficients are poorly constrained. Including the sidelobe data reduces the uncertainties by a factor of $\sim2.5$. The degeneracy is therefore substantially lifted, and the remaining correlation is propagated into our bootstrap uncertainties.}

\begin{table*}
    \centering
    \renewcommand{\arraystretch}{1.2} 
    \setlength{\tabcolsep}{8pt} 
    \begin{tabular}{c c c c c c c c c}
        \hline
        Star & $u_R$ & $u_I$ & $\theta_{\rm LD}$/mas & $R/\rm R_\odot$ & $u_R^{\rm mod}$ & $u_I^{\rm mod}$ & $\theta_{\rm LD}^{\rm mod}$/mas & $R^{\rm mod}/\rm R_\odot$\\
\hline
109 Her & $0.62^{+0.03}_{-0.03}$ & $0.47^{+0.02}_{-0.02}$ & $2.945^{+0.010}_{-0.010}$ & $11.74^{+0.07}_{-0.06}$ & $0.61\pm0.03$ & $0.50\pm0.03$ & $2.945^{+0.009}_{-0.007}$ & $11.74^{+0.06}_{-0.06}$ \\
$\mu$ Leo & $0.58^{+0.03}_{-0.03}$ & $0.41^{+0.03}_{-0.02}$ & $2.719^{+0.010}_{-0.008}$ & $11.20^{+0.10}_{-0.10}$ & $0.61\pm0.03$ & $0.50\pm0.03$ & $2.735^{+0.006}_{-0.006}$ & $11.26^{+0.09}_{-0.09}$ \\
46 LMi & $0.45^{+0.04}_{-0.02}$ & $0.26^{+0.05}_{-0.03}$ & $2.482^{+0.014}_{-0.008}$ & $8.10^{+0.07}_{-0.06}$ & $0.63\pm0.02$ & $0.51\pm0.02$ & $2.547^{+0.008}_{-0.006}$ & $8.31^{+0.06}_{-0.05}$ \\
$\delta$ Boo & $0.52^{+0.03}_{-0.03}$ & $0.31^{+0.02}_{-0.02}$ & $2.689^{+0.011}_{-0.007}$ & $10.68^{+0.07}_{-0.06}$ & $0.53\pm0.04$ & $0.45\pm0.04$ & $2.721^{+0.012}_{-0.010}$ & $10.80^{+0.06}_{-0.05}$ \\
$\epsilon$ Tau & $0.42^{+0.08}_{-0.03}$ & $0.26^{+0.09}_{-0.03}$ & $2.488^{+0.029}_{-0.011}$ & $11.96^{+0.17}_{-0.11}$ & $0.53\pm0.04$ & $0.45\pm0.04$ & $2.532^{+0.010}_{-0.008}$ & $12.17^{+0.11}_{-0.11}$ \\
$\eta$ Ser & $0.41^{+0.11}_{-0.05}$ & $0.23^{+0.11}_{-0.04}$ & $2.830^{+0.035}_{-0.015}$ & $5.80^{+0.08}_{-0.04}$ & $0.53\pm0.04$ & $0.45\pm0.04$ & $2.882^{+0.007}_{-0.007}$ & $5.91^{+0.03}_{-0.03}$ \\
$\delta$ Tau & $0.43^{+0.06}_{-0.06}$ & $0.28^{+0.06}_{-0.05}$ & $2.202^{+0.018}_{-0.015}$ & $11.65^{+0.17}_{-0.16}$ & $0.53\pm0.04$ & $0.45\pm0.04$ & $2.235^{+0.008}_{-0.008}$ & $11.83^{+0.14}_{-0.14}$ \\
$\gamma$ Tau & $0.45^{+0.05}_{-0.03}$ & $0.28^{+0.07}_{-0.03}$ & $2.321^{+0.019}_{-0.011}$ & $11.51^{+0.14}_{-0.12}$ & $0.53\pm0.04$ & $0.45\pm0.04$ & $2.358^{+0.009}_{-0.008}$ & $11.70^{+0.11}_{-0.11}$ \\
$\eta$ Cep & $0.50^{+0.04}_{-0.03}$ & $0.37^{+0.04}_{-0.03}$ & $2.549^{+0.013}_{-0.007}$ & $3.94^{+0.03}_{-0.02}$ & $0.55\pm0.03$ & $0.46\pm0.03$ & $2.568^{+0.007}_{-0.007}$ & $3.97^{+0.02}_{-0.02}$ \\
$\eta$ Her & $0.45^{+0.05}_{-0.04}$ & $0.34^{+0.04}_{-0.04}$ & $2.456^{+0.013}_{-0.010}$ & $9.02^{+0.07}_{-0.06}$ & $0.53\pm0.04$ & $0.45\pm0.04$ & $2.480^{+0.006}_{-0.007}$ & $9.11^{+0.06}_{-0.06}$ \\
$\kappa$ Cyg & $0.43^{+0.05}_{-0.02}$ & $0.25^{+0.07}_{-0.03}$ & $2.121^{+0.016}_{-0.006}$ & $8.61^{+0.08}_{-0.06}$ & $0.53\pm0.04$ & $0.45\pm0.04$ & $2.159^{+0.007}_{-0.007}$ & $8.76^{+0.05}_{-0.05}$ \\
$\theta$ Tau & $0.49^{+0.08}_{-0.04}$ & $0.38^{+0.09}_{-0.07}$ & $2.067^{+0.028}_{-0.016}$ & $8.97^{+0.21}_{-0.18}$ & $0.53\pm0.04$ & $0.45\pm0.04$ & $2.081^{+0.014}_{-0.008}$ & $9.03^{+0.17}_{-0.17}$ \\
$\mu$ Peg & $0.49^{+0.03}_{-0.04}$ & $0.25^{+0.05}_{-0.02}$ & $2.407^{+0.013}_{-0.008}$ & $8.94^{+0.08}_{-0.07}$ & $0.53\pm0.04$ & $0.45\pm0.04$ & $2.446^{+0.009}_{-0.008}$ & $9.08^{+0.07}_{-0.07}$ \\
$\beta$ Boo & $0.49^{+0.04}_{-0.04}$ & $0.36^{+0.05}_{-0.05}$ & $2.449^{+0.014}_{-0.016}$ & $18.97^{+0.22}_{-0.23}$ & $0.53\pm0.04$ & $0.45\pm0.04$ & $2.468^{+0.010}_{-0.015}$ & $19.11^{+0.20}_{-0.22}$ \\
$\xi$ Her & $0.41^{+0.07}_{-0.03}$ & $0.36^{+0.06}_{-0.03}$ & $2.177^{+0.018}_{-0.007}$ & $9.81^{+0.10}_{-0.06}$ & $0.53\pm0.04$ & $0.45\pm0.04$ & $2.207^{+0.007}_{-0.007}$ & $9.94^{+0.06}_{-0.06}$ \\
$\beta$ Aql & $0.42^{+0.07}_{-0.04}$ & $0.33^{+0.07}_{-0.06}$ & $2.050^{+0.016}_{-0.008}$ & $3.00^{+0.03}_{-0.02}$ & $0.55\pm0.03$ & $0.46\pm0.03$ & $2.081^{+0.006}_{-0.005}$ & $3.04^{+0.02}_{-0.01}$ \\
$\mu$ Her & $0.40^{+0.07}_{-0.02}$ & $0.32^{+0.04}_{-0.03}$ & $1.924^{+0.012}_{-0.007}$ & $1.72^{+0.02}_{-0.01}$ & $0.47\pm0.03$ & $0.41\pm0.03$ & $1.939^{+0.004}_{-0.008}$ & $1.74^{+0.01}_{-0.01}$ \\
$\upsilon$ And & $0.44^{+0.08}_{-0.06}$ & $0.32^{+0.07}_{-0.08}$ & $1.090^{+0.011}_{-0.014}$ & $1.58^{+0.02}_{-0.03}$ & $0.40\pm0.01$ & $0.36\pm0.01$ & $1.088^{+0.003}_{-0.005}$ & $1.58^{+0.01}_{-0.01}$ \\
        \hline
    \end{tabular}
\caption{The linear LD coefficients ($u_R, u_I$), angular diameters ($\theta_{\rm LD}$) and radii ($R$)  of the stars from direct fits and the 3D STAGGER model (denoted by the superscript ``mod'').}
    \label{tab:interf_res}
\end{table*}

\subsection{Bolometric Fluxes}
\label{sec:obs-bolo}

\begin{table*}
    \centering
    \renewcommand{\arraystretch}{1.2} 
    \setlength{\tabcolsep}{8pt} 
    \begin{tabular}{c c c c c}
        \hline
        Star & $F_{\rm bol}(10^{-6}\,\mathrm{erg\,s^{-1}\,cm^{-2}} )$ & $L(\rm L_\odot)\,$ & $T_{\rm eff}\,(K)$ & $T_{\rm eff}^{\rm mod}\,(K)$ \\
\hline

109 Her & $1.14\pm0.05$ & $48.96\pm1.87$ & $4456^{+42}_{-42}$ & $4456^{+42}_{-42}$ \\
$\mu$ Leo & $1.14\pm0.05$ & $50.86\pm2.07$ & $4639^{+43}_{-42}$ & $4625^{+42}_{-42}$ \\
46 LMi & $1.11\pm0.05$ & $30.56\pm1.16$ & $4825^{+42}_{-44}$ & $4763^{+41}_{-42}$ \\
$\delta$ Boo & $1.40\pm0.07$ & $58.58\pm2.55$ & $4911^{+51}_{-52}$ & $4882^{+52}_{-52}$ \\
$\epsilon$ Tau & $1.25\pm0.05$ & $79.21\pm3.06$ & $4961^{+46}_{-53}$ & $4918^{+45}_{-45}$ \\
$\eta$ Ser & $1.69\pm0.06$ & $19.18\pm0.88$ & $5014^{+58}_{-65}$ & $4969^{+57}_{-57}$ \\
$\delta$ Tau & $1.01\pm0.05$ & $75.35\pm3.03$ & $5006^{+44}_{-46}$ & $4968^{+41}_{-41}$ \\
$\gamma$ Tau & $1.08\pm0.05$ & $73.06\pm2.76$ & $4949^{+44}_{-47}$ & $4910^{+43}_{-43}$ \\
$\eta$ Cep & $1.38\pm0.04$ & $8.90\pm0.25$ & $5024^{+50}_{-51}$ & $5005^{+50}_{-50}$ \\
$\eta$ Her & $1.30\pm0.05$ & $46.22\pm1.69$ & $5042^{+44}_{-45}$ & $5017^{+43}_{-43}$ \\
$\kappa$ Cyg & $0.95\pm0.05$ & $43.91\pm1.21$ & $5017^{+50}_{-54}$ & $4972^{+52}_{-52}$ \\
$\theta$ Tau & $0.92\pm0.04$ & $46.31\pm2.35$ & $5041^{+49}_{-57}$ & $5024^{+46}_{-48}$ \\
$\mu$ Peg & $1.26\pm0.05$ & $47.91\pm1.79$ & $5058^{+46}_{-47}$ & $5018^{+45}_{-46}$ \\
$\beta$ Boo & $1.28\pm0.06$ & $206.81\pm8.81$ & $5027^{+51}_{-50}$ & $5007^{+50}_{-49}$ \\
$\xi$ Her & $1.00\pm0.05$ & $57.47\pm2.08$ & $5022^{+47}_{-51}$ & $4987^{+46}_{-46}$ \\
$\beta$ Aql & $1.03\pm0.03$ & $5.95\pm0.23$ & $5207^{+51}_{-54}$ & $5168^{+50}_{-50}$ \\
$\mu$ Her & $1.18\pm0.04$ & $2.56\pm0.11$ & $5558^{+56}_{-58}$ & $5537^{+56}_{-55}$ \\
$\upsilon$ And & $0.59\pm0.03$ & $3.34\pm0.13$ & $6208^{+65}_{-60}$ & $6212^{+62}_{-61}$ \\
\hline

    \end{tabular}

\caption{Bolometric flux, luminosity and effective temperature of the sources. The values of $T_{\rm eff}^{\rm mod}$ were obtained using $\theta_{\rm LD}^{\rm mod}$ from \tabref{tab:interf_res}.}
    \label{tab:bol_res}
\end{table*}

\begin{figure}
    \centering
    \includegraphics[width=\linewidth]{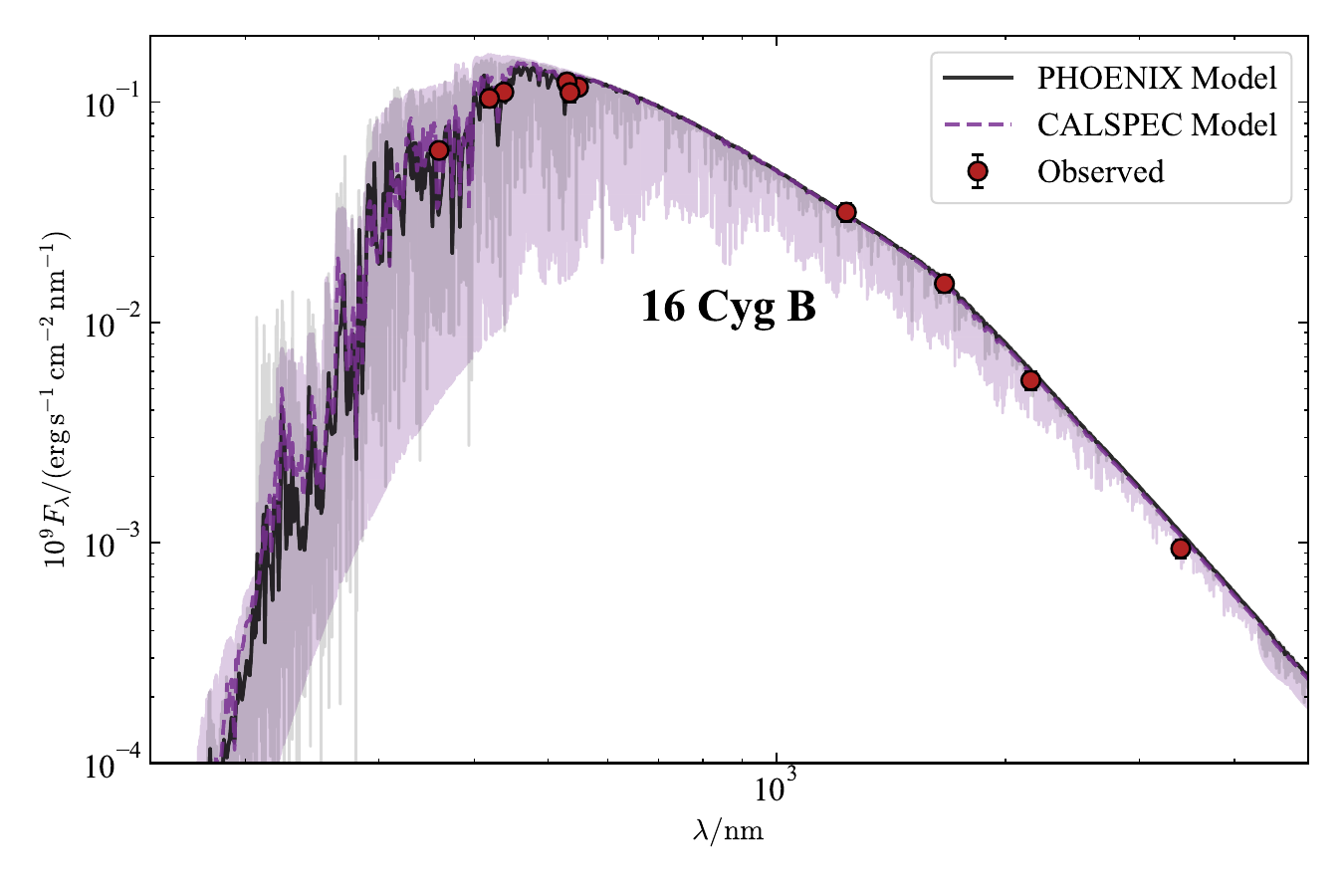}
    \caption{Validation test on $16~\rm Cyg~B$ for our method to fit SED. Observations are shown in red circles. The best-fit model using our method is shown in a black solid line, and the CALSPEC model is shown in a purple dashed line.}
    \label{fig:sed_validation}
\end{figure}

We determined the bolometric flux ($F_{\rm bol}$), luminosity ($L$), and effective temperature ($T_{\rm eff}$) of each target by fitting its spectral energy distribution (SED). We compiled broadband photometry from \citet{Ducati2002} for Johnson $UBVL$ photometry, \citet{ESA1997} for \textit{HIPPARCOS} and \textit{Tycho} photometry in $B_T, V_T, H_P$ bands, and \citet{Cutri2003} for \textit{2MASS} $JHK$ photometry. We omitted $RI$ photometry because these were consistently significant outliers, as previously noted by \citet{Baines2023}. To check any effect from saturation in \textit{2MASS}, we compared the $JHK$ magnitudes against the independent ground-based IR photometry compiled in the Catalog of Infrared Observations (CIO; \citealt{Gezari1999}) and found them consistent. \AC{Since CIO photometry is a mixed compilation from different photometric systems and epochs, with uneven filter coverage, we used these measurements solely as a consistency check rather than as an alternative source of photometry. We retained 2MASS photometry to ensure homogeneity across our sample.} We converted the observed magnitudes to absolute fluxes using the corresponding photometric zero-points from \citet{Bessell2012} and \citet{Cohen2003}. We fitted the observed SEDs using a grid of PHOENIX stellar atmosphere models \citep{Allard2011,Allard2012}, spanning a range of $T_{\rm eff},\ \log g,\ \rm{[Fe/H]}$ tuned to our sample (from \tabref{tab:target_sample}). For each atmospheric model, we obtained the synthetic photometry by integrating the model spectrum over the observed filter bandpasses. We modelled the interstellar extinction using the wavelength-dependent extinction law of \citet{Cardelli1989} with $R_V=3.1$ to create the extincted model spectrum with extinction values from the 3D dust maps of \citet{Green2019}. Then we fitted for the overall flux normalization factor to scale the model SED so as to match the observed photometry.

The PHOENIX spectra do not extend over the full wavelength range required to evaluate the total emergent flux. Following the approach adopted in previous studies \citep[e.g.,][]{Mann2013,Ruffle2015,Chowhan2026}, we extrapolated the model towards shorter wavelengths using the Wien approximation and towards longer wavelengths using the Rayleigh--Jeans Law. The de-reddened SED was then integrated numerically over wavelength using the trapezoidal rule to obtain the star's intrinsic bolometric flux. 

We estimated the uncertainty on $F_{\rm bol}$ using Monte Carlo resampling to account for the uncertainties from observed photometry and normalization. For each realization, we perturbed the observed photometric fluxes according to their Gaussian uncertainties, re-optimized the flux normalization while retaining the same best-fitting PHOENIX atmosphere, and recomputed the bolometric flux by integrating the resulting SED.

We performed a validation test of our method using reference spectra from CALSPEC for a few stars \AC{\citep[e.g.,][]{Bohlin2017, Meszaros2024}}. One example of a comparison between our best fit to the observed flux of $16~\rm Cyg~B$ and the model provided in CALSPEC is shown in \figref{fig:sed_validation}.

We computed the stellar luminosity using
\begin{equation}
L = 4\pi d^2 F_{\rm bol},
\end{equation}
 \noindent where the distance was obtained from the Gaia parallax assuming $d (\rm pc) = 1000/\varpi (\rm mas)$. Finally, we determined $T_{\rm eff}$ by combining the measured $\theta_{\rm LD}$ with $F_{\rm bol}$ through the Stefan--Boltzmann relation \citep{vanBelle1999},
\begin{equation}
T_{\rm eff}
=
\left(
\frac{4F_{\rm bol}}
{\sigma\theta_{\rm LD}^{2}}
\right)^{1/4},
\end{equation}
\noindent where $\sigma$ is the Stefan--Boltzmann constant. The derived values of $F_{\rm bol}$, $L$, and $T_{\rm eff}$ are listed in \tabref{tab:bol_res}.

\subsection{Asteroseismology}
\label{sec:obs-astero}

All our targets occupy regions of the H--R diagram where stars possess convective envelopes and are expected to exhibit solar-like oscillations. These oscillations are detected in the \textit{Transiting Exoplanet Survey Satellite} (\tess; \citealt{Ricker2015}) photometry of the targets, which we used for our asteroseismic analysis. As listed in Tables~\ref{tab:astero_params1} and ~\ref{tab:astero_params2}, \tess{} has observed our targets with a sampling cadence of 120~s for different numbers of sectors. We downloaded the Science Performance Operation Center (SPOC; \citealt{Jon2016}) light curves from the Mikulski Archive for Space Telescopes (MAST) using the \texttt{lightkurve} package \citep{LK2018}.

We computed the power spectral densities (PSDs) using the Lomb-Scargle method \citep{VanderPlas2018}, and normalized them following Parseval's theorem. From the resulting PSDs, we determined the global asteroseismic parameters: the frequency of maximum oscillation power ($\nu_{\max}$) and the large frequency separation ($\Delta\nu$). The frequency $\nu_{\max}$ scales approximately with the acoustic cut-off frequency \citep{Brown1991,Kjeldsen1995,Belkacem2011} and hence:
\begin{equation}
    \nu_{\max} \propto gT_{\rm eff}^{-0.5}.
    \label{eq:numax-nuac}
\end{equation}
 On the other hand, $\Delta\nu$, the average frequency spacing between consecutive acoustic modes of a given angular degree $\ell$, scales approximately with the mean stellar density \citep{Ulrich1986}: 
\begin{equation}
    \Delta\nu\propto\sqrt{M/R^3}.     
    \label{eq:dnu-density}
\end{equation}

Following \citet{Chowhan2026}, we modelled the PSD as the sum of white noise ($P_{w}$), two super-Lorentzian Harvey-like components for granulation, and a Gaussian envelope describing the oscillation power excess: 
\begin{equation}
P(\nu) = P_{w} + \sum_{i=1}^{2} \left[ \frac{a_i^2 / b_i}{1 + \left(\nu / b_i\right)^{4}} \right] + P_{g} \exp\left[-\frac{(\nu - \nu_{\rm max})^2}{2\sigma^2}\right].
\label{eq:background-model}
\end{equation}
Here, $a_i$ are the rms amplitudes of granulation components, and $b_i$ are their corresponding characteristic frequencies. The Gaussian term has height $P_g$, central frequency $\nu_{\rm max}$, and width $\sigma$. We inferred the model parameters using MCMC, incorporating a likelihood function corresponding to a $\chi^2$ distribution with 2 degrees of freedom \citep{Appourchaux1998}. We used $\nu_{\max}$ obtained from \texttt{pySYD} \citep{Chontos2022} as an initial estimate to define the prior range on $\nu_{\max}$ and adopted the final value from the posterior distribution of the Bayesian fit for each star. Our values agree quite well with those from \texttt{pySYD}, however with smaller uncertainties. See Appendix~\ref{sec:vis_ps} for the \tess{} power spectra and fitted background models along with $\nu_{\rm max}$.

We used \texttt{pySYD} to determine $\Delta\nu$ and verified that it was consistent with the observed mode pattern by visual inspection. We could successfully determine $\Delta\nu$ for 8 out of the 18 stars in our sample. See \figref{fig:echelles} for their \echelle{} diagrams. We compare our measurements with previously published $\Delta\nu$ values in \tabref{tab:astero_comp} and find agreement. The measured values of $\nu_{\rm max}$ and $\Delta\nu$ are presented in Tables~\ref{tab:astero_params1} and \ref{tab:astero_params2}.

\begin{table}
\centering
\renewcommand{\arraystretch}{1.2}
\setlength{\tabcolsep}{8pt}
\begin{tabular}{c c c c}
\hline
Star & $\Delta\nu / \mu{\rm Hz}$ & $\Delta\nu / \mu{\rm Hz}$ &  Data Source \\
& (This work) & \multicolumn{2}{c}{(From Literature)}   \\
\hline
\epstau & 5.07(8) & 5.00(1) & SONG + K2 \\
\gamtau & 5.72(8) & 5.56(17) & K2 \\
$\kappa$~Cyg & 7.42(4) & 7.42(4) & TESS \\
\etacep &  17.22(9) & 17.25(3) & TESS \\
\betaql &  27.21(11) & 27.3 & SONG + TESS\\
\muher &  64.08(16) & 64.2 & SONG + TESS\\
\upsand &  75.92(27) & 76.2(6) & TESS\\
\hline
\end{tabular}

\caption{Comparison of our $\Delta\nu$ values with published literature values. From top to bottom, the references are \citet{Arentoft2019,Pope2019,Chowhan2026,Zhou2025,Kjeldsen2025}; Kjeldsen et al., in prep; \citet{Lund2025}.}
    \label{tab:astero_comp}    
\end{table}

\begin{table*}
\centering
\renewcommand{\arraystretch}{1.2}
\setlength{\tabcolsep}{8pt}
\begin{tabular}{c c c c c c c c}
\hline
Star & TESS Sectors & $\nu_{\rm max} / \mu{\rm Hz}$ & $\log g$ &
$\Delta\nu / \mu{\rm Hz}$ & $f_{\Delta\nu}$ & $R/\rm R_\odot$ & $M/\rm M_\odot$ \\
& & & $(T_{\rm eff,\ interf}+\nu_{\rm max})$ & & & \multicolumn{2}{c}{$(T_{\rm eff,\ interf}+\nu_{\rm max}+\Delta\nu+f_{\Delta\nu})$} \\
\hline
\epstau & 43--44, 70--71 & $58.11(62)$ & 2.69(1) & 5.07(8) & 0.995(3) & $12.22(64)$ & $2.60(30)$  \\
\gamtau & 43--44, 70--71 & $67.87(63)$ & 2.75(1) & 5.72(8) & 0.994(3) & $11.20(52)$ & $2.55(25)$  \\
\mupeg & 56, 83 & $81.53(60)$ & 2.83(1) & 6.92(6) & 0.990(3) & $9.23(29)$ & $2.10(14)$  \\
$\kappa$~Cyg & 14--15, 26, 40, 53--56, 73--76, 80--83 & $90.22(27)$ & 2.87(1) & 7.42(4) & 0.993(2) & $8.90(18)$ & $2.15(9)$  \\

\etacep & 15--17, 24, 55--57, 75--77, 82--85 & $227.51(133)$ & 3.28(1) & 17.22(9) & 0.974(1) & $4.01(8)$ & $1.11(6)$ \\
\betaql & 54, 81 & $429.99(352)$ & 3.56(1) & 27.21(11) & 0.988(2) & $3.16(11)$ & $1.31(10)$  \\
\muher & 26, 52--53, 79--80 & $1199.95(128)$ & 4.02(1) & 64.08(16) & 1.001(2) & $1.70(5)$ & $1.10(7)$ \\
\upsand & 17, 58, 85 & $1472.68(104)$& 4.13(1) & 75.92(27) & 1.000(3) & $1.56(3)$ & $1.21(6)$  \\
\hline
\end{tabular}

\caption{Global asteroseismic parameters derived from \tess{} for the targets with both $\nu_{\rm max}$ and $\Delta\nu$ measurements, ordered by increasing $\nu_{\rm max}$. We used \eqnref{eq:numax-nuac} to determine $\log g$ and inverted the asteroseismic scaling relations to obtain $R$ and $M$ (following \citealt{Stello2009, Kallinger2010}). Since the top four have all been reported to be core-helium-burning stars (from top to bottom: \citealt{Sato2007}, \citealt{Bruijne2001}, \citealt{Puzeras2010}, and \citealt{Chowhan2026}), we used $f_{\Delta\nu}$ from \citet{Schimak2026}. We adopted $f_{\Delta\nu}$ suited for pre-RGB tip stars from \citet{Li2023} for the bottom four stars.}
    \label{tab:astero_params1}    
\end{table*}

\begin{table*}
\centering
\renewcommand{\arraystretch}{1.2}
\setlength{\tabcolsep}{8pt}
\begin{tabular}{c c c c c c c c}
\hline
Star & TESS Sectors & $\nu_{\rm max} / \mu{\rm Hz}$  & $\log g$ & $M/\rm M_\odot$\\
& & & $(T_{\rm eff,\ interf}+\nu_{\rm max})$ & $(T_{\rm eff,\ interf}+\nu_{\rm max}+R_{\rm interf})$ \\
\hline
109~Her & 26, 40, 53, 80 & $26.85(30)$ & $2.32(1)$ & 1.04(2)\\
\betboo & 23--24, 50, 77 & $30.10(116)$ & $2.40(2)$ & 3.27(15)\\
\muleo & 21, 45--46, 48 & $35.19(57)$  & $2.45(1)$ & 1.28(4)\\
\delboo & 50--51, 77--78 & $35.86(43)$ & $2.47(1)$ & 1.22(3)\\
\lmi & 49 & $59.49(177)$ & $2.68(2)$ & 1.16(4)\\
$\delta$ Tau & 43--44, 70--71 & $65.78(202)$ & $2.74(2)$ & 2.69(12)\\
\etaher & 24--25, 51--52, 78--79 & $76.61(90)$ & $2.80(1)$ & 1.89(4)\\
$\theta$ Tau & 43--44, 70--71 & $83.46(121)$ & $2.84(1)$ & 2.03(10)\\
\xiher & 26, 40, 52--53, 79--80 & $88.61(92)$  & $2.87(1)$ & 2.57(6)\\
\etaser & 80 & $115.44(209)$ & $2.98(1)$ & 1.17(4)\\

\hline
\end{tabular}

\caption{Measured values of $\nu_{\rm max}$ from \tess{} for targets without clear $\Delta\nu$ detection, sorted by increasing $\nu_{\rm max}$. Using $T_{\rm eff, interf}$ and $\nu_{\rm max}$, we obtained  $\log g$ from \eqnref{eq:numax-nuac} and determined $M$ by substituting $R_{\rm interf}$ from \tabref{tab:interf_res} in the same relation.}

    \label{tab:astero_params2}
    
\end{table*}

\section{Results}
\label{sec:res}

\subsection{Comparison of LD coefficients with 3D STAGGER model}

\subsubsection{Model predicts stronger LD than observed}
\label{sec:res-interf}
We compared our interferometric LD measurements with predictions from the STAGGER grid of 3D radiative-hydrodynamic stellar atmosphere models \citep{Magic2013,Magic2015}. Note that a four-term non-linear LD expression works best for the STAGGER CLV profiles \citep{Magic2015, Karovicova2022b}, whereas our interferometric fits use a linear law. Directly fitting a linear law to the model CLV profiles yields coefficients that depend strongly on the choice of $\mu$ points due to the non-linearity of the profiles. Moreover, the four non-linear coefficients are correlated, and hence, we cannot uniquely determine a linear coefficient by varying one term while fixing the others. Instead, we adopted the technique of equivalent linear coefficients suggested by \citet{Rains2020}, which maps the model CLV onto the interferometric visibilities and determines the coefficients from the visibility domain.

In this approach, for each STAGGER CLV we calculated its visibility function and determined the equivalent linear LD coefficient that reproduces the height of its second lobe. The resulting linear coefficient therefore summarizes the four-parameter model in terms of the visibilities to which our data are sensitive. This allows us to directly compare the model predictions with the linear coefficients determined from our interferometric analysis in \secref{sec:obs-interf}.

\begin{figure}
    \centering
    \includegraphics[width=\linewidth]{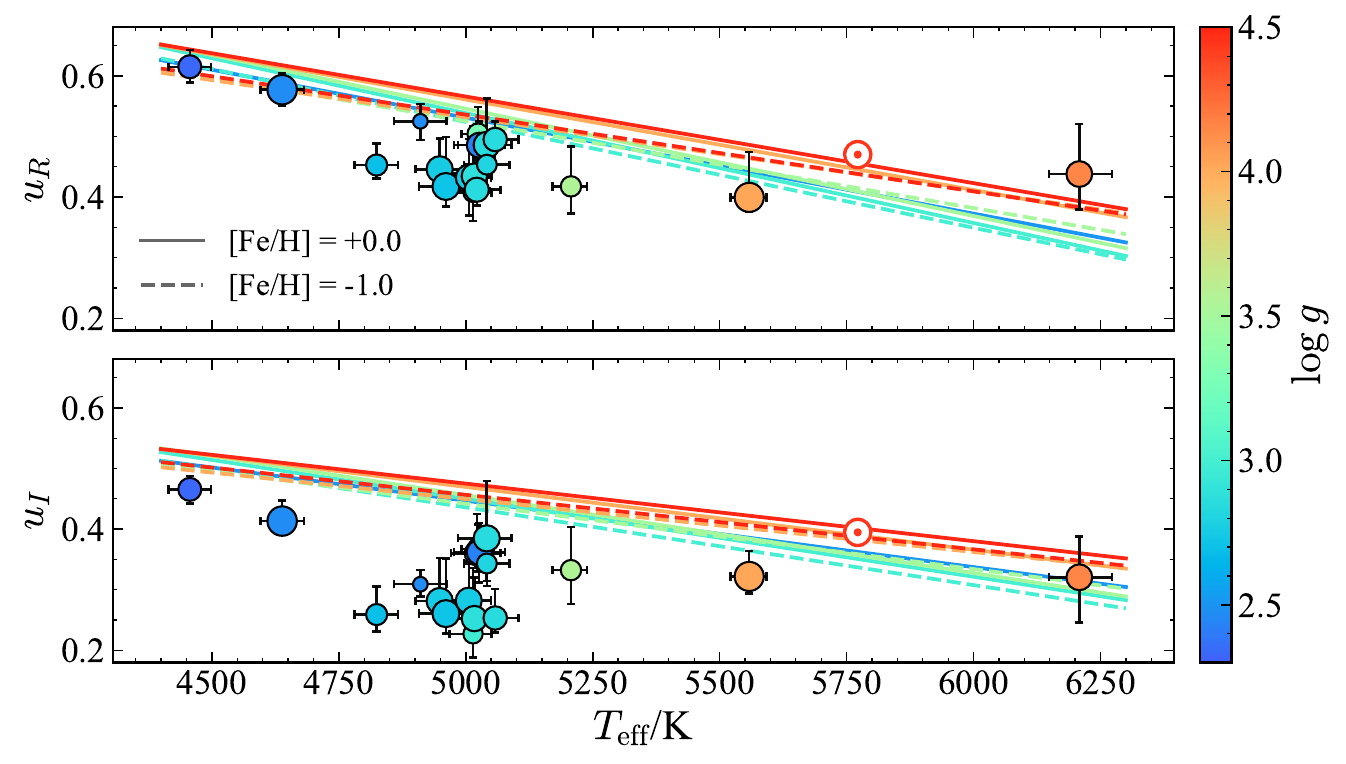}
    \caption{The LD coefficients in $R$ and $I$ bands against $T_{\rm eff}$. The modelled coefficients are shown in solid lines for [Fe/H] = 0 and in dashed lines for [Fe/H] = $-1$, colour-coded by $\log g$. Smaller points correspond to lower metallicities. The Sun is shown by a solar ($\odot$) symbol using observations from \citet{Neckel1994}.} 
    \label{fig:ld_mod_obs}
\end{figure}

We used the ExoTiC-LD package \citep{Grant2024} to obtain the STAGGER CLV corresponding to the spectroscopic parameters (from \tabref{tab:target_sample}) of each target. For each star, we calculated the four-parameter CLV and its corresponding equivalent linear coefficients in the $R$- and $I$-bands. In \figref{fig:ld_mod_obs}, we compare these linear coefficients ($u_R^{\rm mod},\ u_I^{\rm mod}$) with the observed coefficients ($u_R,\ u_I$ ) from our direct interferometric fits. We can see that the agreement is best at the cool and hot ends, but the models predict stronger LD than observed for the stars with $T_{\rm eff}$ near 5000~K. This discrepancy is present in both the $R$- and $I$-band coefficients. We also show the solar coefficients, determined from the observed CLV profiles of the Sun from \citet{Neckel1994}, and find good agreement with the models (as previously noted for 3D models by \citealt{Pereira2013,Magic2015,Karovicova2022a}).

A similar offset between observed and expected LD (in the same direction) has previously been noted in a few exoplanet transit studies \citep[e.g.,][]{Maxted2023, Kostogryz2024, Verma2024, Sing2026}. Interferometrically, \citet{Kervella2017} have found the same mismatch for $\alpha$~Cen A and B using the PIONIER beam combiner at VLTI, which operates in the $H$-band.  The absence of magnetic fields in the models has been suggested as the explanation for this discrepancy \citep[e.g.,][]{Kostogryz2024}. The idea is that magnetic pressure partly replaces gas pressure within magnetic flux tubes, lowering the gas density and hence opacity. This means the lines of sight near the limb will probe deeper, hotter layers in the star.

\begin{figure}
    \centering
    \includegraphics[width=1\linewidth]{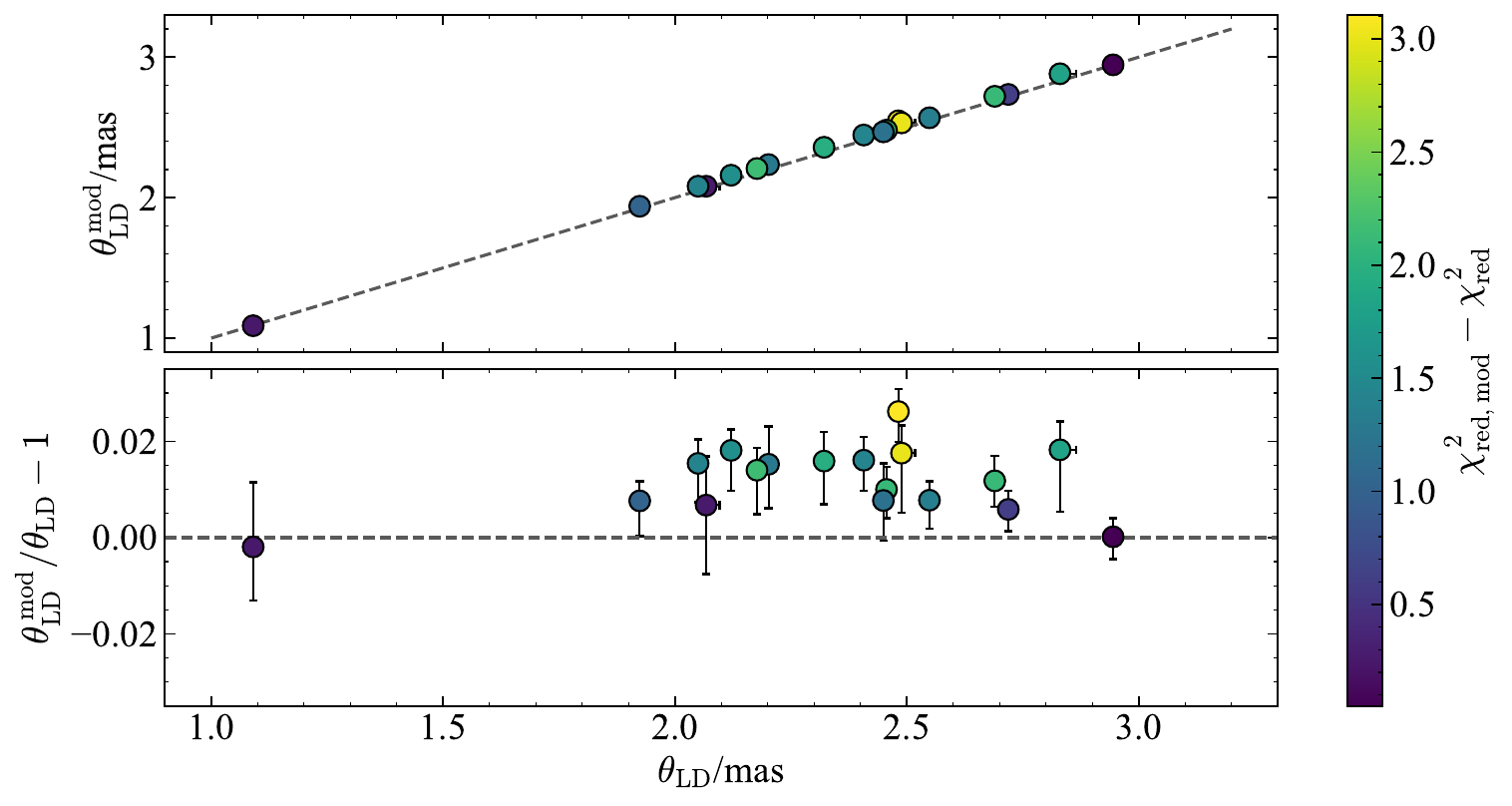}
    \caption{Comparison between observed $\theta_{\rm LD}$ and modelled $\theta_{\rm LD}^{\rm mod}$, colour-coded by the difference in $\chi^2$ between the two fits.}
    \label{fig:thetacomp}
\end{figure}

Our results seem to confirm the trend that models overpredict LD in the $T_{\rm eff}$ range 4800--5500~K. Recently, \citet{Anugu2026} performed an analysis of LD using MIRC-X $H$-band and MYSTIC $K$-band interferometry with CHARA. For their sample of 31 stars, they found that the models generally predict weaker LD than is observed in the $H$-band, with no significant discrepancy in the $K$-band. This is contrary to what we and the previous studies have reported. There is an overlap of 7 stars between our sample and theirs, and a comparison of these overlapping targets indicates that the difference between the two studies persists. The differences may partly reflect differences in calibration treatment and in the parameterization of LD.  In the analysis of \citet{Anugu2026}, a free visibility-scale factor, $V_0^2$, was fitted simultaneously with LD and $\theta_{\rm LD}$. Our analysis does not include such a correction since each target has been observed over multiple nights with multiple calibrators. In addition, they describe the CLV using a power-law prescription, while we adopt a linear LD law. \AC{We consider it unlikely that the small amount of degeneracy between $\theta_{\rm LD}$ and the LD coefficients in our analysis is responsible (see \figref{fig:degeneracy}). Furthermore, our recovery tests return the input $\theta_{\rm LD}$ without significant bias (see \tabref{tab:recovery_test}), and the fits with free LD give a lower $\chi^2$ than those with model LD for every star (see \figref{fig:thetacomp}).}

Finally, we fitted the observed visibilities using the model LD coefficients, leaving $\theta_{\rm LD}$ as the free parameter. The resulting model-constrained angular diameters are listed in \tabref{tab:interf_res} and compared with the directly-fitted angular diameters in \figref{fig:thetacomp}. The stars are colour-coded by the difference in $\chi^2$ between the two fits. In all cases, the direct fits yield a lower $\chi^2$. As expected, adopting the overpredicted LD from the models leads to $\theta_{\rm LD}^{\rm mod}$ being systematically larger than the directly measured $\theta_{\rm LD}$. We find a weighted-mean fractional offset of \(1.10\pm0.15\) per cent between them. The individual residuals, computed as \(\theta_{\rm LD}^{\rm mod}/\theta_{\rm LD}-1\), typically lie \(\sim2.2\sigma\) from zero. We conclude that wrong adoption of LD coefficients can propagate into angular diameter measurements at a level comparable to, or exceeding, the statistical precision achievable with interferometric observations beyond the first null of the visibility curve.

\subsubsection{Comparison with transit studies and an empirical correction}
\label{sec:transit}
\begin{figure}
    \centering
    \includegraphics[width=\linewidth]{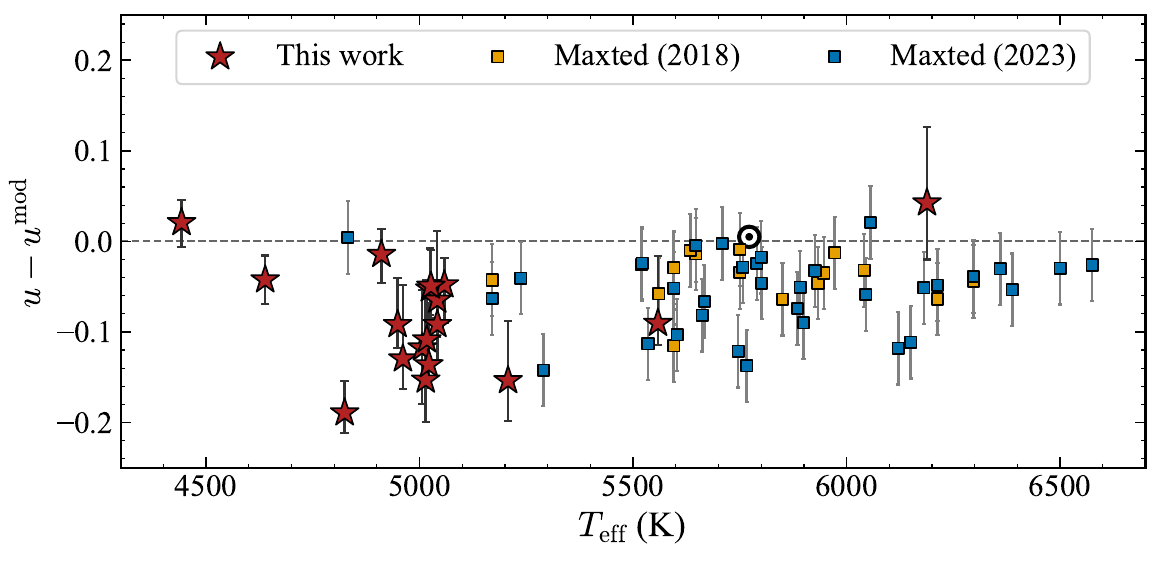}
        \caption{Difference between observed and model LD coefficients as a function of $T_{\rm eff}$. The red stars mark our sample, and the small orange and blue squares denote the sample of previous \tess{} and \kepler{} transit studies by \citet{Maxted2018,Maxted2023}. The Sun is marked with a black $\odot$ symbol.}

    \label{fig:transit}
\end{figure}

Previous exoplanet transit studies using \tess{} and \kepler{} have reported that the atmospheric models provide an inaccurate description of the stellar CLV. Since their instrumental bandpasses are similar to that of PAVO (see fig. 1 of \citealt{Placek2016}), we compared our results with the observed CLV profiles reported by \citet{Maxted2018} and \citet{Maxted2023}.We did not use $R$ and $I$ bands separately here because the transit studies do not provide band-specific CLV profiles.

For each of their observed CLV profiles, we calculated the corresponding visibility function and determined the equivalent linear LD coefficient ($u$) by matching the second-lobe peak. We applied the same procedure to the STAGGER model CLVs (see \secref{sec:res-interf}), integrating over the full bandpass of each instrument to obtain the corresponding model LD coefficient ($u^{\rm mod}$). Figure~\ref{fig:transit} shows the difference, $u-u^{\rm mod}$, as a function of $T_{\rm eff}$. We can see that most of the points lie below zero, suggesting weaker LD from the observations compared to the models. The weighted mean offset is given by
\begin{equation}
\langle u-u^{\rm mod}\rangle=-0.06(1).  
\label{eq:transit-corr}
\end{equation}

We also analysed the stars from \citet{Patel2022} but found a lot more scatter and higher uncertainties. Hence, we do not include them in our current analysis. It would be good to perform an equivalent analysis for published \textit{JWST} transit studies \citep[e.g.,][]{Sing2026}; however, we could not retrieve all the required information for these targets. We note that a larger sample with precise LD measurements from transit and interferometric studies would help establish whether the offset correlates with stellar parameters and thereby provide insight into the limitations of current models.





\subsubsection{Applying an empirical correction to the K-dwarf HD~219134}
\label{sec:solution_interf}

 For stars whose visibility measurements do not extend beyond the first null, the inferred angular diameter relies strongly on the adopted atmospheric model LD. Our comparison above shows that there is a clear discrepancy in equivalent linear LD coefficients between STAGGER model predictions and observations. We investigate whether the observed discrepancy can be used to correct the model LD and reduce the resulting bias in interferometric radii.


We illustrate the effect of this correction using the benchmark K dwarf HD~219134. For this star, \citet{Li2025_kdwarf} found an asteroseismically modelled radius of $R=0.748(9)\ \rm R_\odot$, which was $4.3$ per cent ($2.8\sigma$) smaller than the interferometric radius from \citet{Huber2016}.\footnote{this discrepancy in K dwarfs is sometimes, rather misleadingly, called `radius inflation'} That interferometric analysis was done using PAVO, adopting the single mean linear LD coefficient of $u=0.67(5)$ across the whole PAVO bandpass, as modelled by \citet{Claret2011}. The PAVO data for this star extend to the first null but not beyond, which is why it was not included in our sample.

We have re-analysed the PAVO data for HD~219134 in two ways. First, we used the uncorrected model equivalent linear LD coefficient, $u^{\rm mod}=0.51(1)$ (see \secref{sec:res-interf} for details), which gave $\theta_{\rm LD}^{\rm mod}=1.075(3)$~mas and $R^{\rm mod}=0.756(3)\ \rm R_\odot$. Even without any correction, this is consistent with the asteroseismic estimate of \citet{Li2025_kdwarf} at the $\sim0.85\sigma$ level.

\begin{figure}
    \centering
    \includegraphics[width=\linewidth]{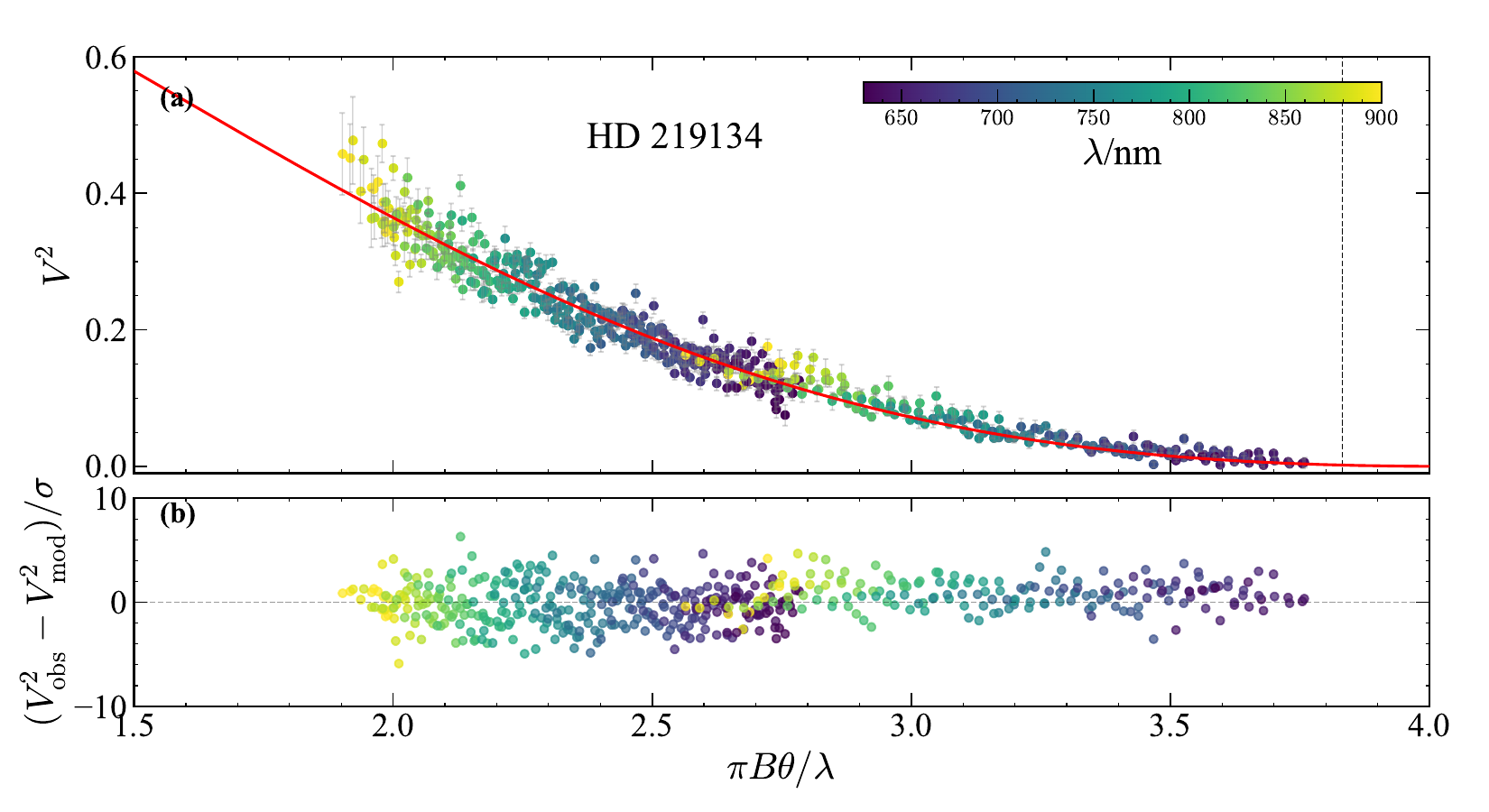}
    \caption{\textbf{(a)} Squared visibility measurements from PAVO interferometry for the K-dwarf HD~219134. \textbf{(b)} Residuals of the best-fitting model to the observed visibilities.}
    \label{fig:kdwarf}
\end{figure}

Second, by applying the correction based on the mean offset from \eqnref{eq:transit-corr}, we obtained $u^{\rm corr}=0.45(2)$. This yields $\theta_{\rm LD}^{\rm corr}=1.067(3)$~mas and $R^{\rm corr}=0.751(3)\ \rm R_\odot$, a $\sim0.7$ per cent decrease relative to the uncorrected radius. Hence, the corrected radius agrees to within $0.35\sigma$ with the asteroseismic estimate of $R=0.748(9)\ \rm R_\odot$ by \citet{Li2025_kdwarf}, and with a similar estimate of $R=0.753(7)\ \rm R_\odot$ by \citet{Betrisey2026}. The observed visibilities and the best fit are shown in \figref{fig:kdwarf}.

This example suggests that the treatment of LD may strongly contribute to the reported discrepancy in K dwarfs. However, a single example is not enough to establish that the proposed correction resolves the radius discrepancy in K-dwarfs reported in multiple eclipsing binary and interferometric studies \citep[e.g.,][]{Morales2007,Boyajian2012,Stassun2012,Spada2013,Torres2013}. The presence of magnetic fields was suggested to cause this mismatch \citep[e.g.,][]{Somers2015}. As discussed above, magnetic fields can lead to a weaker LD in the stars \citep[e.g.,][]{Kostogryz2024} and hence, adopting our empirically reduced LD coefficient appears to remove the inflation in the radius of HD~219134.

\subsection{Comparison with spectroscopy}
\label{sec:spec_comparison}

We now compare our independently determined $T_{\rm eff}$ and $\log g$ with published spectroscopic values, as listed in \tabref{tab:target_sample}. Our $T_{\rm eff}$ values are obtained from the measured $F_{\rm bol}$ and $\theta_{\rm LD}$ (see \secref{sec:obs-bolo}), while $\log g$ is determined from $\nu_{\max}$ and $T_{\rm eff}$ using \eqnref{eq:numax-nuac} and is listed in Tables~\ref{tab:astero_params1} and \ref{tab:astero_params2}.

\begin{figure*}
    \centering
    \begin{subfigure}{0.48\linewidth}
        \centering
        \includegraphics[width=\linewidth]{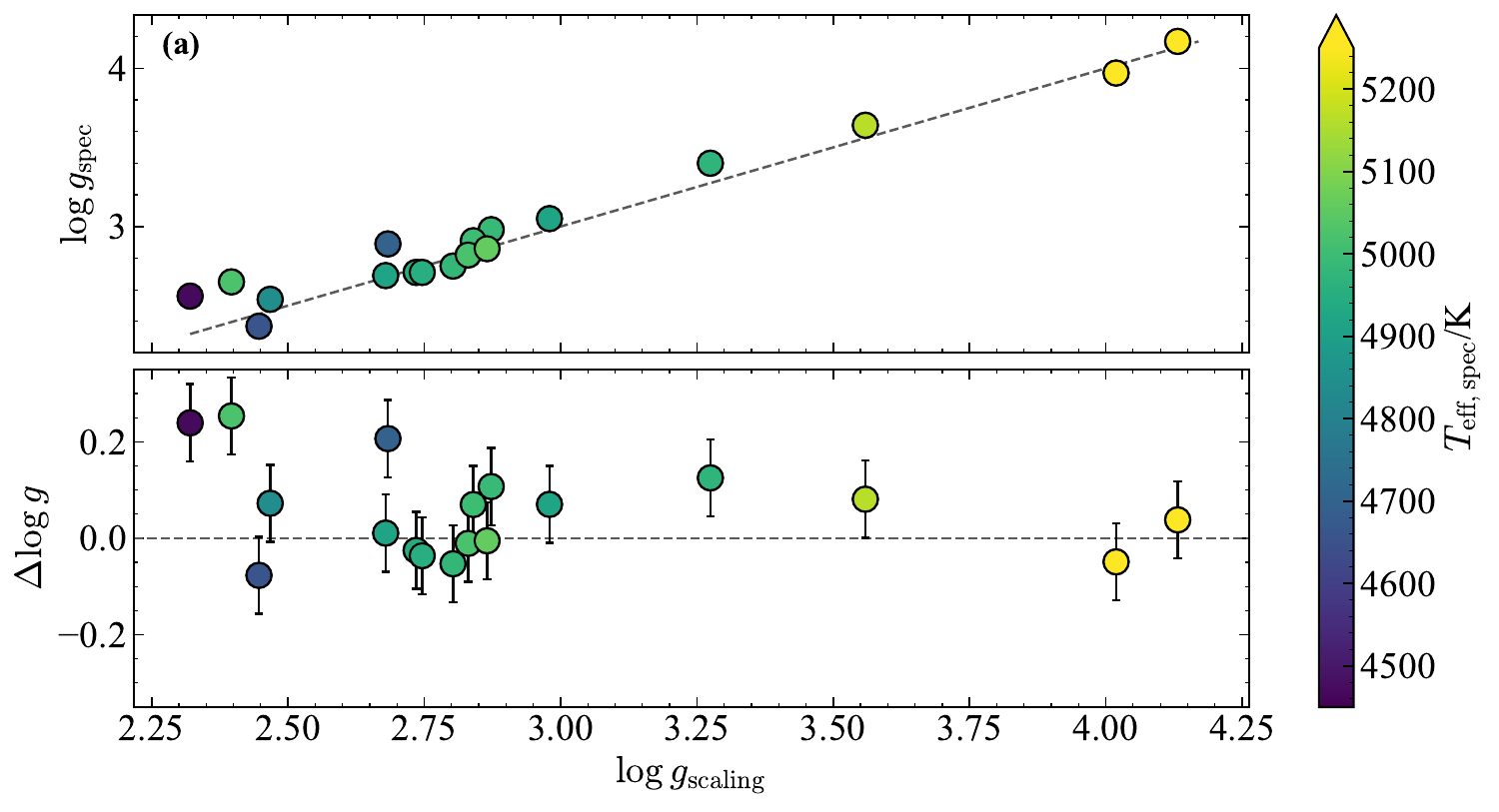}
        \phantomcaption
        \label{fig:logg_comp}
    \end{subfigure}
    \hfill
    \begin{subfigure}{0.48\linewidth}
        \centering
        \includegraphics[width=\linewidth]{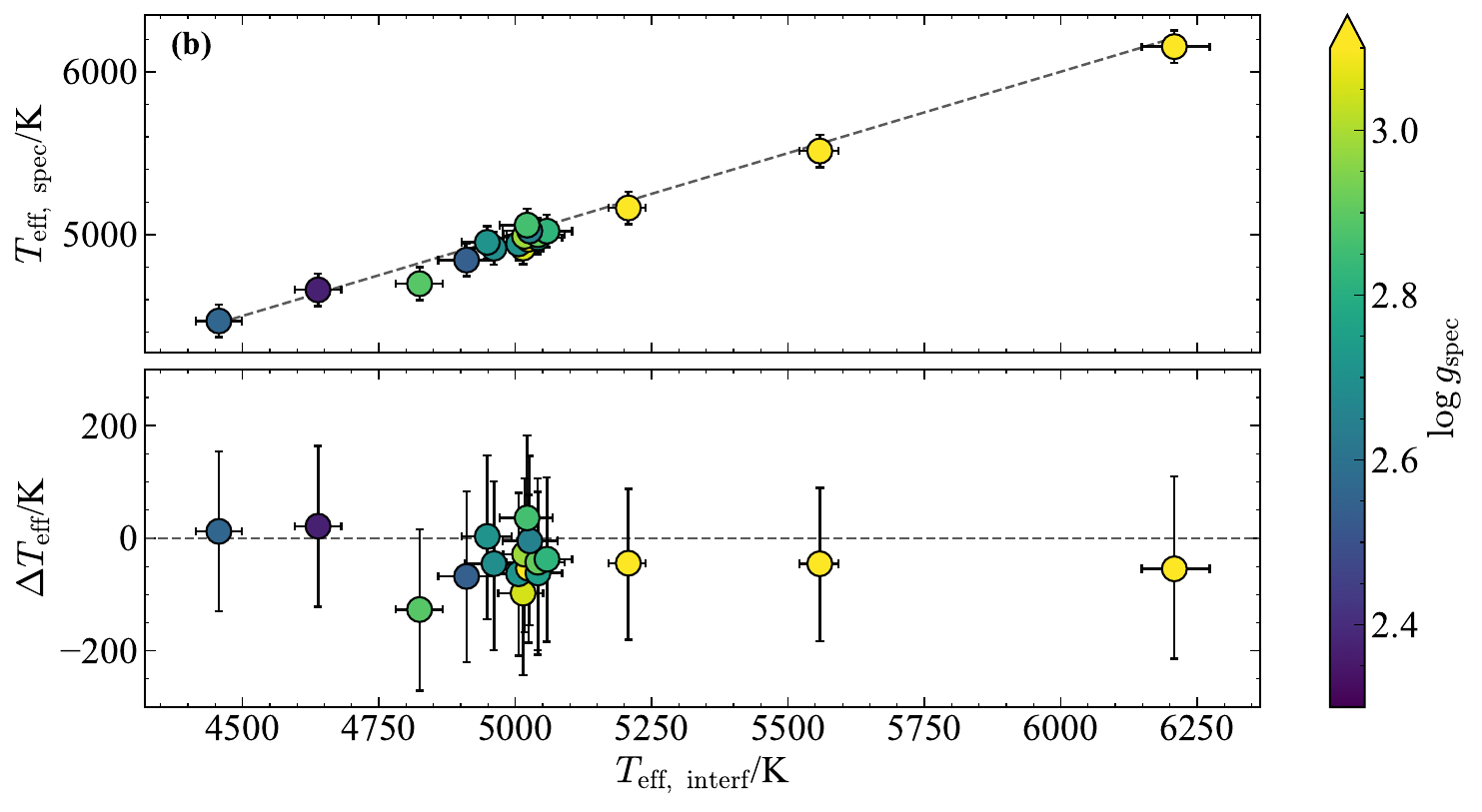}
        \phantomcaption
        \label{fig:teff_comp}
    \end{subfigure}
    \caption{Comparison of our results with literature spectroscopy: \textbf{(a)} $\log g$ from spectroscopy on the y-axis and asteroseismic scaling (\eqnref{eq:numax-nuac}) on the x-axis, and \textbf{(b)} $T_{\rm eff}$ from spectroscopy on the y-axis and interferometry on the x-axis. The residuals are shown in the bottom panels of both \textbf{(a)} and \textbf{(b)}.}
    \label{fig:spec_comp}
\end{figure*}

The comparisons are presented in \figref{fig:spec_comp}. In \figref{fig:logg_comp}, we see that the asteroseismic $\log g$ agree with spectroscopically measured $\log g$ to within $\sim0.25$ dex, with the $\nu_{\rm max}$-based values being more precise. In \figref{fig:teff_comp}, we see that the stars mostly agree within $1\sigma$. However, we find a weak systematic: our interferometric $T_{\rm eff,\ interf}$ values are higher than the spectroscopic values, with a weighted-mean offset of $37\pm26$~K. Systematic differences between temperature scales can arise from differences in the adopted atmospheric models, photometric calibration, extinction treatment, and spectroscopic analysis, and have been previously explored by \citet{Pinsonneault2012,Huang2015,Heiter2015}. 

\subsection{Testing the asteroseismic scaling relations}
\label{sec:scaling}

\begin{figure}
    \centering
    \includegraphics[width=\linewidth]{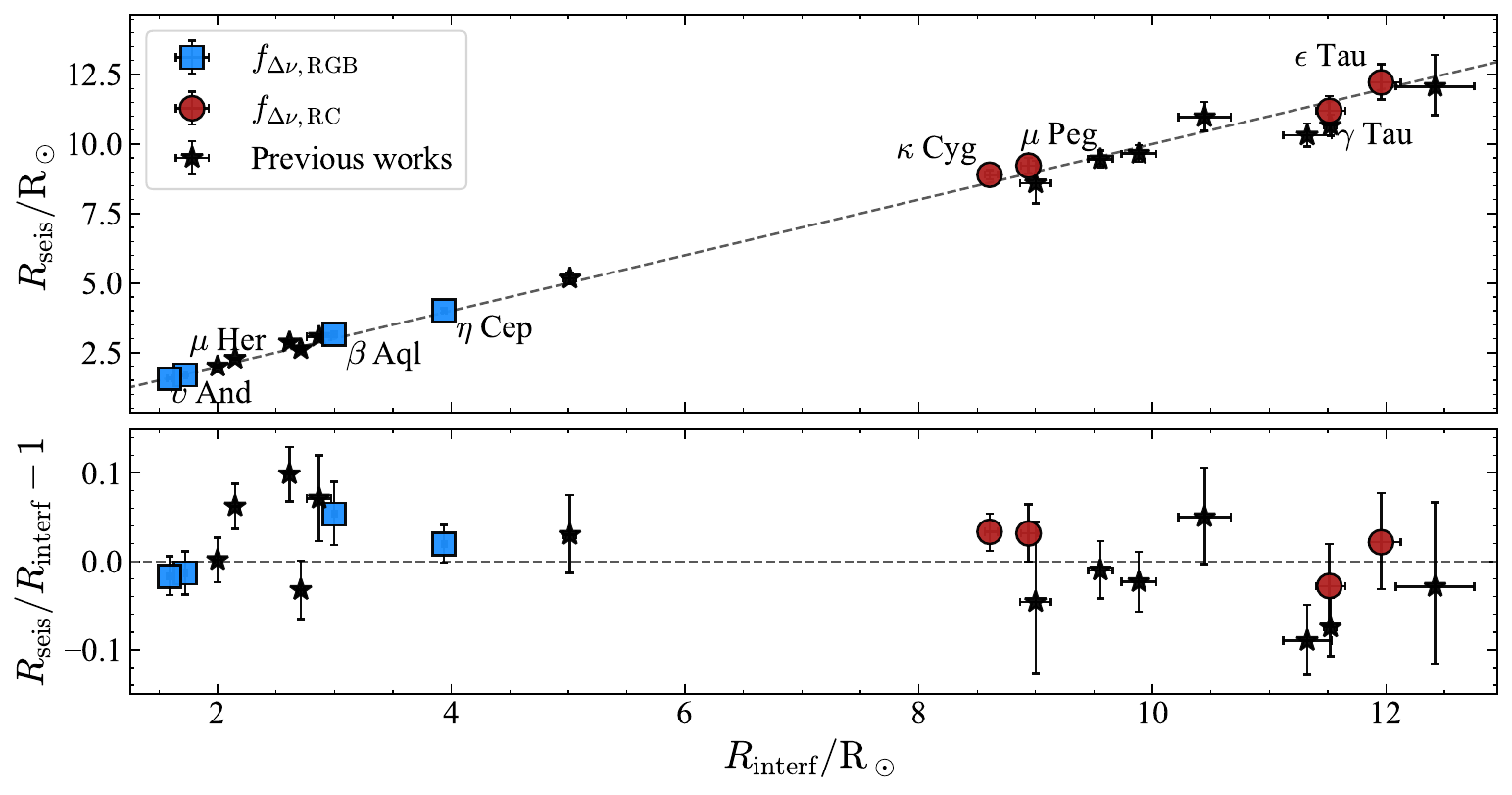}
    \caption{Comparison between interferometric radii (\tabref{tab:interf_res}) and asteroseismic scaling radii (from \tabref{tab:astero_params1}). We have shown the stars in our sample with blue squares for pre-RGB tip stars and red circles for core-helium-burning stars. In black, we show the stars analysed in previous combined studies from left to right: HD~181096~\citep{Johnson2014}, HD~121370~(\citetalias{Baines2014}), HD~140283~\citep{Karovicova2020,Lundkvist2025}, HD~182736~(\citetalias{Huber2012}), HD~185351~\citep{Stokholm2019}, HD~150680~(\citetalias{Baines2014}), HD~189349~(\citetalias{Huber2012}), HD~181827~(\citetalias{Huber2012}), HD~175955~(\citetalias{Huber2012}), HD~146791~(\citetalias{Baines2014}), HD~177151~(\citetalias{Huber2012}), HD~163588~(\citetalias{Baines2014}), HD~181907~(\citetalias{Baines2014}).}
    \label{fig:scaling_comp}
\end{figure}

For the eight stars with a detected $\Delta\nu$, we inverted the standard asteroseismic scaling relations \citep{Kjeldsen1995, Stello2008, Kallinger2010} to determine $M$ and $R$ from $T_{\rm eff,\ interf}, \Delta\nu$ and $\nu_{\rm max}$ as:
\begin{equation}
    \frac{R}{\rm R_{\odot}} \approx \left(\frac{\nu_{\max}}{\nu_{\max,\odot}}\right) \left(\frac{\Delta\nu}{\Delta\nu_{\odot}f_{\Delta\nu}}\right)^{-2} \left(\frac{T_{\mathrm{eff}}}{T_{\mathrm{eff},\odot}}\right)^{0.5}  
    \label{eq:scalingRadius}
\end{equation}
and
\begin{equation}
    \frac{M}{\rm M_{\odot}} \approx \left(\frac{\nu_{\max}}{\nu_{\max,\odot}}\right)^3 \left(\frac{\Delta\nu}{\Delta\nu_{\odot}f_{\Delta\nu}}\right)^{-4} \left(\frac{T_{\mathrm{eff}}}{T_{\mathrm{eff},\odot}}\right)^{1.5}.
    \label{eq:scalingMass}
\end{equation}

To account for a correction based on the evolutionary state and spectroscopic parameters of the sources, we applied the $\Delta\nu$ correction term, $f_{\Delta\nu}$. Determined using $\nu_{\rm max}$, $\Delta\nu$, $T_{\rm eff}$ and [Fe/H], we adopted $f_{\Delta\nu}$ from \citet{Li2023} for the pre-RGB-tip stars (\upsand,\ \muher,\ \betaql,\ and \etacep), and from \citet{Schimak2026} for the core-helium-burning stars (\kapcyg,\ \mupeg,\ \epstau,\ and \gamtau). Note that, unlike the $f_{\Delta\nu}$ corrections from \citet{Sharma2016}, these include the so-called surface corrections (see \citealt{kjeldsen2008a,Li2023}). We compare our asteroseismic radii ($R_{\rm seis}$) with our interferometric radii ($R_{\rm interf}$) from \tabref{tab:interf_res} in \figref{fig:scaling_comp}. The pre-RGB-tip and core-helium-burning stars are shown as blue squares and red circles, respectively, while results from previous interferometric--asteroseismic comparisons, \citealt{Huber2012}~(\citetalias{Huber2012}), \citealt{Baines2014}~(\citetalias{Baines2014}),
\citet{Johnson2014}, \citet{Stokholm2019}, \citet{Karovicova2020}, are shown as black stars. We have excluded stars with $R<2\ \rm R_\odot$ from previous studies for our plot.

We see that $R_{\rm seis}$ typically agree with $R_{\rm interf}$ to within $\sim2.7$ per cent, corresponding to $1.1\sigma$ on an average. Thus, within the present sample, we find that after applying the appropriate $f_{\Delta\nu}$ corrections, there is no evidence for a statistically significant difference between the two.

For the remaining ten stars for which $\Delta\nu$ was not reliably detected, we instead used \eqnref{eq:numax-nuac} to infer the stellar mass from $T_{\rm eff,\ interf}$, $\nu_{\rm max}$, and the interferometric radius. The resulting masses are listed in \tabref{tab:astero_params2}.

\subsection{Comparison with colour--temperature relations}

Broad-band colours provide an independent estimate of $T_{\rm eff}$ because they measure the wavelength dependence of the stellar flux. Empirical colour--$T_{\rm eff}$ relations have therefore been developed and calibrated using the so-called infrared-flux-method \citep[e.g.,][]{Blackwell1977,gonzalez_hernandez_new_2009,Casagrande2021}. We use these relations as an independent check on the temperatures determined here from $F_{\rm bol}$ and $\theta_{\rm LD}$.

\begin{figure}
    \centering
    \includegraphics[width=\linewidth]{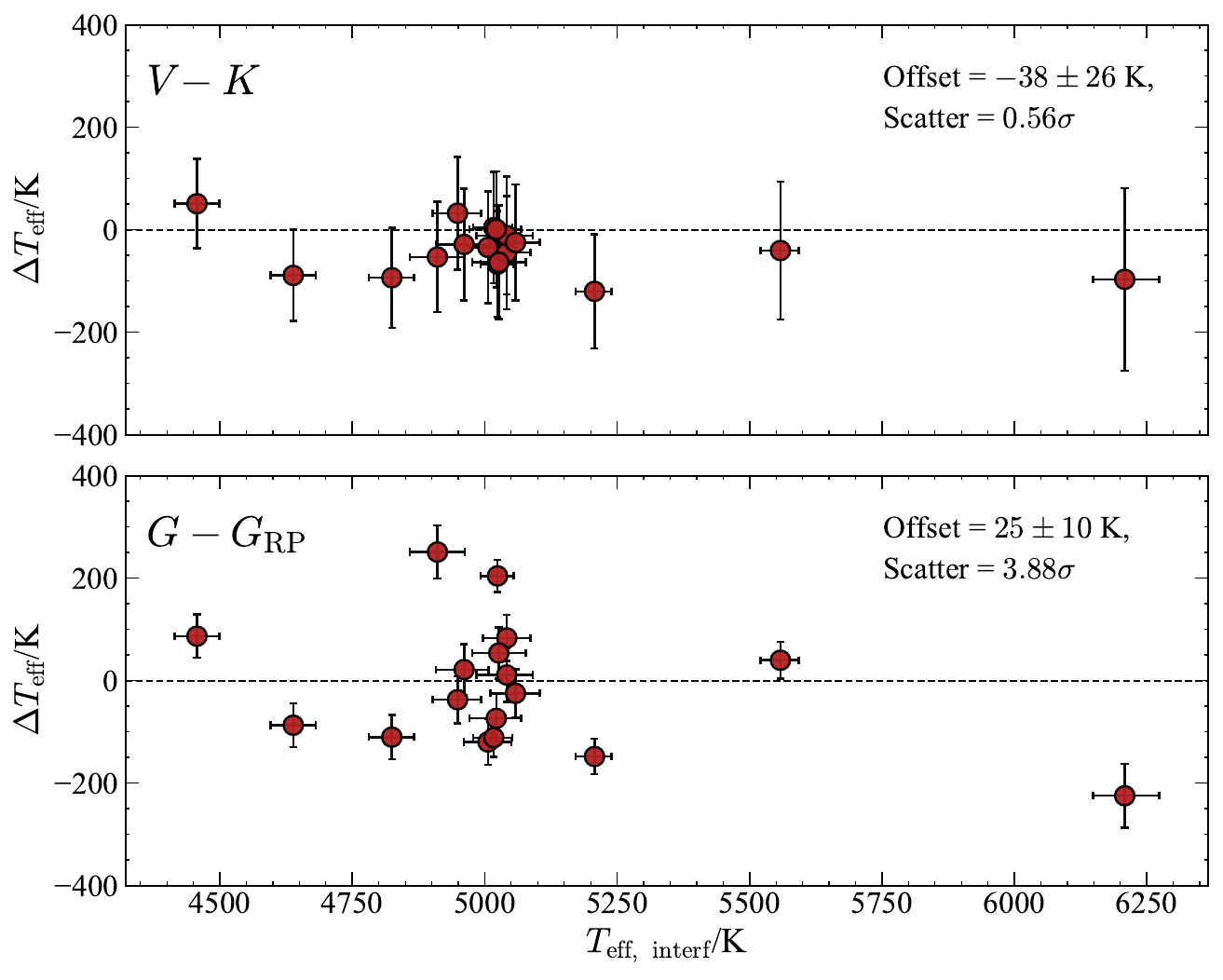}
    \caption{Comparison between $T_{\rm eff}$ determined in this study and those obtained using $V-K$ colour from \citet{gonzalez_hernandez_new_2009} (top) and using $G-RP$ colour from \citet{Casagrande2021} (bottom). The weighted-mean offset and RMS scatter of the residuals are indicated in each panel.}    
    \label{fig:teff-color}
\end{figure}

In \figref{fig:teff-color}, we compare our $T_{\rm eff}$ with the $V-K$ colour--$T_{\rm eff}$ relation from \citet{gonzalez_hernandez_new_2009} and the $G-G_{\rm RP}$ colour--$T_{\rm eff}$ relation from \citet{Casagrande2021}. The mean offset and standard deviation of the residuals are shown in each panel. We find that our $T_{\rm eff,\ interf}$ agree with the $V-K$ relation within $1\sigma$ across our sample. We also extend the validation of the $T_{\rm eff}$ scale from \citet{gonzalez_hernandez_new_2009}, originally based on six giants with $\theta_{\rm LD}$ measurements from \citet{Baines2008}, to 18 additional stars. Given the widespread use of this scale, including in APOKASC-3 \citep{Pinsonneault2025}, we further investigate the $V-K$ colour through a surface-brightness--colour relation.

\begin{figure}
    \centering
    \includegraphics[width=\linewidth]{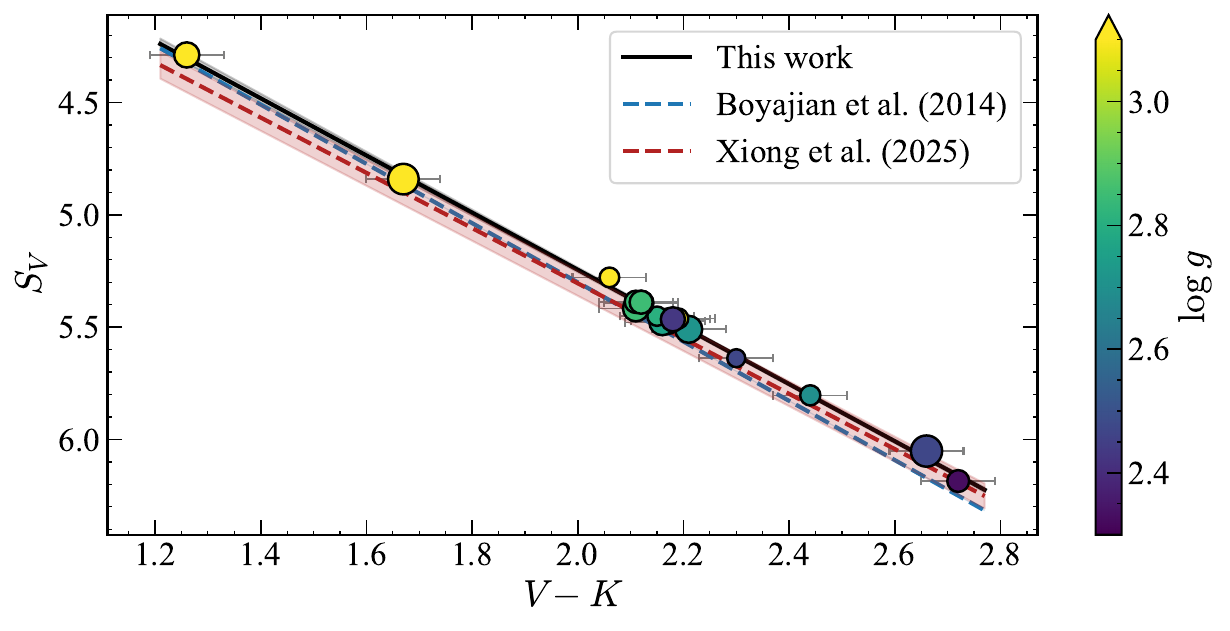}
    \caption{Surface brightness $S_V$ as a function of $V-K$. Marker colour shows $\log g$, and marker size scales with [Fe/H]. We show our fit as a solid black line and the literature predictions from \citet{Boyajian2014} and \citet{Xiong2025} as blue and red dashed lines, respectively.}
    \label{fig:sbcr}
\end{figure}

Surface-brightness--colour relations provide an empirical connection between a star's angular diameter and its broad-band photometry. These have been calibrated using interferometric angular diameters and are widely used for stars lacking high-fidelity interferometry \citep[e.g.,][]{Kervella2004,Boyajian2014,piet2019,Salsi2020,vanBelle2021}. Surface brightness ($S_\lambda$) quantifies the flux received from a star at wavelength $\lambda$, per unit angular area of its disc on the sky. Following \citet{Wesselink1969}, we define it in $V$-band as
\begin{equation}
    S_V = V_0 + 5\log\left(\dfrac{\theta_{\rm LD}}{\rm mas}\right)
    \label{eq:sbcr1}
\end{equation}
and empirically relate to the $V-K$ colour \citep[e.g.,][]{Kervella2004} as
\begin{equation}
    S_V = \alpha(V-K)_0+\beta,
    \label{eq:sbcr2}
\end{equation}
where $V_0$ and $K_0$ correspond to the extinction-corrected magnitudes. We accounted for the extinction using 3D dust maps of \citet{Green2019}, as in \AC{\secref{sec:obs-bolo}}. As shown in \figref{fig:sbcr}, we fitted a linear relation to our measurements and compared it with published interferometric calibration from \citet{Boyajian2014} and asteroseismic calibration from \citet{Xiong2025}. The points are colour-coded by $\log g$, and their sizes are scaled by [Fe/H].

We obtained $\alpha = 1.274(19)$ and $\beta = 2.697(12)$ with $R^2\simeq0.997$, and compare these with values from other studies in \tabref{tab:sbcr_rel}. Our relation agrees well with that of \citet{Boyajian2014}, with a mean offset of $\langle\Delta S_V\rangle=-0.061$~mag and an rms scatter of 0.026~mag. It is also consistent with the relation of \citet{Xiong2025}, with a mean offset of $-0.049$~mag and an rms scatter of $0.026$~mag. Their asteroseismically calibrated relation also reported $\sim2.3$ per cent lower $\theta_{\rm LD}$ than previous interferometric measurements and attributed that to possible model-dependent LD discrepancies. These offsets may arise from the different stellar populations underlying each calibration, and differences in how LD and extinction were treated. We do not find any clear dependence on [Fe/H], since the metallicity range of our sample is narrow.



\begin{table}
    \centering
    
    \begin{tabular}{ccccc}
    \hline

        Reference & $\alpha$ & $\beta$ & $\langle \Delta S_V \rangle$ & rms \\
         & & & (mag) & (mag)\\
        \hline
        This work & 1.274(19) & 2.697(12) & $0$ & 0.021 \\
        \citealt{Boyajian2014} & 1.319(1) & 2.663(6) & $-0.061$ & 0.026 \\
        \citealt{piet2019} & 1.330(17) & 2.670(6) & $-0.092$ & 0.028 \\
        \citealt{Nardetto2020} & 1.338(160) & 2.631(60) & $-0.071$ & 0.030 \\
        \citealt{Salsi2020} & 1.374(11) & 2.626(62) & $-0.141$ & 0.039 \\
        \citealt{Xiong2025} & 1.230(21) & 2.845(48) & $-0.049$ & 0.026 \\
         \hline
    \end{tabular}
    
    \caption{Values of $\alpha$ and $\beta$ of \eqnref{eq:sbcr2}. $\langle \Delta S_V \rangle$ is the mean offset of our measured $S_V$ from the values predicted by each relation, and rms is the scatter of these residuals about that mean.}
    \label{tab:sbcr_rel}
\end{table}

\subsection{Comparison with NPOI results}

\begin{figure}
    \centering
    \includegraphics[width=\linewidth]{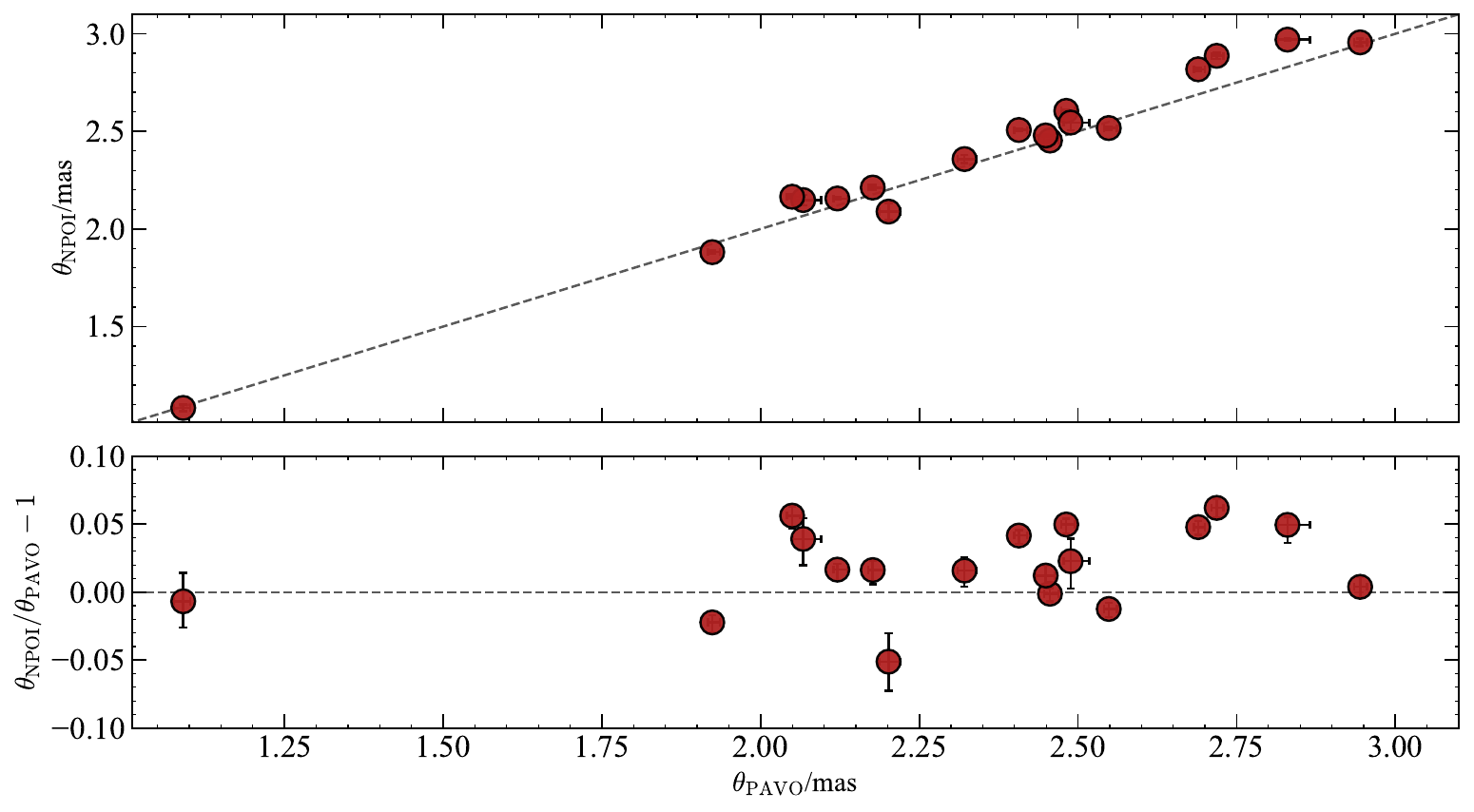}
    \caption{Comparison between $\theta_{\rm LD}$ measured with NPOI by \citet{Baines2023,Baines2025} and that with PAVO in this work.}
    \label{fig:npoi}
\end{figure}

All the stars in our sample have previously been observed with the Navy Precision Optical Interferometer (NPOI; \citealt{Armstrong1998}) and analysed by \citet{Baines2023,Baines2025}. The wavelength coverage of the NPOI Classic beam combiner closely matches that of PAVO, allowing a relatively direct comparison of the measured $\theta_{\rm LD}$. We present the comparison in \figref{fig:npoi}. Most of the stars have a larger $\theta_{\rm LD}$ from NPOI, with a weighted-mean offset of $2.2\pm0.2$ per cent. This is because they adopted $R$-band linear LD coefficients from \citet{Claret2011} for 1D ATLAS models, fitted directly to the intensity profiles; these overestimate the LD relevant to the visibility sidelobes compared with the equivalent linear coefficients used in this work (\secref{sec:res-interf}), inflating their $\theta_{\rm LD}$. Nevertheless, residual scatter may also arise because many NPOI observations only reach relatively high visibilities ($V^2 \gtrsim 0.25$), where calibration systematics have a larger effect on the fitted diameter \citep{White2018}. Well-resolved targets, with data at lower visibilities, are less affected.

\section{Conclusions}

We have used visible-wavelength interferometry with the PAVO beam combiner at the CHARA Array to measure limb darkening (LD) in 18 stars with detectable solar-like oscillations observed by \tess{}. By sampling the visibility curves beyond the first null, we directly constrain the LD without adopting atmospheric model LD coefficients. Our main results are:
\begin{enumerate}
    \item We find a systematic discrepancy between the observed LD and predictions from the 3D STAGGER atmosphere models. The models generally predict stronger LD in both the $R$ and $I$ bands, with the largest discrepancy occurring for the red giants around $T_{\rm eff}\sim5000$~K. Although this mismatch propagates into the determination of $\theta_{\rm LD}$, adopting the model LD increases $\theta_{\rm LD}$ by only $\sim1.10\pm0.15$ per cent on average. However, this offset is non-negligible, with the individual residuals typically lying $\sim2.2\sigma$ from zero.
    
    \item We derived an empirical correction to the LD coefficients inferred from the mean offset between LD from models and a combined sample of our interferometric observations and previous transit studies (see \secref{sec:transit}). Applying this correction to the benchmark K dwarf HD~219134 reconciles its interferometric and asteroseismic radii. However, we need more K-dwarf observations to determine to what extent inadequate LD modelling contributes to the reported radius inflation.

    \item We determined bolometric fluxes from the broadband photometry and combined them with $\theta_{\rm LD}$ to obtain $T_{\rm eff}$. We compared this independent measurement of $T_{\rm eff}$ with the spectroscopic measurements and found agreement within $1\sigma$. However, we noted our interferometric $T_{\rm eff}$ to be higher than the spectroscopic values by a weighted mean of $37\pm26$~K.

    \item Using \tess{} data, we detected the frequency of maximum power, $\nu_{\rm max}$, in all the stars. Since it scales with surface gravity, we used our interferometric $T_{\rm eff}$ and $\nu_{\rm max}$ to determine $\log g$, independent of spectroscopic measurements. We found good agreement with spectroscopic values to within 0.25~dex.

    \item For 8 out of the 18 stars, we could detect the large frequency separation, $\Delta\nu$. For these stars, we compared our interferometric radii, obtained using $\theta_{\rm LD}$ and \gaia{} parallax ($\varpi$), with the asteroseismic scaling radii and found good agreement within $\sim3$ per cent, using appropriate $f_{\Delta\nu}$ corrections to the scaling relations.

     \item We compared our interferometric $T_{\rm eff}$ with two colour--temperature relations and found smaller scatter for $V-K$ than for $G-RP$. Hence, we used the $V-K$ colour to calibrate a surface-brightness--colour relation from our interferometric angular diameters. Our relation is broadly consistent with published calibrations, although offsets are present, likely reflecting differences in stellar populations and the treatments of photometry and LD.

\end{enumerate}

Using interferometry with PAVO, we demonstrated that current 3D atmospheric models do not reproduce the observed LD of our stars over the full temperature range, previously noted in several previous transit and interferometric studies \citep[e.g.,][]{Howarth2011,Kervella2017,Patel2022,Kostogryz2024,Verma2024,Sing2026}. Although the physical origin remains uncertain, our results indicate that the models generally predict stronger LD than observed, consistent with findings from previous transit studies \citep{Maxted2018,Maxted2023}. This highlights the need for improved atmospheric models of centre-to-limb intensity variations and demonstrates the broader role of interferometry in establishing independent constraints on fundamental stellar properties. Accurate LD prescriptions remain important wherever the stellar intensity profile enters the interpretation of observations.

\section*{Acknowledgements}
We thank Benjamin Montet, Yixiao Zhou, Jonatan Rudrasingam and Yaguang Li for useful discussions \AC{and we thank the referee for helpful comments on the paper}. AC and TRB acknowledge support from the Australian Research Council through Laureate Fellowship FL220100117. DH acknowledges support from the National Aeronautics and Space Administration (80NSSC22K0781) and the Australian Research Council (FT200100871). JMJO acknowledges support from the ARC (DE260101982), and from NASA through the TESS GI grant 80NSSC24K0475.

This work uses observations obtained with the Georgia State University Center for High Angular Resolution Astronomy Array at Mount Wilson Observatory. The array is supported by the National Science Foundation under Grant No. AST-1211929 and AST-1411654. Institutional support has been provided by the GSU College of Arts and Sciences and the GSU Office of the Vice President for Research and Economic Development. We have used data collected by the \tess{} mission and obtained from the MAST data archive at the Space Telescope Science Institute (STScI). Funding for the \tess{} mission is provided by the NASA Explorer Programme. STScI is operated by the Association of Universities for Research in Astronomy, Inc., under NASA contract NAS 5-26555. We use data from the \gaia{} mission, funded by the European Space Agency. 
This paper has made use of the SIMBAD\footnote{\url{https://simbad.cds.unistra.fr/simbad/sim-fbasic}} database \citep{Wegner2000}, operated at CDS, Strasbourg, France. We acknowledge the use of ChatGPT (OpenAI) for language editing during manuscript preparation.

\textit{Software:}  We have extensively used several public \textsc{Python} packages: \textsc{NumPy} \citep{Harris2020}; \textsc{Matplotlib} \citep{Hunter2007}; \textsc{SciPy} \citep{Virtanen2020}; \textsc{Astropy} \citep{astropy:2013, astropy:2018, astropy:2022}; \textsc{Pandas} \citep{mckinney2010, reback2020pandas}; \textsc{Emcee} \citep{Foreman2013}; \textsc{lightkurve} \citep{LK2018}; \textsc{Astroquery} \citep{Ginsburg2019}; \textsc{pySYD} \citep{Chontos2022}; \textsc{ExoTiC-LD} \citep{Grant2024}.

\section*{Data Availability}
The PAVO observation log and calibrated stellar visibilities are available under this DOI: \href{https://doi.org/10.5281/zenodo.25312601}{https://doi.org/10.5281/zenodo.25312601}. The \tess{} data underlying this article are available on the MAST Portal (Barbara A. Mikulski Archive for Space Telescopes), at \hyperlink{https://mast.stsci.edu/portal/Mashup/Clients/Mast/Portal.html}{https://mast.stsci.edu/portal/Mashup/Clients/Mast/Portal.html}. 


\bibliographystyle{mnras}
\bibliography{main}



\appendix

\section{Details of calibrators}
\label{sec:calib}

For all the calibrators, we list their $V$ and $K$ magnitudes, extinction $E_{B-V}$, and the angular diameters $\theta_{V-K}$ in \tabref{tab:calibrator_stars}. \AC{Note that $E_{B-V}<10^{-3}$ for most stars.} Using the flags from \citet{Kervella2022}, we identified nine calibrators with astrometric indications of possible binarity. Signs of binarity were evident in the raw visibilities of only three of these calibrators (HD~123299, HD~130817, HD~184006), which we excluded from the analysis. We retained the other six stars (HD~31373, HD~88737, HD~129002, HD~155102, HD~164577, HD~201888) in our analysis.

\begin{table}
\centering
\begin{tabular}{lcccccc}
\hline
HD & Sp. T. & $V$ & $K$ & $E_{B - V}$ & $\theta_{V - K}$ (mas)                       \\
\hline
6658   & A3m    & 5.029 & 4.769 & 0.000 & 0.394 \\
8209   & B5     & 6.676 & 7.056 & 0.013 & 0.103 \\
10390  & B9IV-V & 5.623 & 5.777 & 0.000 & 0.223 \\
11780  & B9     & 6.966 & 6.971 & 0.060 & 0.127 \\
26322  & F2IV-V & 5.387 & 4.482 & 0.000 & 0.494 \\
27045  & A3m       & 4.914      & 4.362      & 0.000 & 0.496 \\
27309  & A0Vp   & 5.346 & 5.636 & 0.000 & 0.218 \\
27459  & F0IV-V & 5.247 & 4.689 & 0.000 & 0.427 \\
29488  & A5Vn       & 4.664      & 4.229      & 0.000      & 0.518 \\
31373  & B9V    & 5.776 & 5.970 & 0.000 & 0.199 \\
32549  & A2Vp   & 4.661 & 4.738 & 0.000 & 0.380 \\
84107  & A2IV   & 5.621 & 5.394 & 0.000 & 0.294 \\
88737  & F9V    & 6.016 & 4.697 & 0.000 & 0.476 \\
88986  & G2V    & 6.465 & 4.884 & 0.000 & 0.453 \\
90840  & A4V    & 5.874 & 5.483 & 0.000 & 0.285 \\
91752  & F3V    & 6.287 & 5.202 & 0.000 & 0.364 \\
99373  & F7V    & 6.324 & 5.159 & 0.000 & 0.376 \\
129002 & A0V       & 5.387      & 5.260      & 0.000      & 0.308 \\
132772 & F1III-IV & 5.634 & 4.742 & 0.000 & 0.438 \\
135502 & A2V    & 5.272 & 5.110 & 0.000 & 0.332 \\
138213 & A2IV    & 6.138 & 5.852 & 0.000 & 0.240 \\
138341 & A4IV       & 6.452      & 5.810      &  0.000     & 0.258 \\
144206 & B9.5III       & 4.709      & 4.880      &  0.000     & 0.331 \\
146738 & A3V    & 5.779 & 5.558 & 0.003 & 0.272 \\
149822 & A2Vp       & 6.355      & 6.453      & 0.000      & 0.172 \\
154029 & A3IV   & 5.267 & 5.168 & 0.000 & 0.320 \\
154713 & A3IV       &  6.441     & 6.162      & 0.000      & 0.208 \\
155102 & A2IV       &  6.335     & 6.199      & 0.000      & 0.200      \\
157087 & A3III  & 5.357 & 5.135 & 0.000 & 0.331 \\
161695 & A0Ib       & 6.240      & 6.088      & 0.080 & 0.207      \\
164056 & A3       & 6.736      & 5.948      & 0.000      & 0.247      \\
164577 & A2Vn   & 4.429 & 4.233 & 0.000 & 0.483 \\
165402 & B2II/III & 5.859 & 5.091 & 0.018 & 0.358 \\
166182 & B2IV   & 4.347 & 4.805 & 0.000 & 0.280 \\
166230 & A8III  & 5.099 & 4.616 & 0.000 & 0.437 \\
166960 & A2m       & 6.574      & 5.954      & 0.000 & 0.241      \\
168270 & B9V       & 6.241      & 6.122      & 0.030 & 0.205      \\
170650 & B6IV       & 5.863      & 6.046      & 0.010 & 0.188      \\
170920 & A5IV/V & 5.936 & 5.399 & 0.026 & 0.281 \\
175640 & B9IIIp & 6.196 & 6.252 & 0.000 & 0.185 \\
177003 & B2.5IV       & 5.377      & 5.895      & 0.000      & 0.169     \\
179761 & B7III  & 5.129 & 5.278 & 0.141 & 0.217 \\
184930 & B5III  & 4.338 & 4.482 & 0.000 & 0.424 \\
186689 & A3IV   & 5.885 & 5.457 & 0.000 & 0.284 \\
188252 & B2III   & $5.897^*$ & - & 0.000 & $0.114^*$ \\
188385 & A2V    & 6.127 & 5.995 & 0.000 & 0.220 \\
189900 & A3V    & 6.138 & 6.035 & 0.000 & 0.215 \\
191263 & B3V    & 6.339 & 6.713 & 0.000 & 0.124 \\
201888 & B7III  & 6.509 & 6.785 & 0.060 & 0.118 \\
205139 & B1Ib   & 5.522 & 5.261 & 0.342 & 0.200 \\ 
214698 & A2V    & 6.324 & 6.209 & 0.000 & 0.199  \\
214994 & A1IV   & 4.792 & 4.749 & 0.000 & 0.385 \\
218396 & F0V  & 5.953 & 5.240 & 0.000 & 0.339 \\
220933 & A0IIIp & 5.979 & 6.089 & 0.000 & 0.203 \\
\hline
\end{tabular}

{\footnotesize
$^{*}$ using $V-J$ colour.
}

\caption{Properties of the calibrators observed by PAVO.}
\label{tab:calibrator_stars}
\end{table}

\section{Visibility Curves and Power Spectra}
\label{sec:vis_ps}
On the left, the visibility measurements for each target, colour-coded by wavelength are shown along with the best model fit and its corresponding residuals. A zoomed-in version near the first null of the visibility is shown in the middle panel as well. And on the right, we show the best fits to the power spectra of the stars following \eqnref{eq:background-model}. The red dash-dotted line represents the Gaussian power excess, and the vertical magenta line denotes $\nu_{\rm max}$. The blue dotted horizontal line denotes white noise, the green and orange dashed lines represent the granulation background components, and the total fit to the observed power spectrum is shown in purple.


\begin{figure*}
    \centering
    \begin{minipage}{0.49\linewidth}
        \centering
        \includegraphics[width=\linewidth]{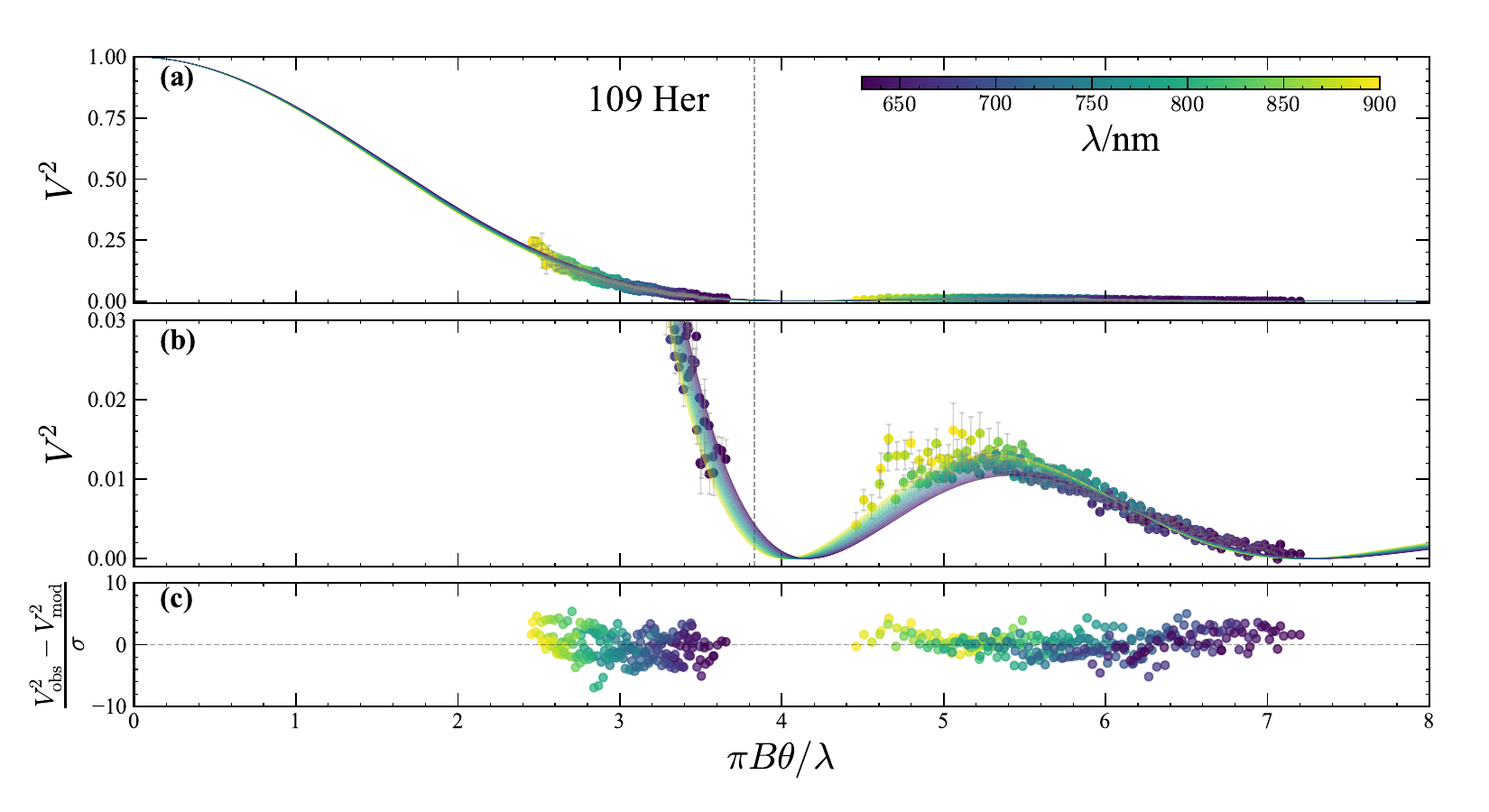}
    \end{minipage}\hfill
    \begin{minipage}{0.49\linewidth}
        \centering
        \includegraphics[width=\linewidth]{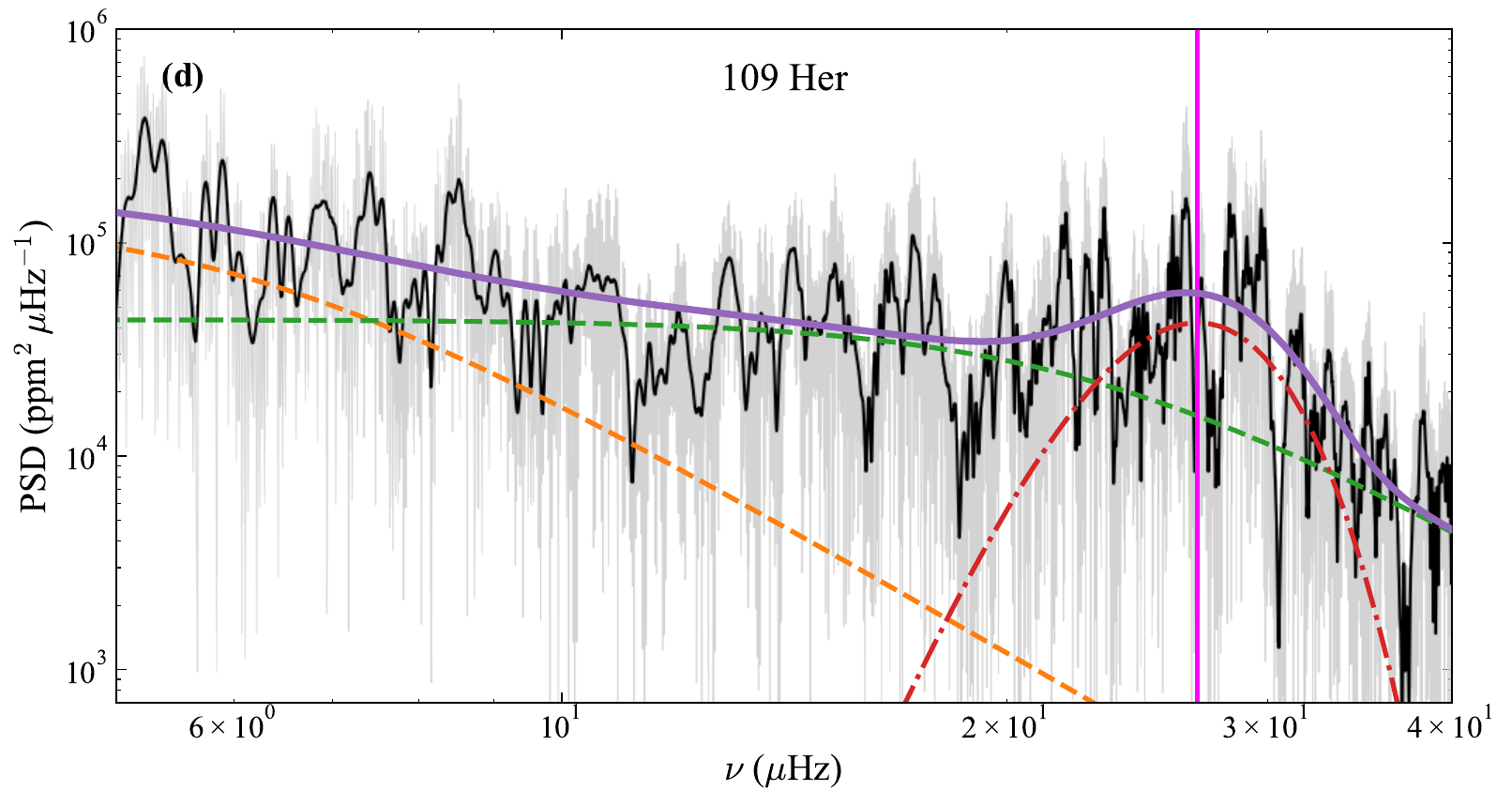}
    \end{minipage}
    \caption{Squared visibility measurements (from PAVO interferometry) and power spectrum (from \tess{} photometry) of 109~Her.}
    \label{fig:169414}
\end{figure*}

\begin{figure*}
    \centering
    \begin{minipage}{0.49\linewidth}
        \centering
        \includegraphics[width=\linewidth]{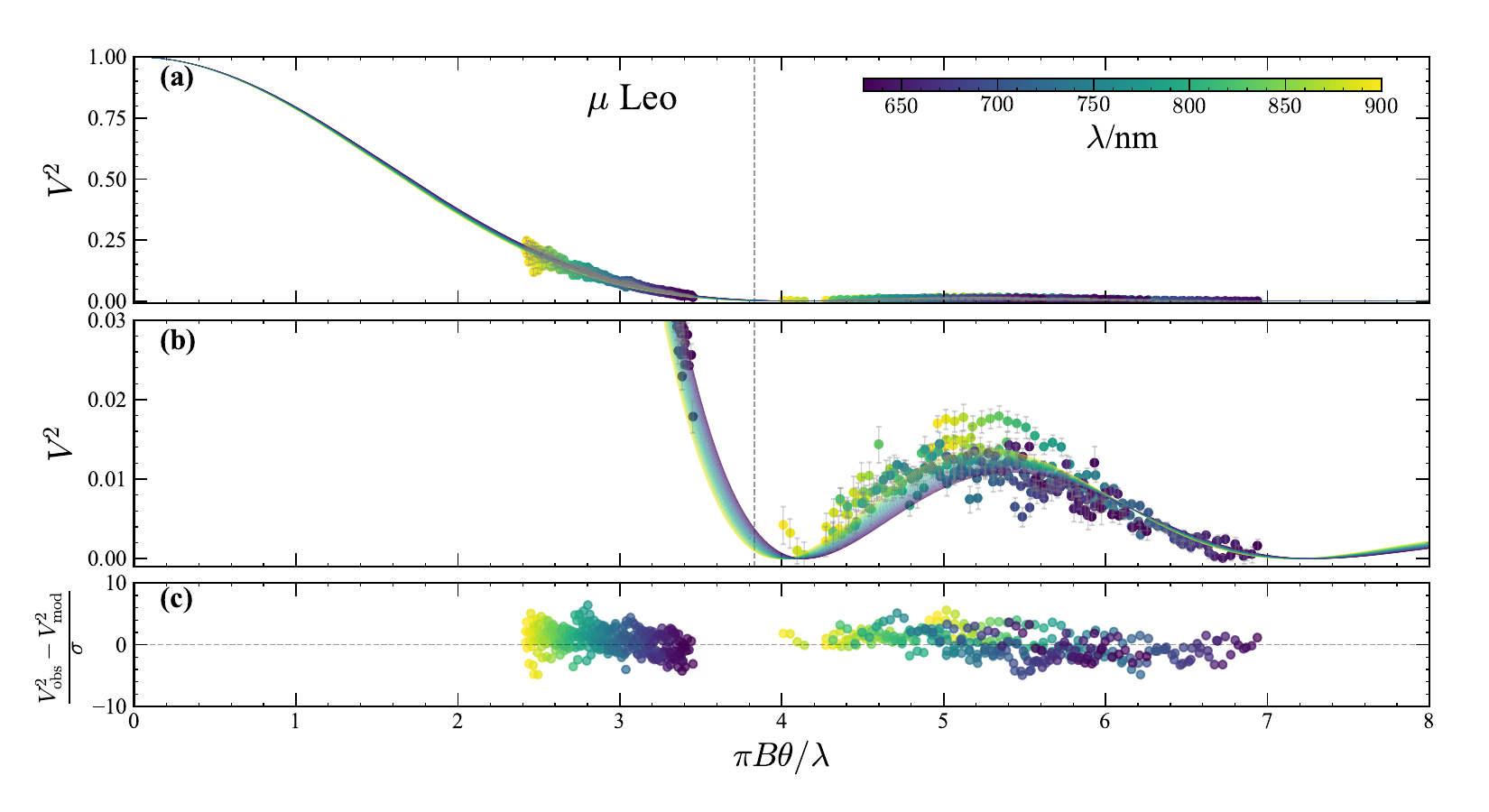}
    \end{minipage}\hfill
    \begin{minipage}{0.49\linewidth}
        \centering
        \includegraphics[width=\linewidth]{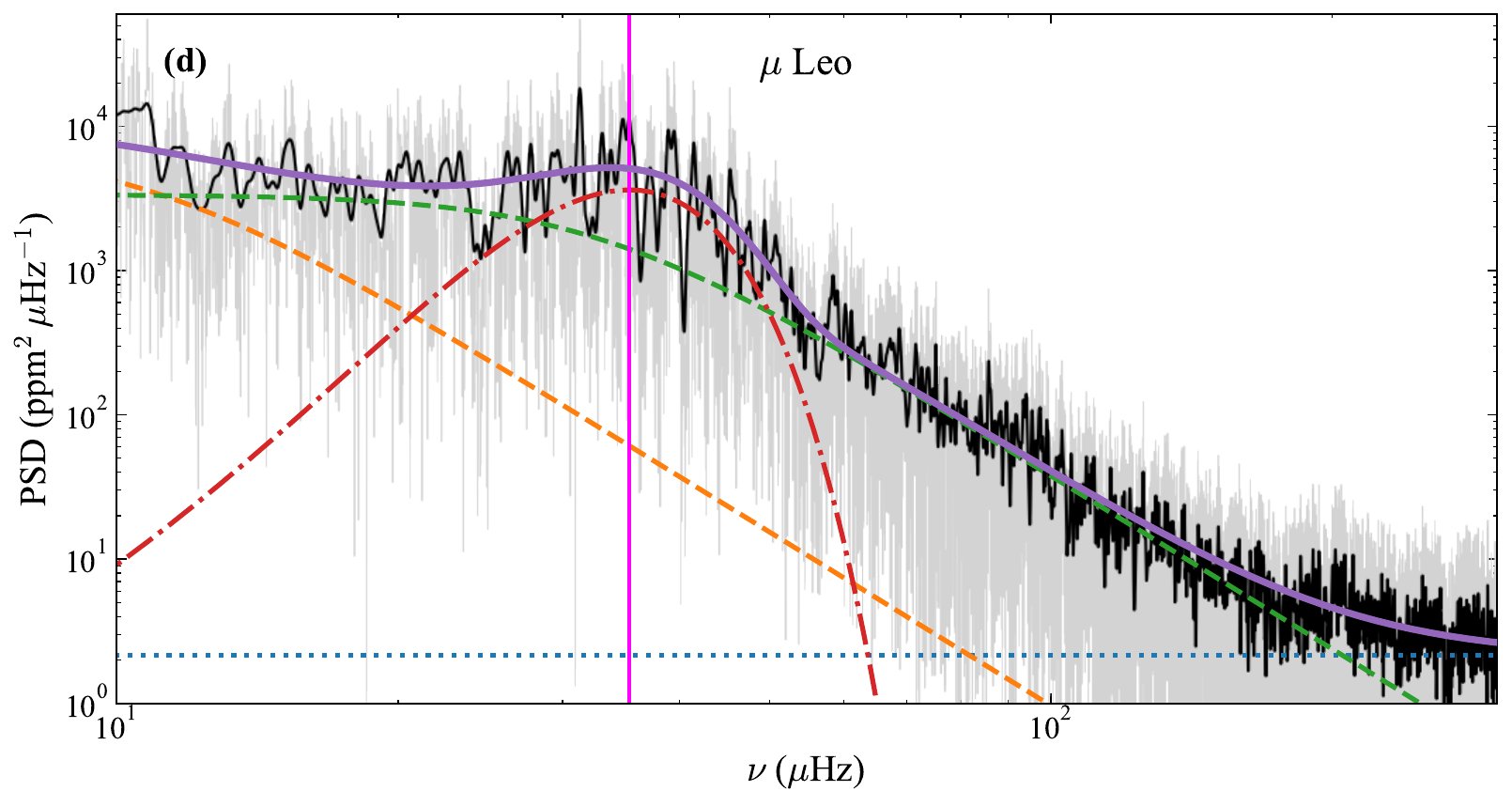}
    \end{minipage}
    \caption{Squared visibility measurements (from PAVO interferometry) and power spectrum (from \tess{} photometry) of $\mu$~Leo.}
    \label{fig:85503}
\end{figure*}

\begin{figure*}
    \centering
    \begin{minipage}{0.49\linewidth}
        \centering
        \includegraphics[width=\linewidth]{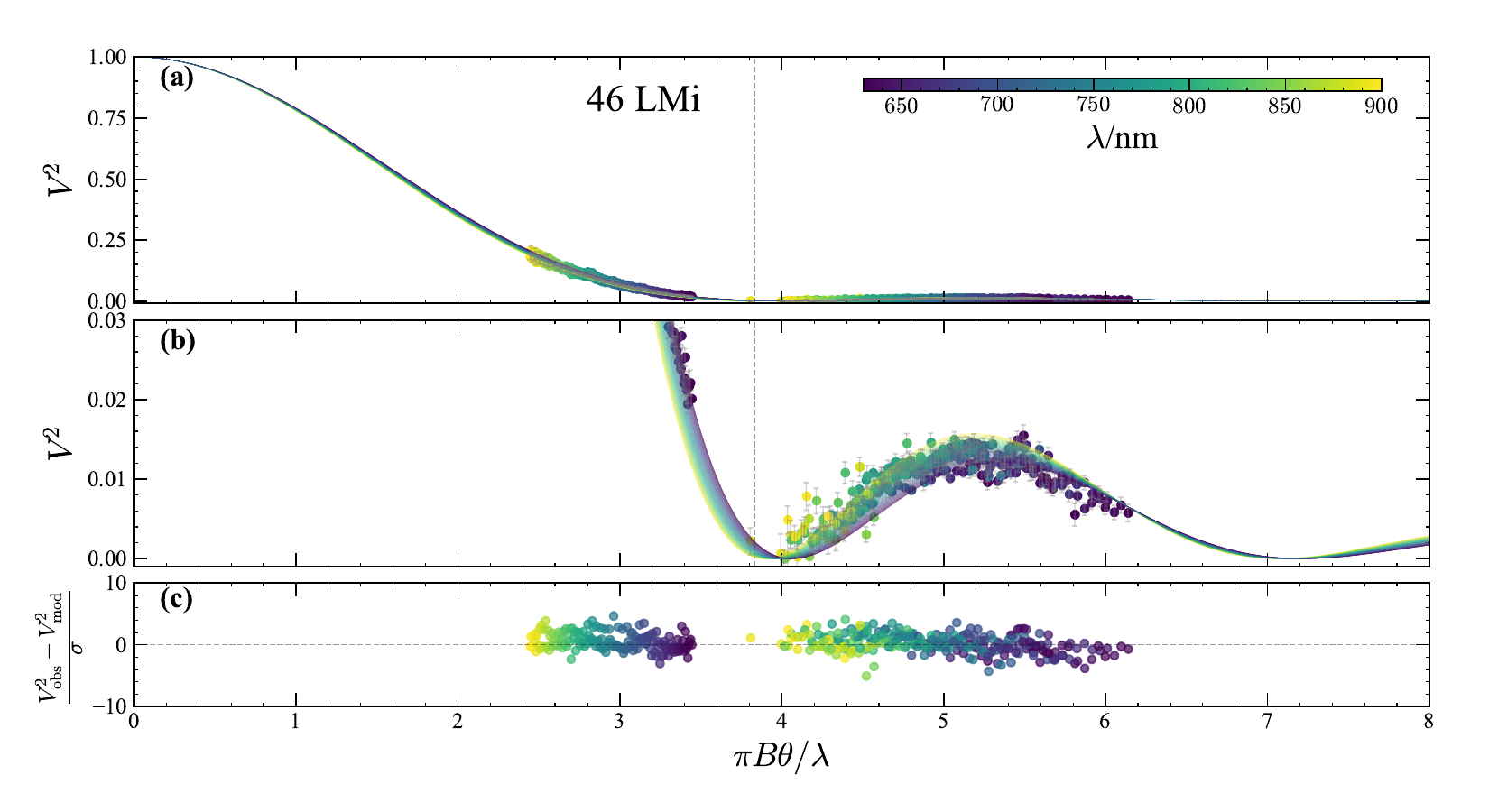}
    \end{minipage}\hfill
    \begin{minipage}{0.49\linewidth}
        \centering
        \includegraphics[width=\linewidth]{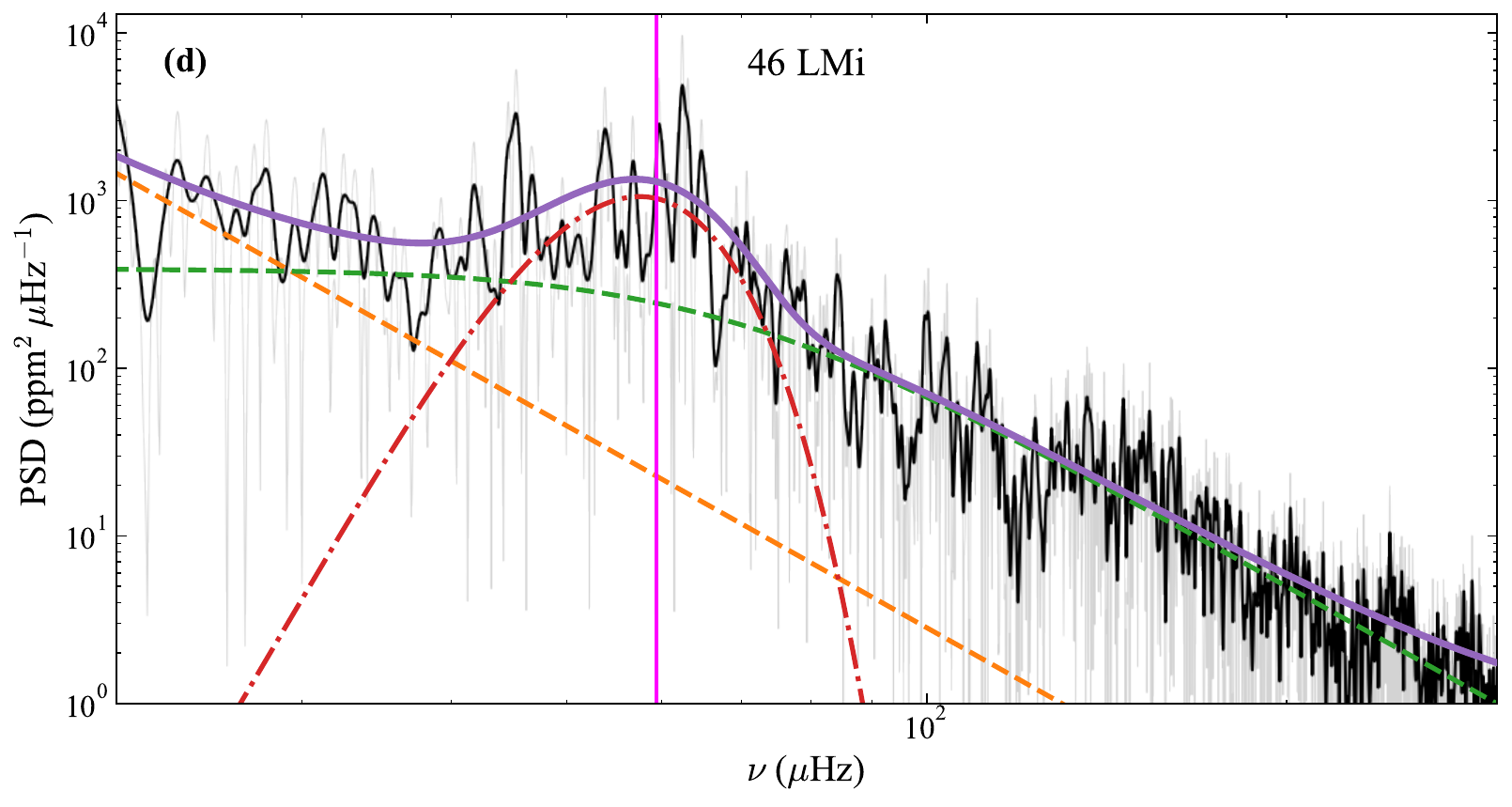}
    \end{minipage}
    \caption{Squared visibility measurements (from PAVO interferometry) and power spectrum (from \tess{} photometry) of 46~LMi.}
    \label{fig:94264}
\end{figure*}

\begin{figure*}
    \centering
    \begin{minipage}{0.49\linewidth}
        \centering
        \includegraphics[width=\linewidth]{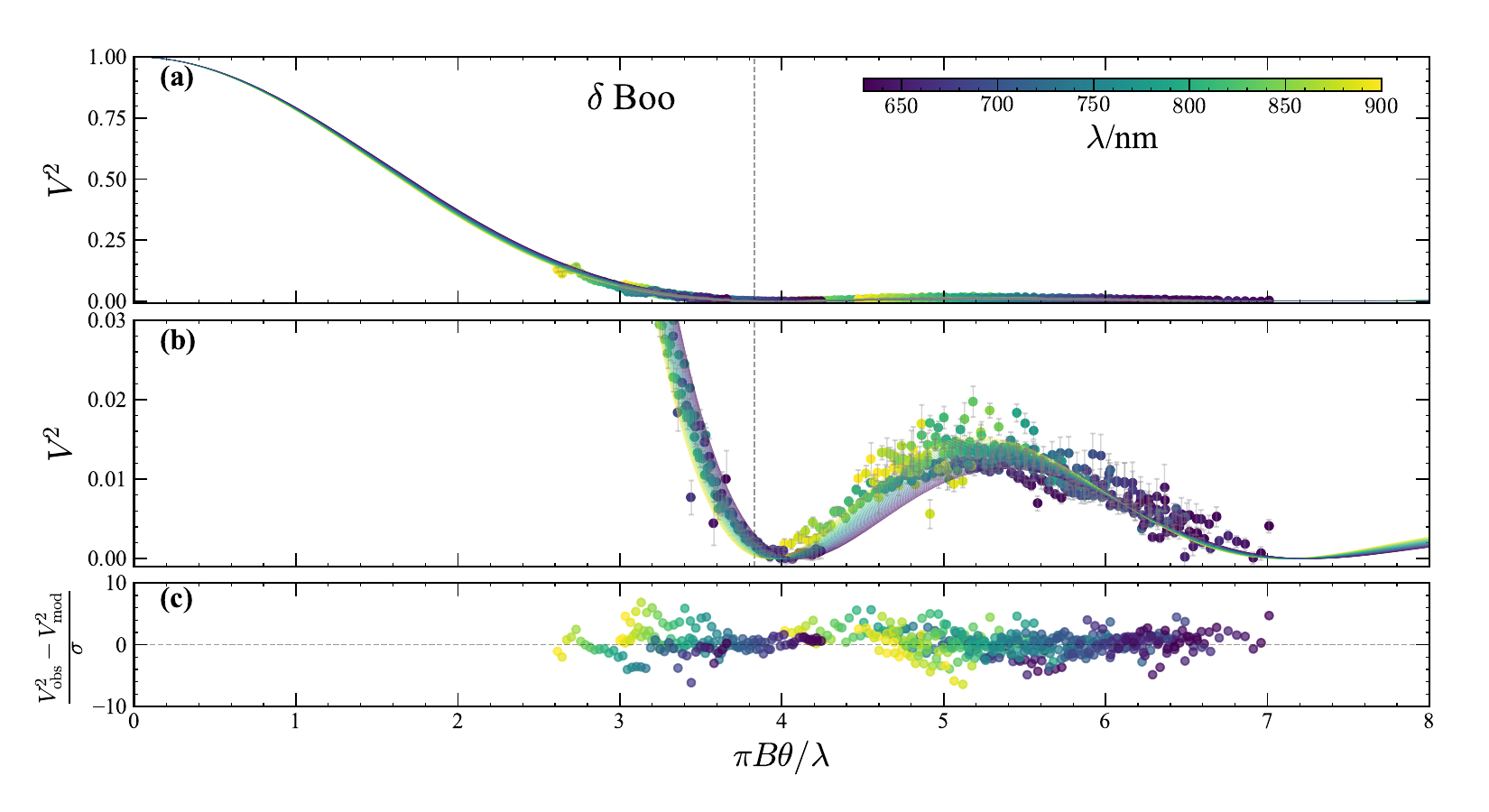}
    \end{minipage}\hfill
    \begin{minipage}{0.49\linewidth}
        \centering
        \includegraphics[width=\linewidth]{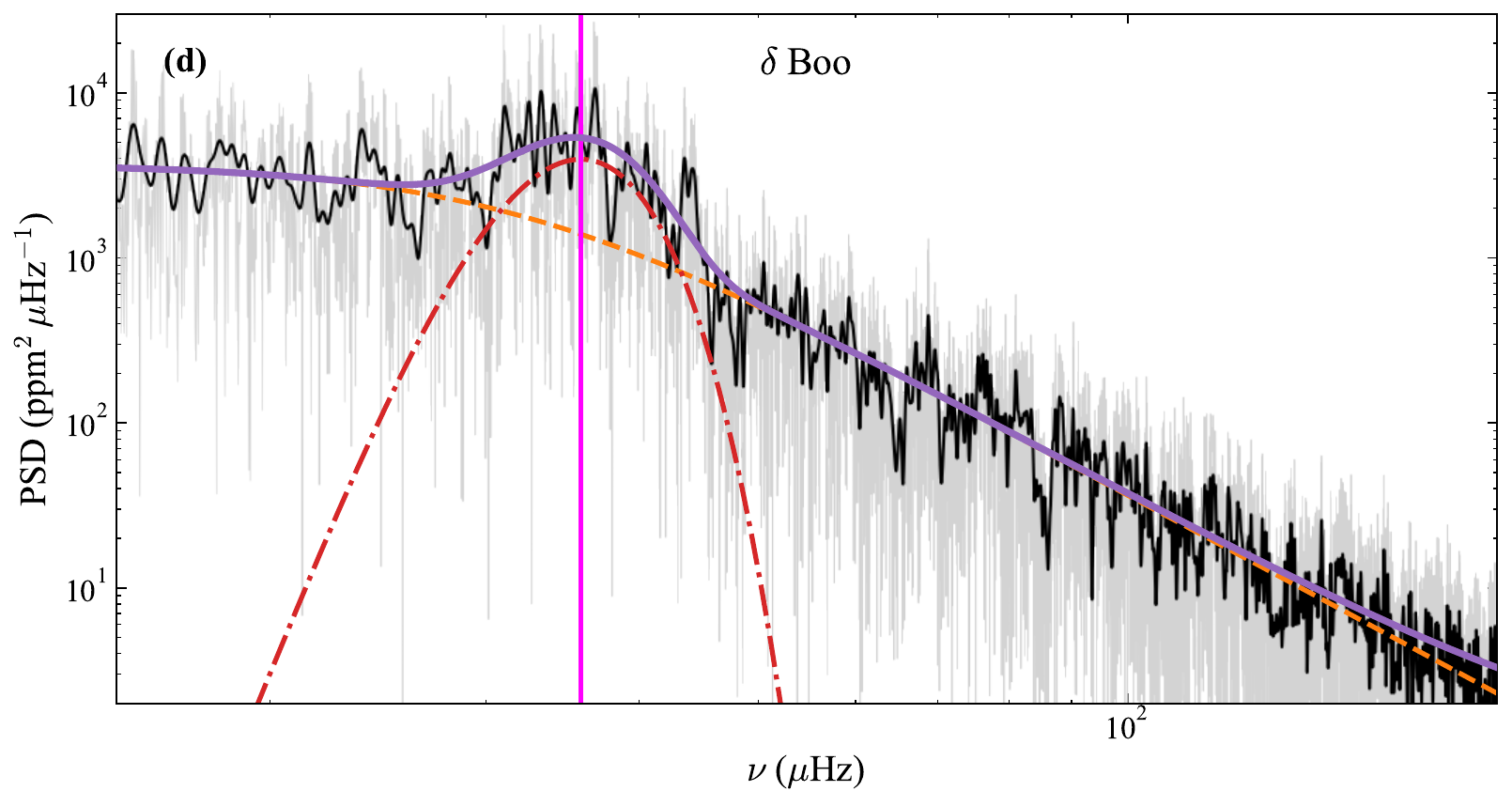}
    \end{minipage}
    \caption{Squared visibility measurements (from PAVO interferometry) and power spectrum (from \tess{} photometry) of $\delta$~Boo.}
    \label{fig:135722}
\end{figure*}

\begin{figure*}
    \centering
    \begin{minipage}{0.49\linewidth}
        \centering
        \includegraphics[width=\linewidth]{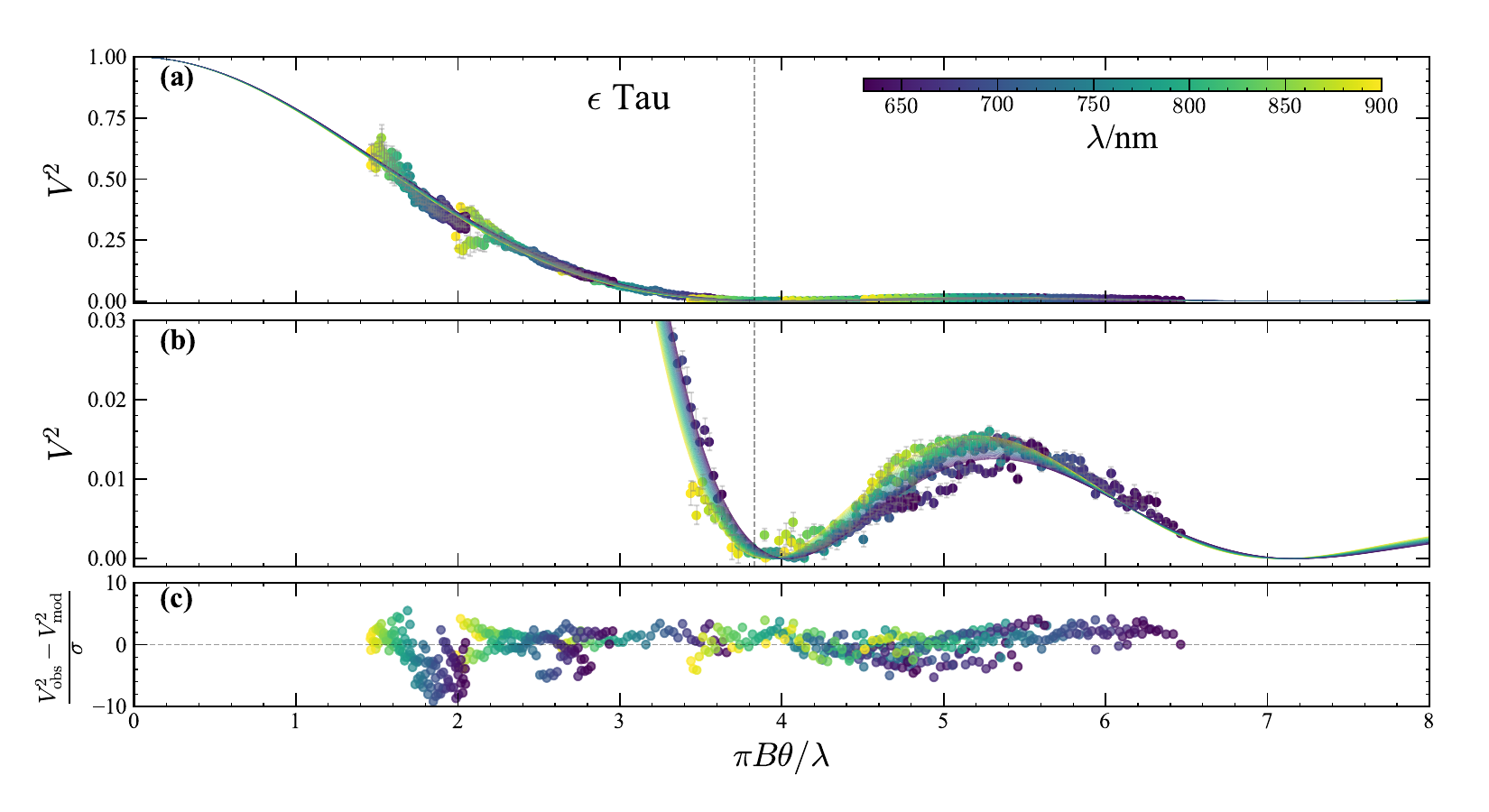}
    \end{minipage}\hfill
    \begin{minipage}{0.49\linewidth}
        \centering
        \includegraphics[width=\linewidth]{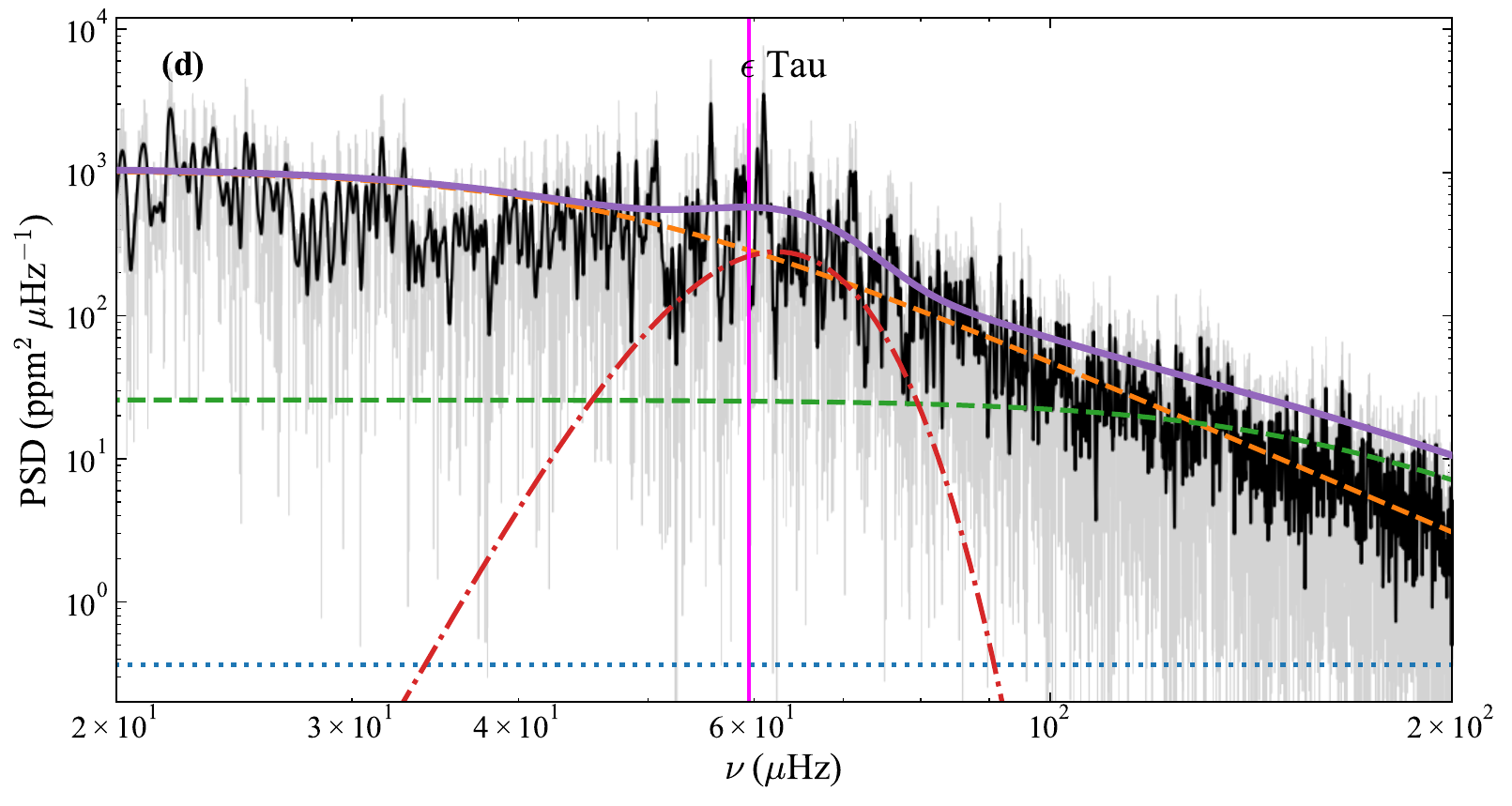}
    \end{minipage}
    \caption{Squared visibility measurements (from PAVO interferometry) and power spectrum (from \tess{} photometry) of $\epsilon$~Tau.}
    \label{fig:28305}
\end{figure*}

\begin{figure*}
    \centering
    \begin{minipage}{0.49\linewidth}
        \centering
        \includegraphics[width=\linewidth]{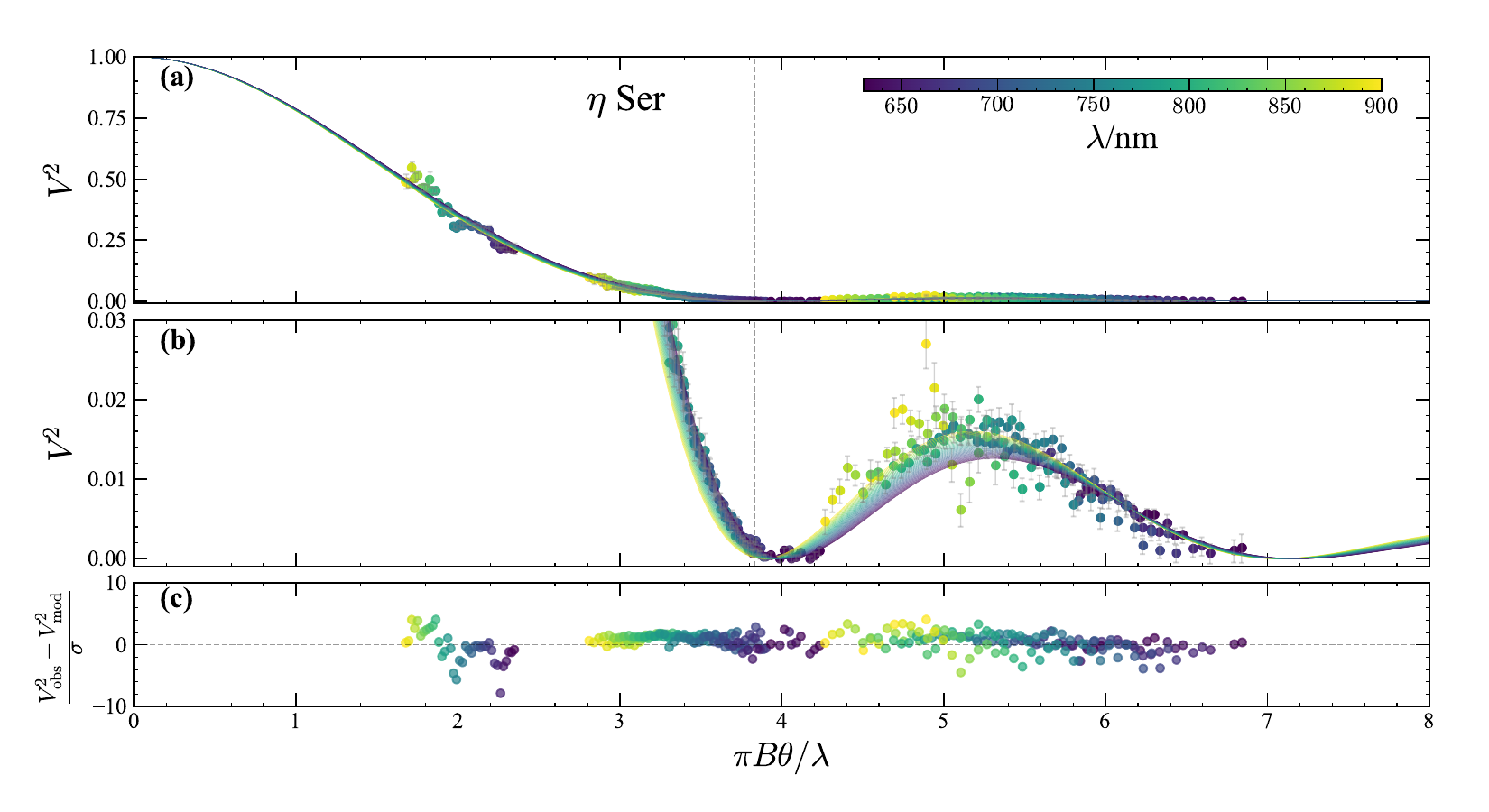}
    \end{minipage}\hfill
    \begin{minipage}{0.49\linewidth}
        \centering
        \includegraphics[width=\linewidth]{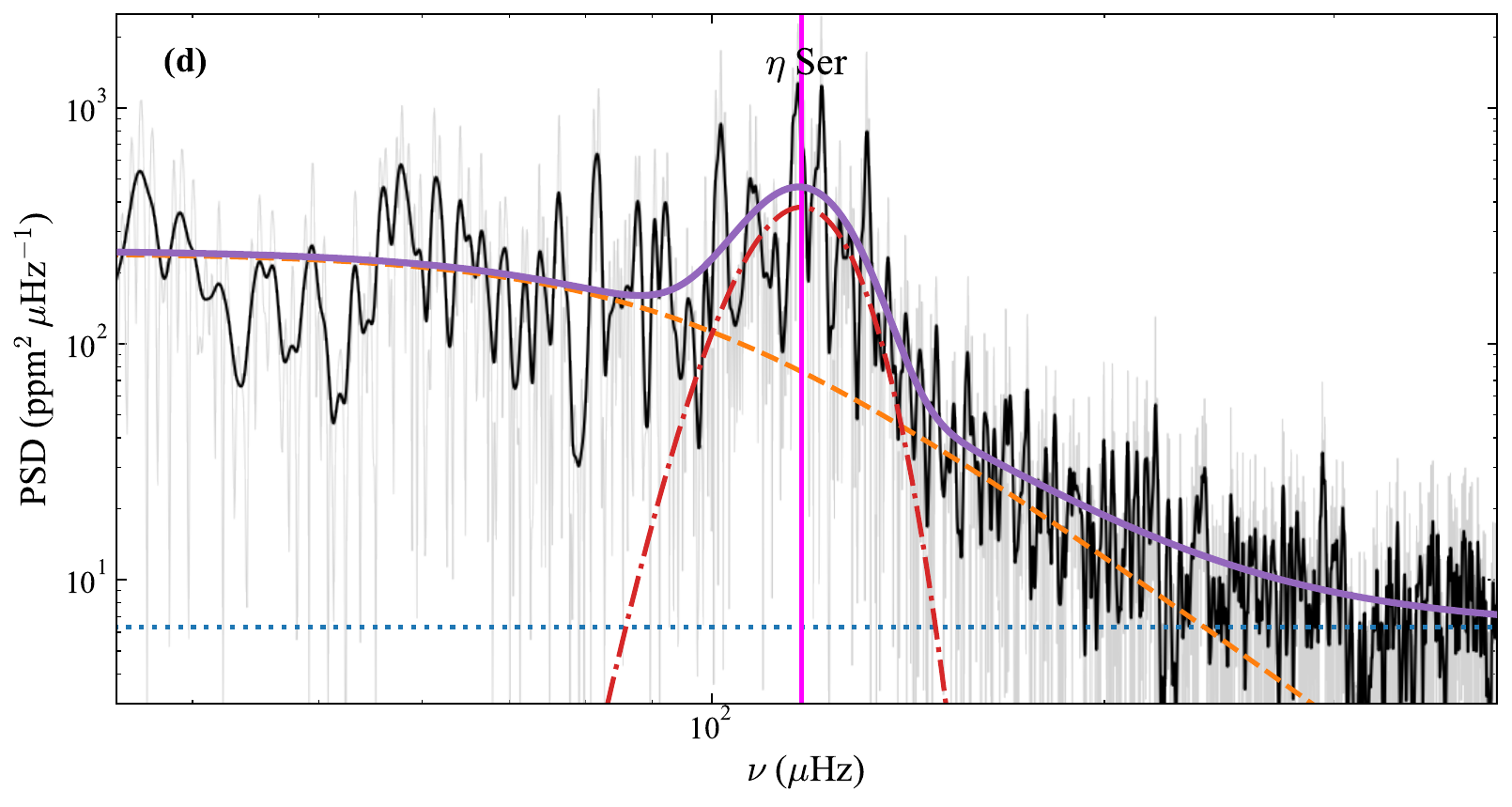}
    \end{minipage}
    \caption{Squared visibility measurements (from PAVO interferometry) and power spectrum (from \tess{} photometry) of $\eta$~Ser.}
    \label{fig:168723}
\end{figure*}

\begin{figure*}
    \centering
    \begin{minipage}{0.49\linewidth}
        \centering
        \includegraphics[width=\linewidth]{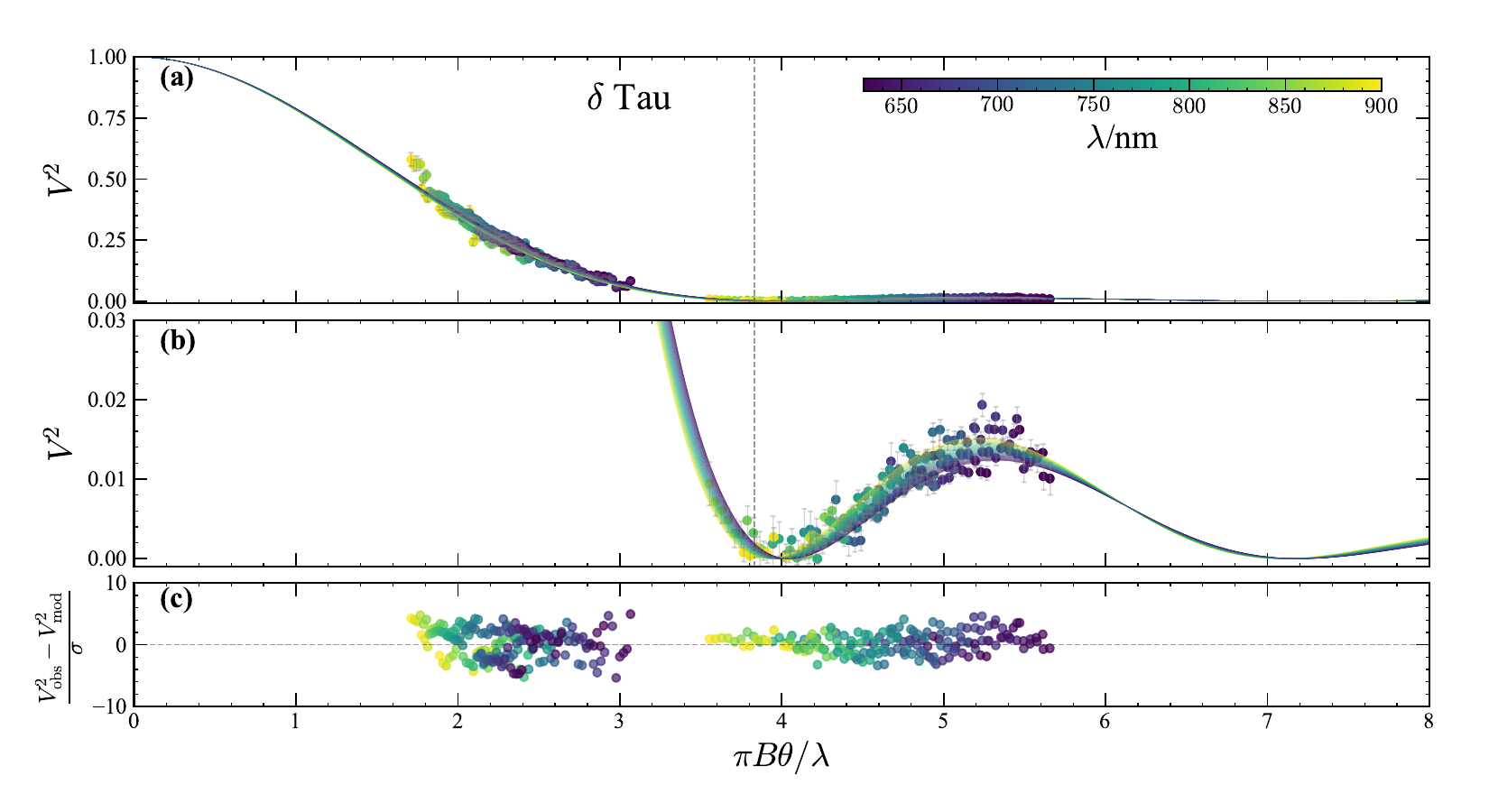}
    \end{minipage}\hfill
    \begin{minipage}{0.49\linewidth}
        \centering
        \includegraphics[width=\linewidth]{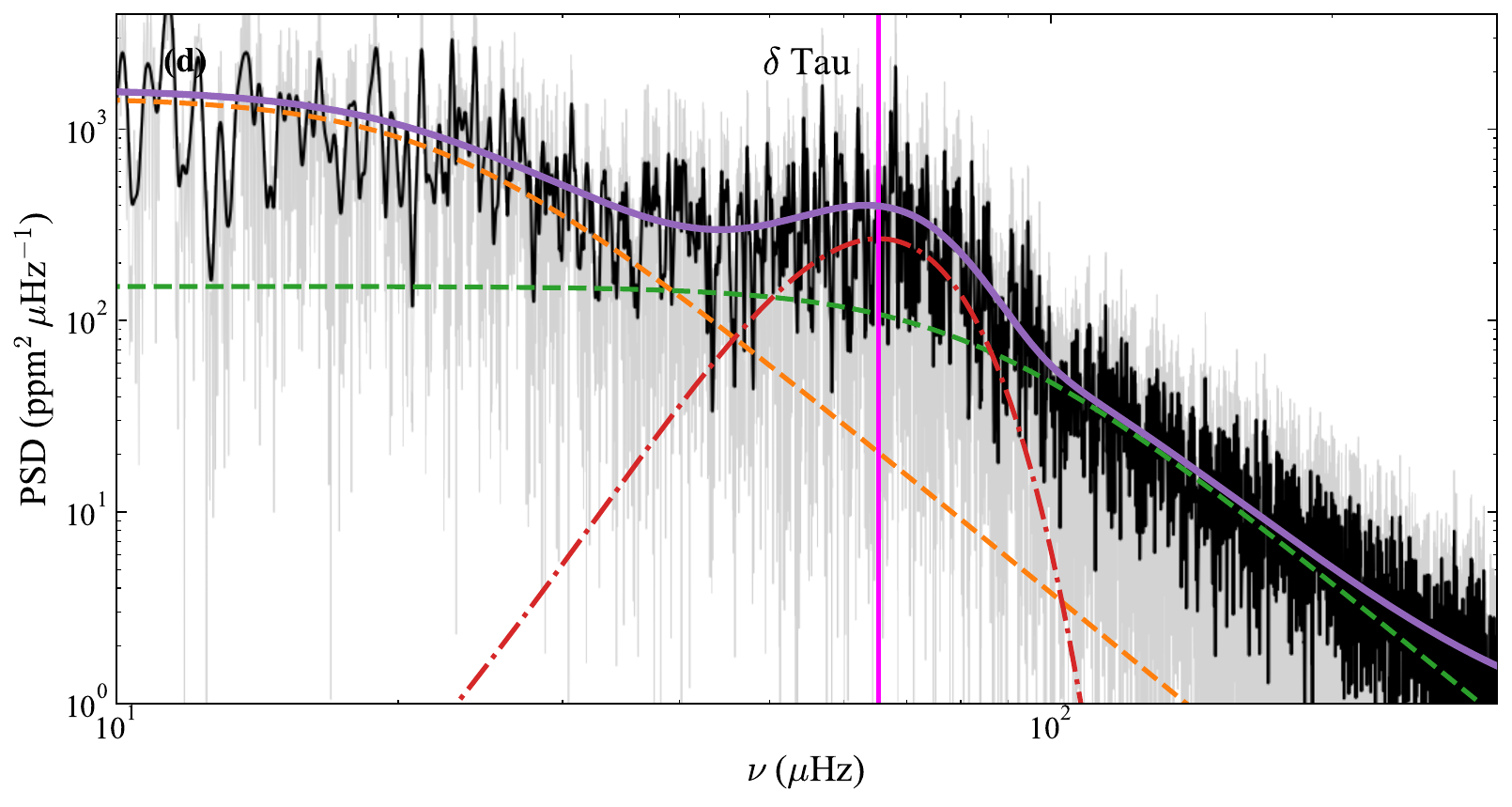}
    \end{minipage}
    \caption{Squared visibility measurements (from PAVO interferometry) and power spectrum (from \tess{} photometry) of $\delta$~Tau.}
    \label{fig:27697}
\end{figure*}

\begin{figure*}
    \centering
    \begin{minipage}{0.49\linewidth}
        \centering
        \includegraphics[width=\linewidth]{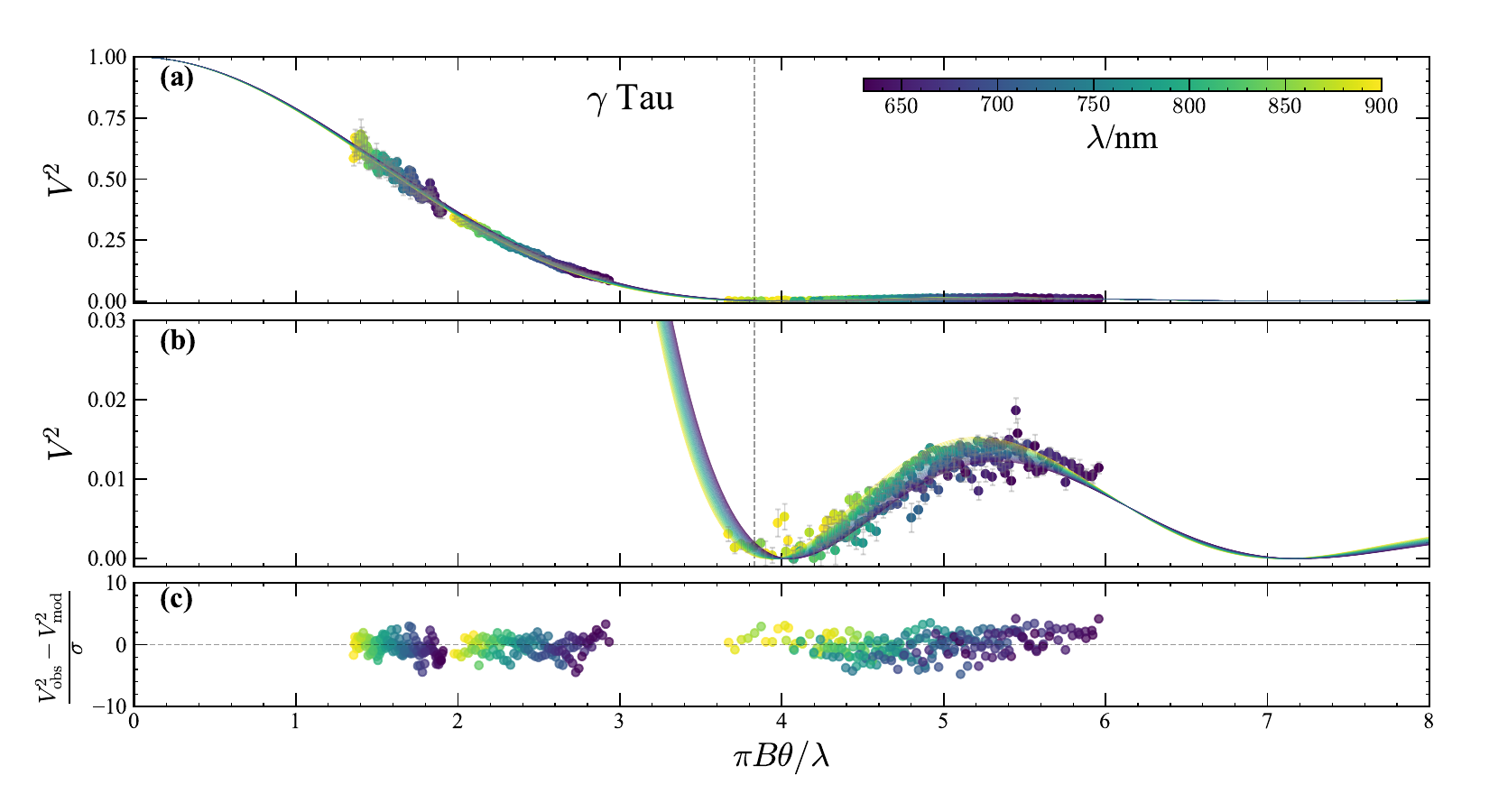}
    \end{minipage}\hfill
    \begin{minipage}{0.49\linewidth}
        \centering
        \includegraphics[width=\linewidth]{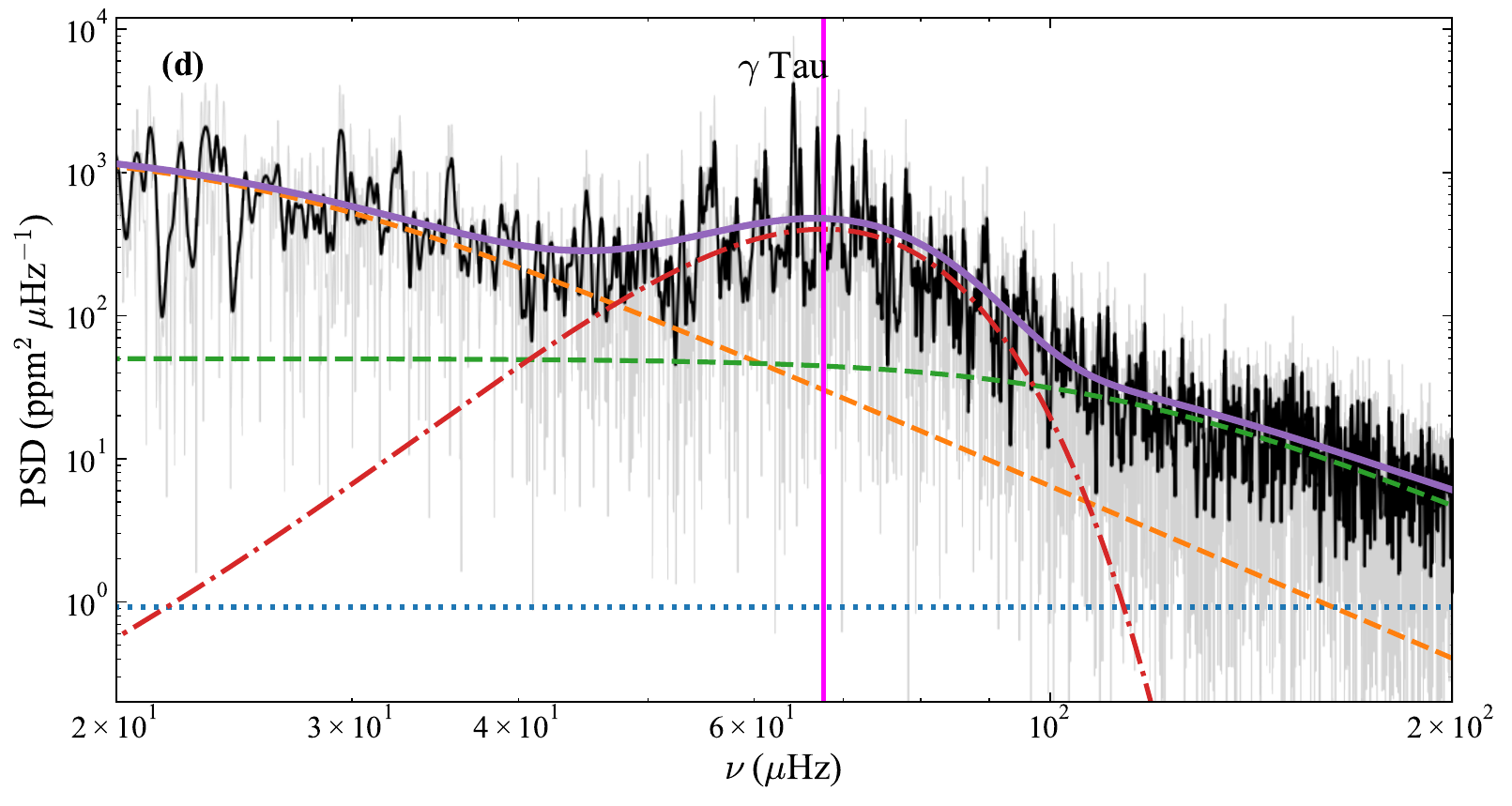}
    \end{minipage}
    \caption{Squared visibility measurements (from PAVO interferometry) and power spectrum (from \tess{} photometry) of $\gamma$~Tau.}
    \label{fig:27371}
\end{figure*}

\begin{figure*}
    \centering
    \begin{minipage}{0.49\linewidth}
        \centering
        \includegraphics[width=\linewidth]{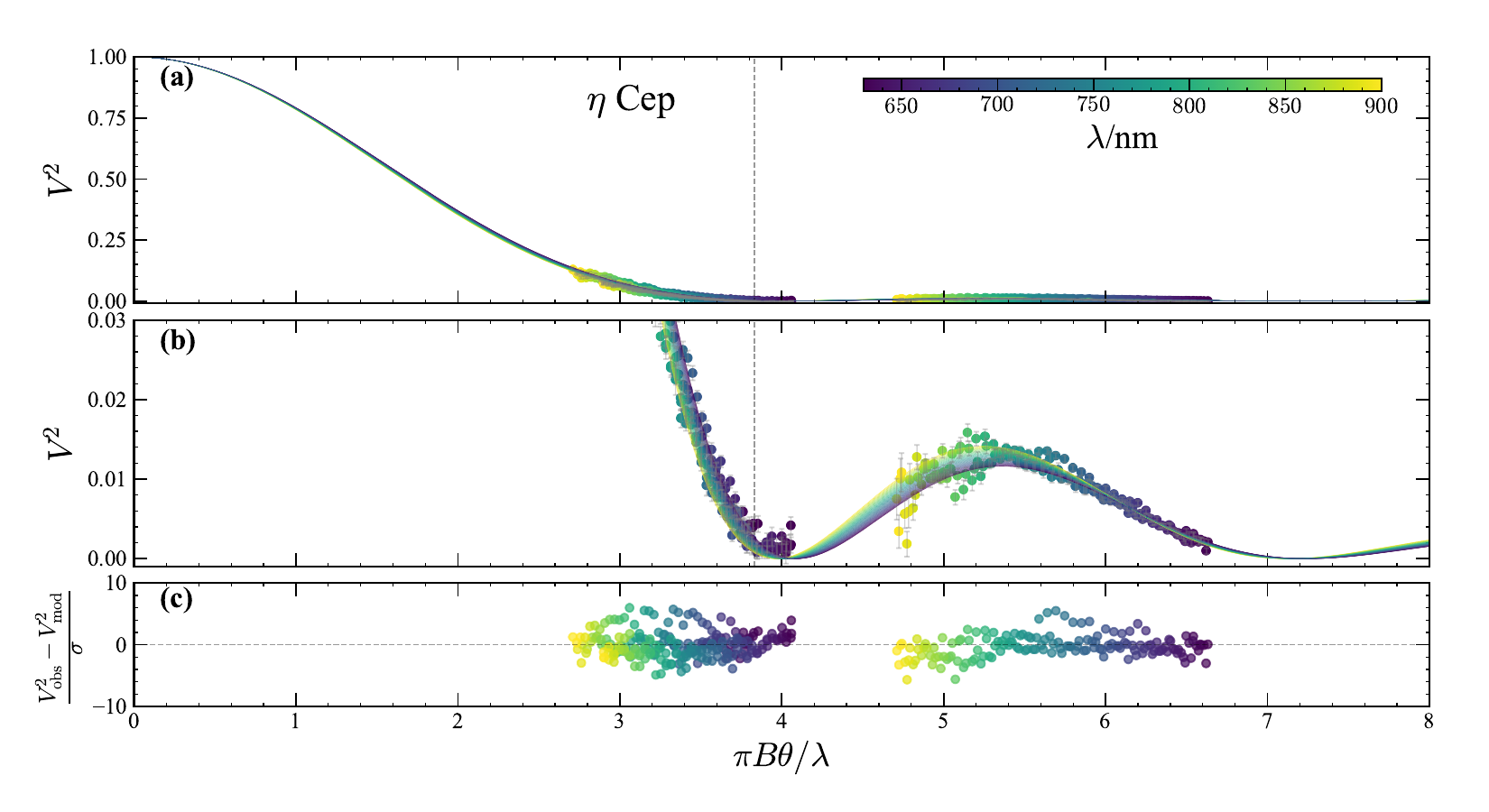}
    \end{minipage}\hfill
    \begin{minipage}{0.49\linewidth}
        \centering
        \includegraphics[width=\linewidth]{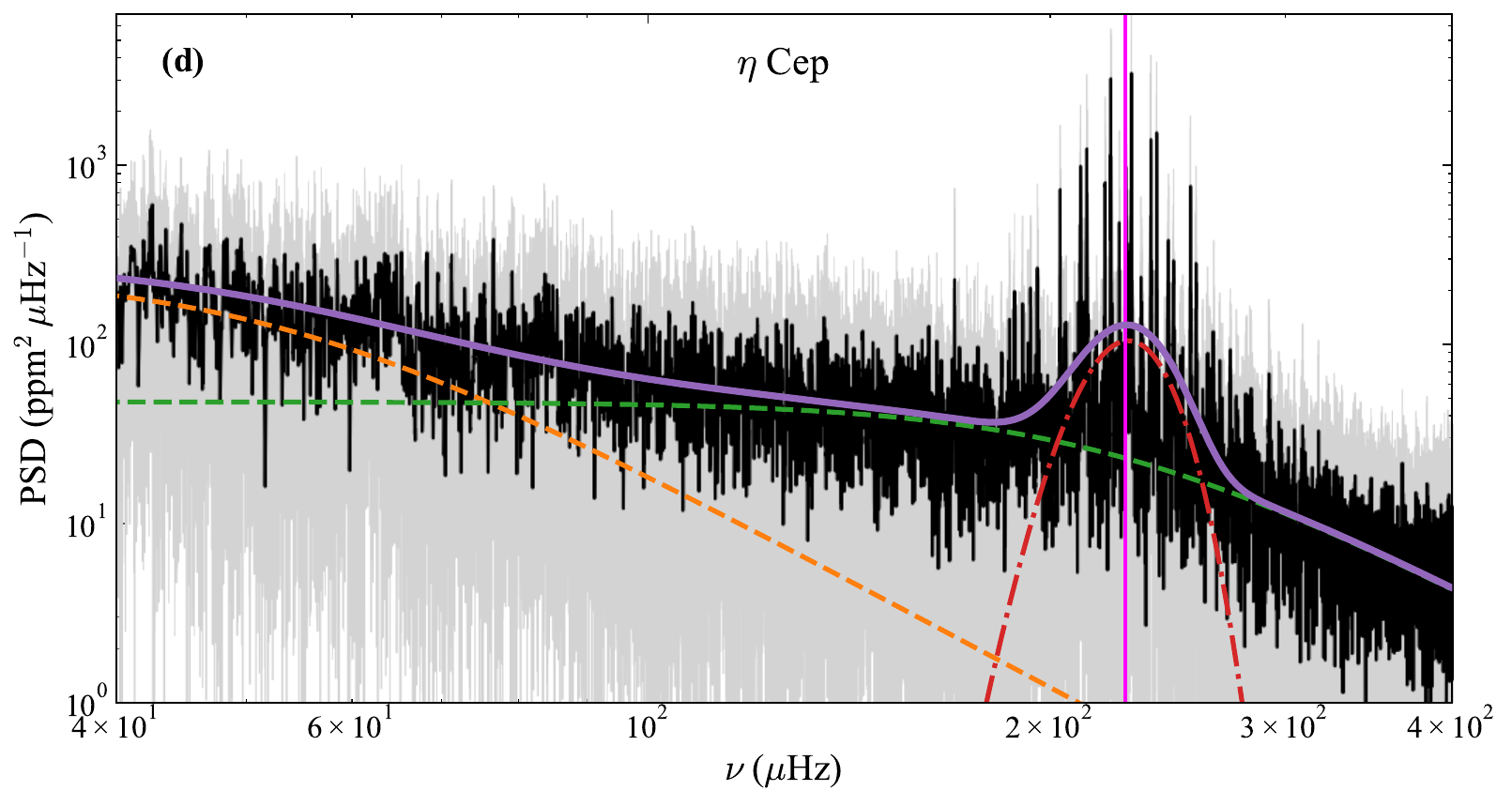}
    \end{minipage}
    \caption{Squared visibility measurements (from PAVO interferometry) and power spectrum (from \tess{} photometry) of $\eta$~Cep.}
    \label{fig:198149}
\end{figure*}

\begin{figure*}
    \centering
    \begin{minipage}{0.49\linewidth}
        \centering
        \includegraphics[width=\linewidth]{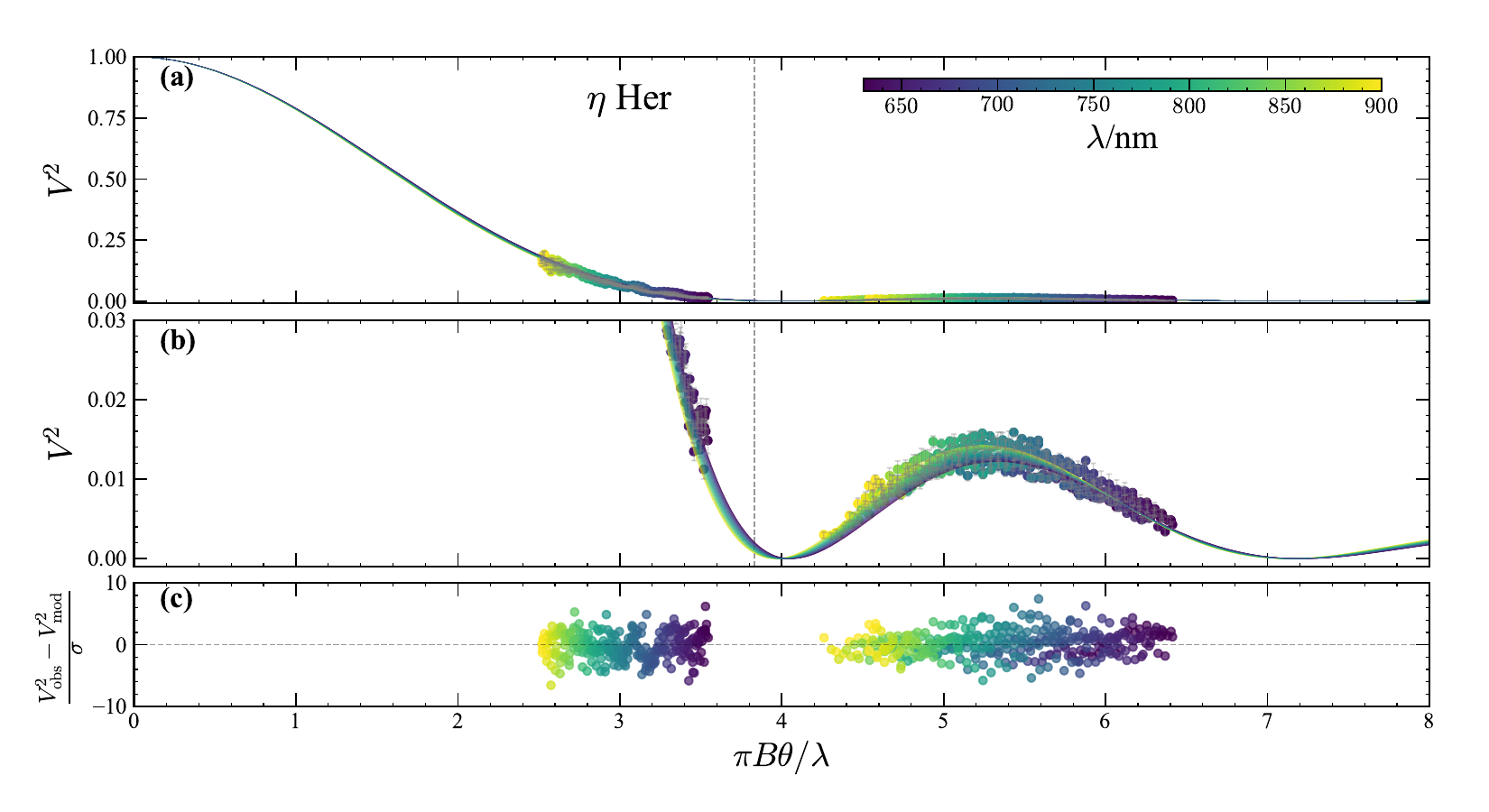}
    \end{minipage}\hfill
    \begin{minipage}{0.49\linewidth}
        \centering
        \includegraphics[width=\linewidth]{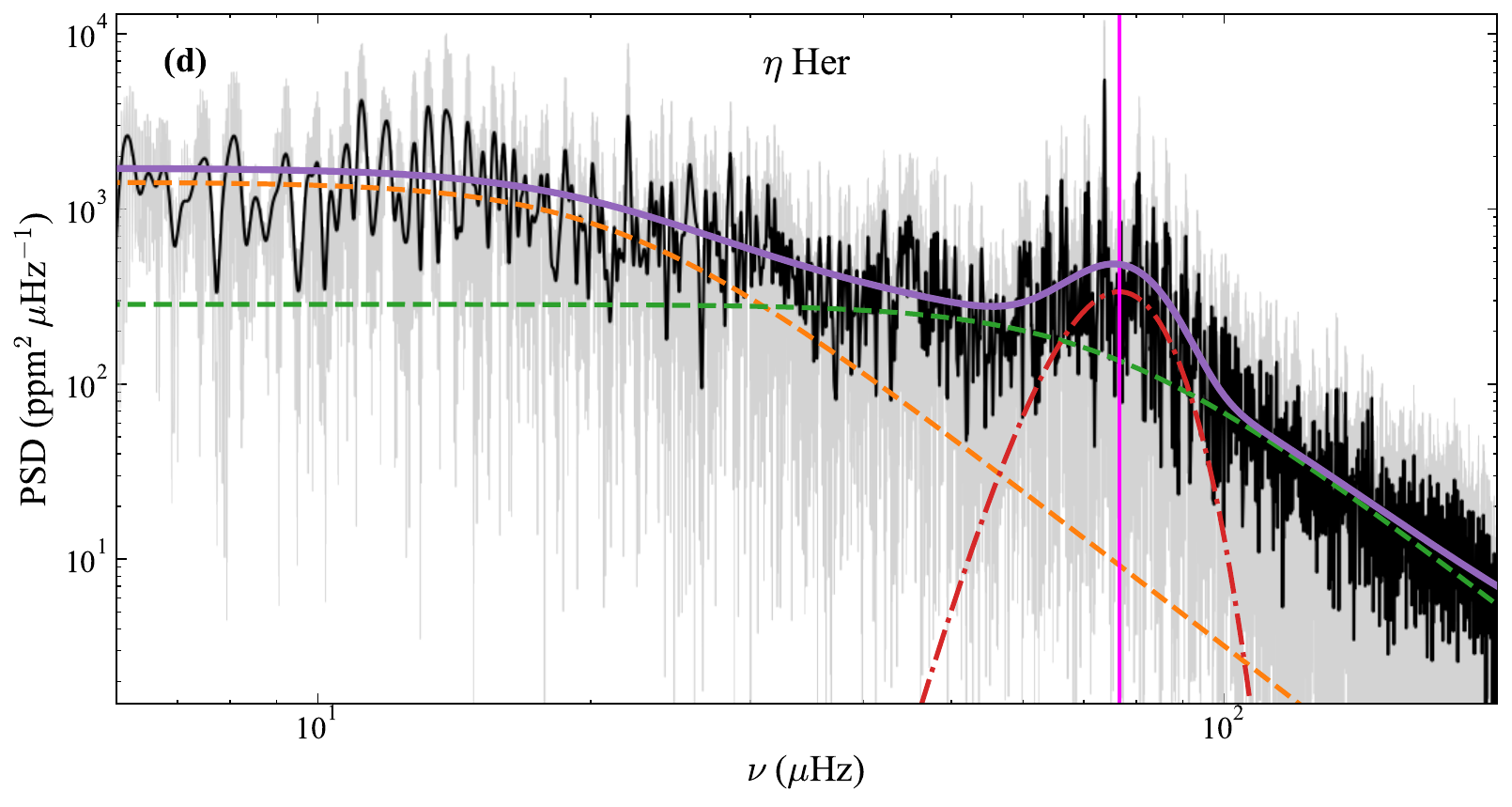}
    \end{minipage}
    \caption{Squared visibility measurements (from PAVO interferometry) and power spectrum (from \tess{} photometry) of $\eta$~Her.}
    \label{fig:150997}
\end{figure*}

\begin{figure*}
    \centering
    \begin{minipage}{0.49\linewidth}
        \centering
        \includegraphics[width=\linewidth]{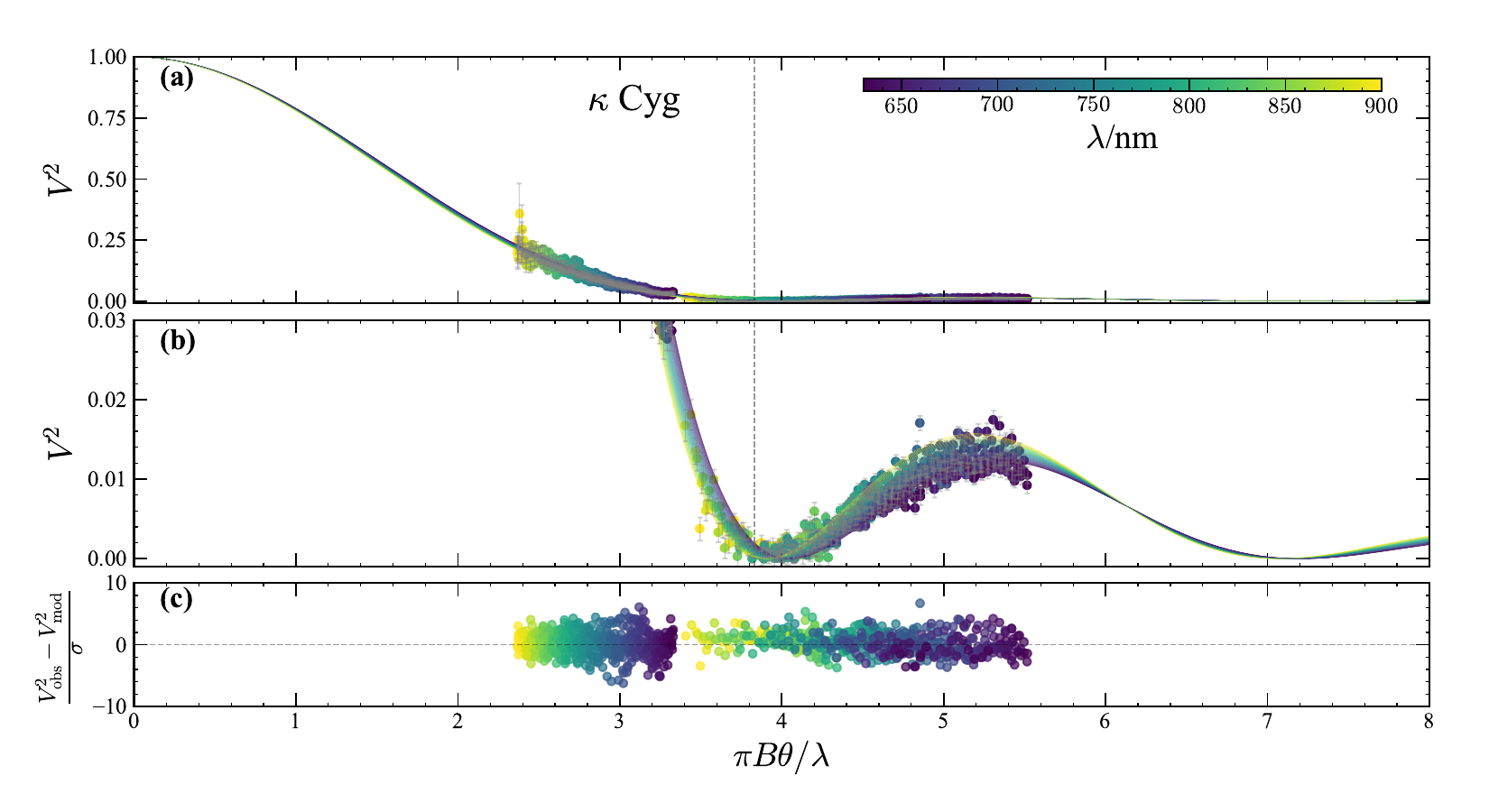}
    \end{minipage}\hfill
    \begin{minipage}{0.49\linewidth}
        \centering
        \includegraphics[width=\linewidth]{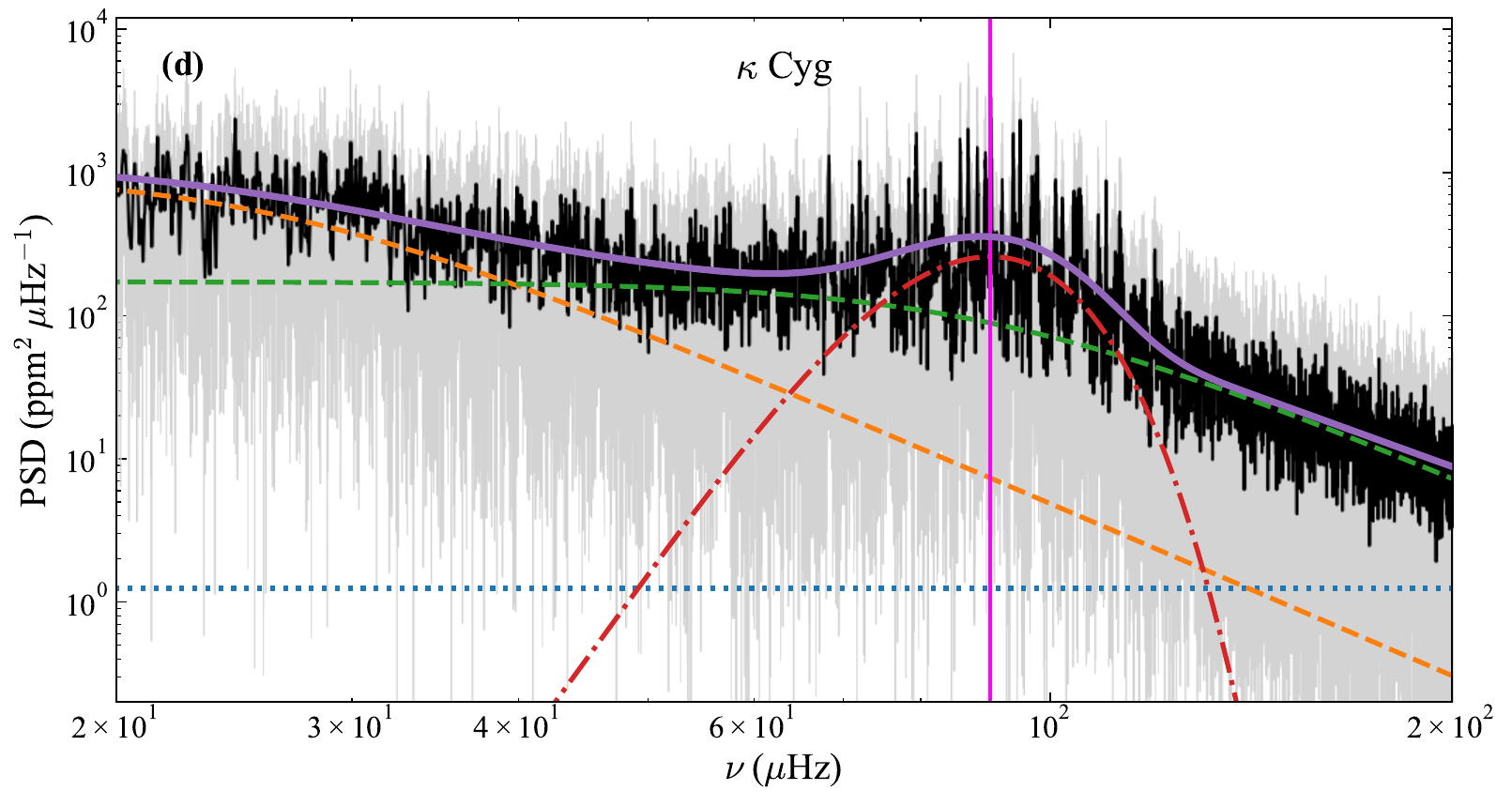}
    \end{minipage}
    \caption{Squared visibility measurements (from PAVO interferometry) and power spectrum (from \tess{} photometry) of $\kappa$~Cyg.}
    \label{fig:181276}
\end{figure*}

\begin{figure*}
    \centering
    \begin{minipage}{0.49\linewidth}
        \centering
        \includegraphics[width=\linewidth]{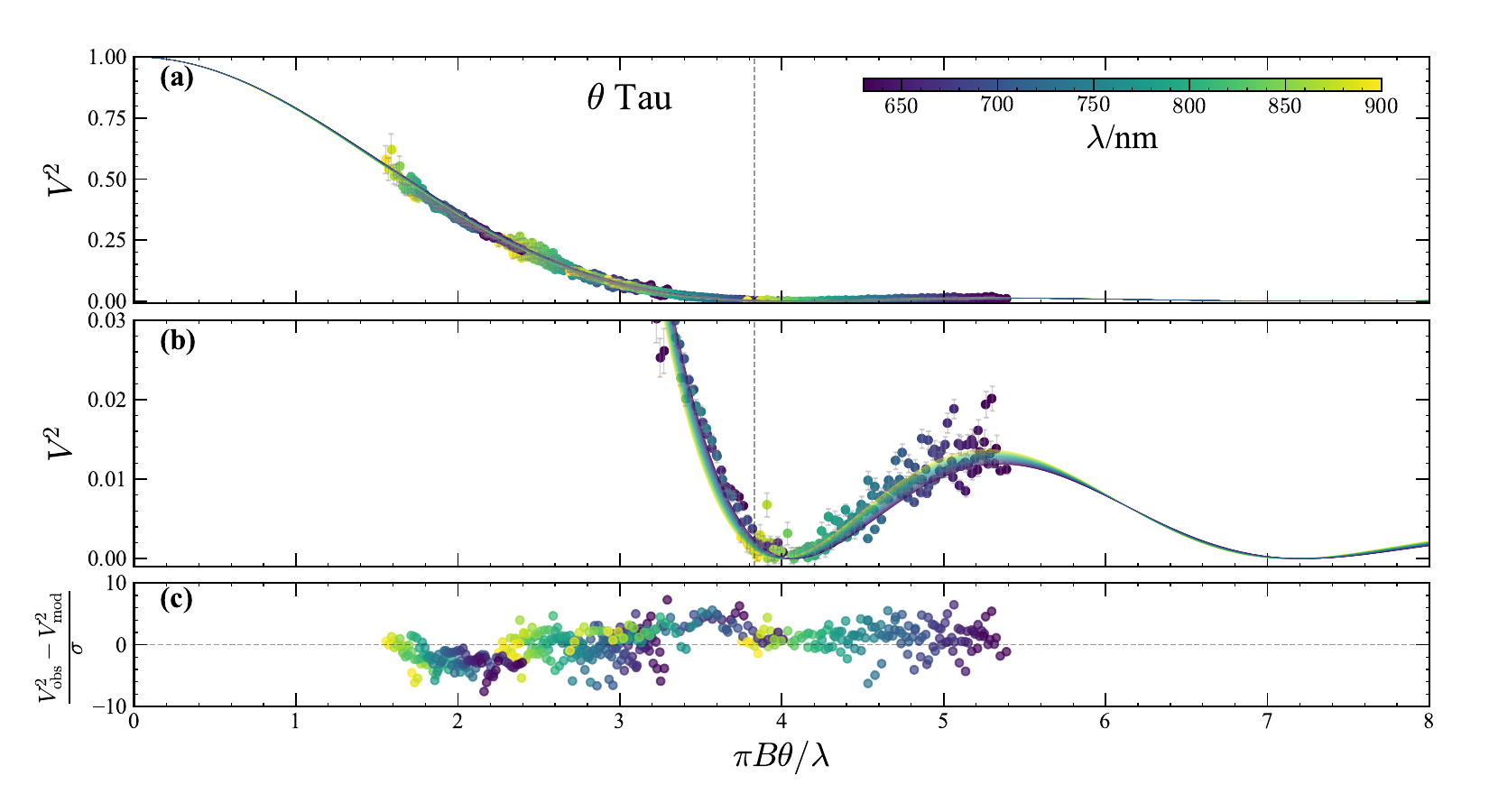}
    \end{minipage}\hfill
    \begin{minipage}{0.49\linewidth}
        \centering
        \includegraphics[width=\linewidth]{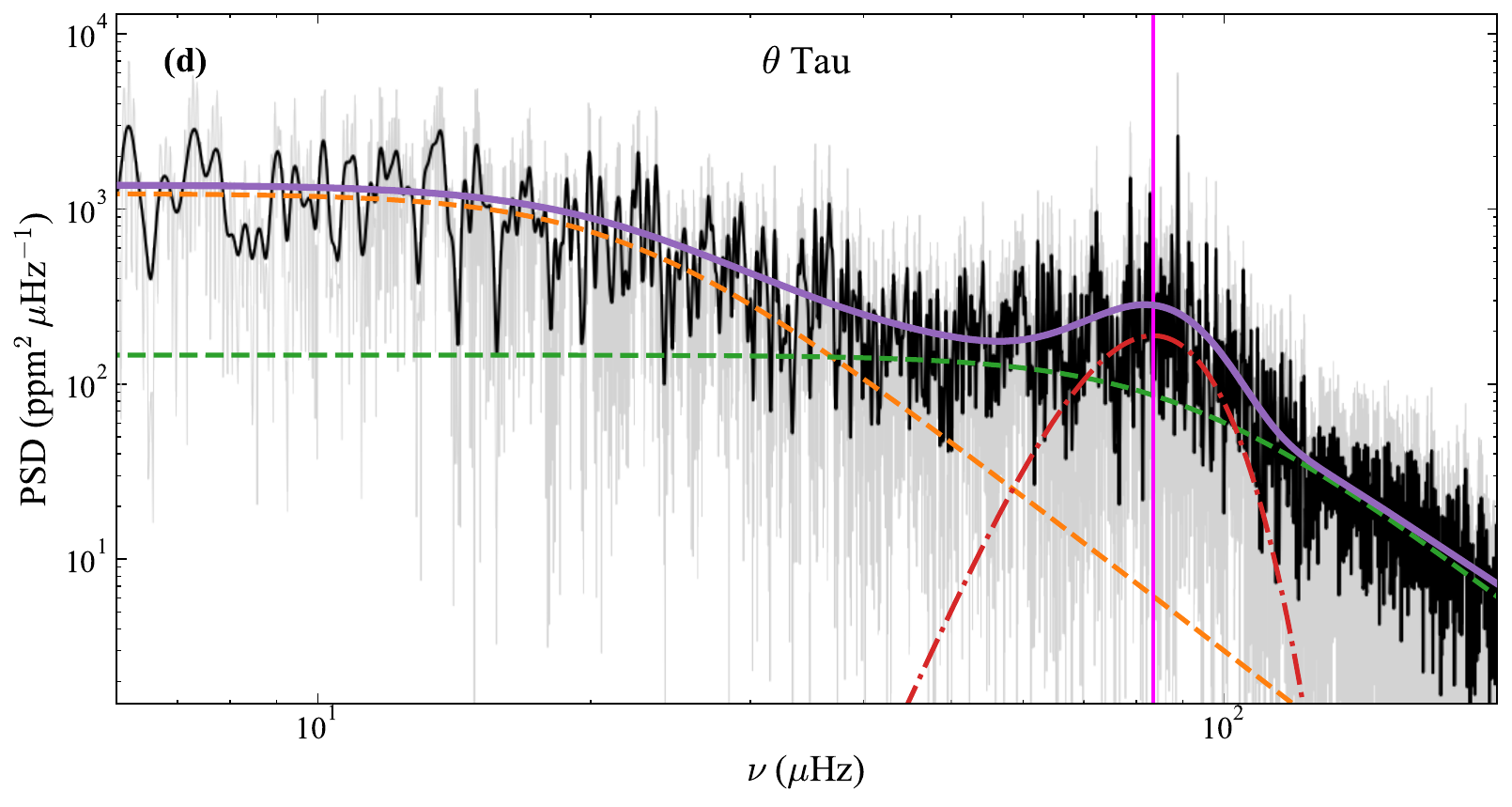}
    \end{minipage}
    \caption{Squared visibility measurements (from PAVO interferometry) and power spectrum (from \tess{} photometry) of $\theta$~Tau.}
    \label{fig:28307}
\end{figure*}

\begin{figure*}
    \centering
    \begin{minipage}{0.49\linewidth}
        \centering
        \includegraphics[width=\linewidth]{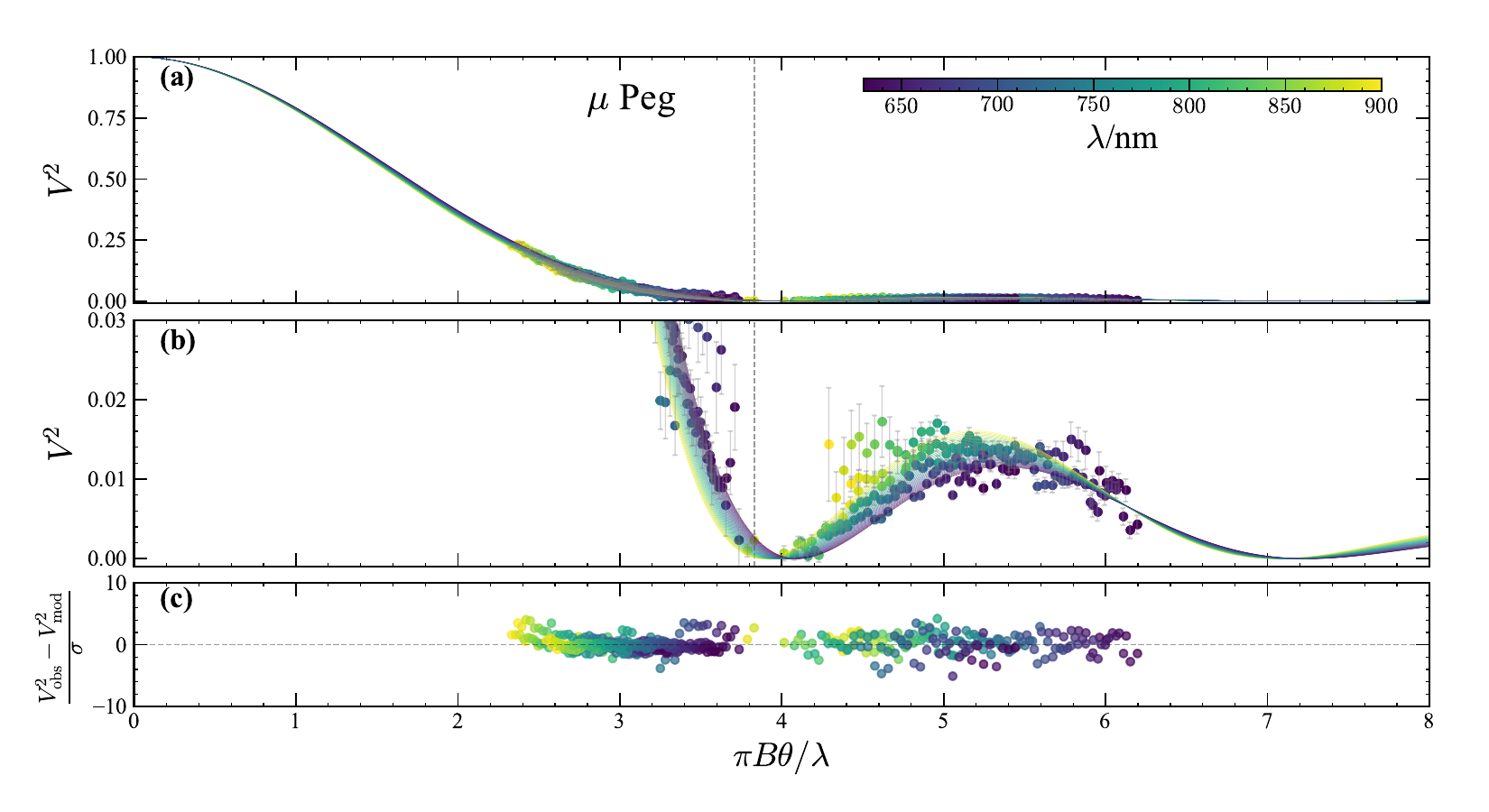}
    \end{minipage}\hfill
    \begin{minipage}{0.49\linewidth}
        \centering
        \includegraphics[width=\linewidth]{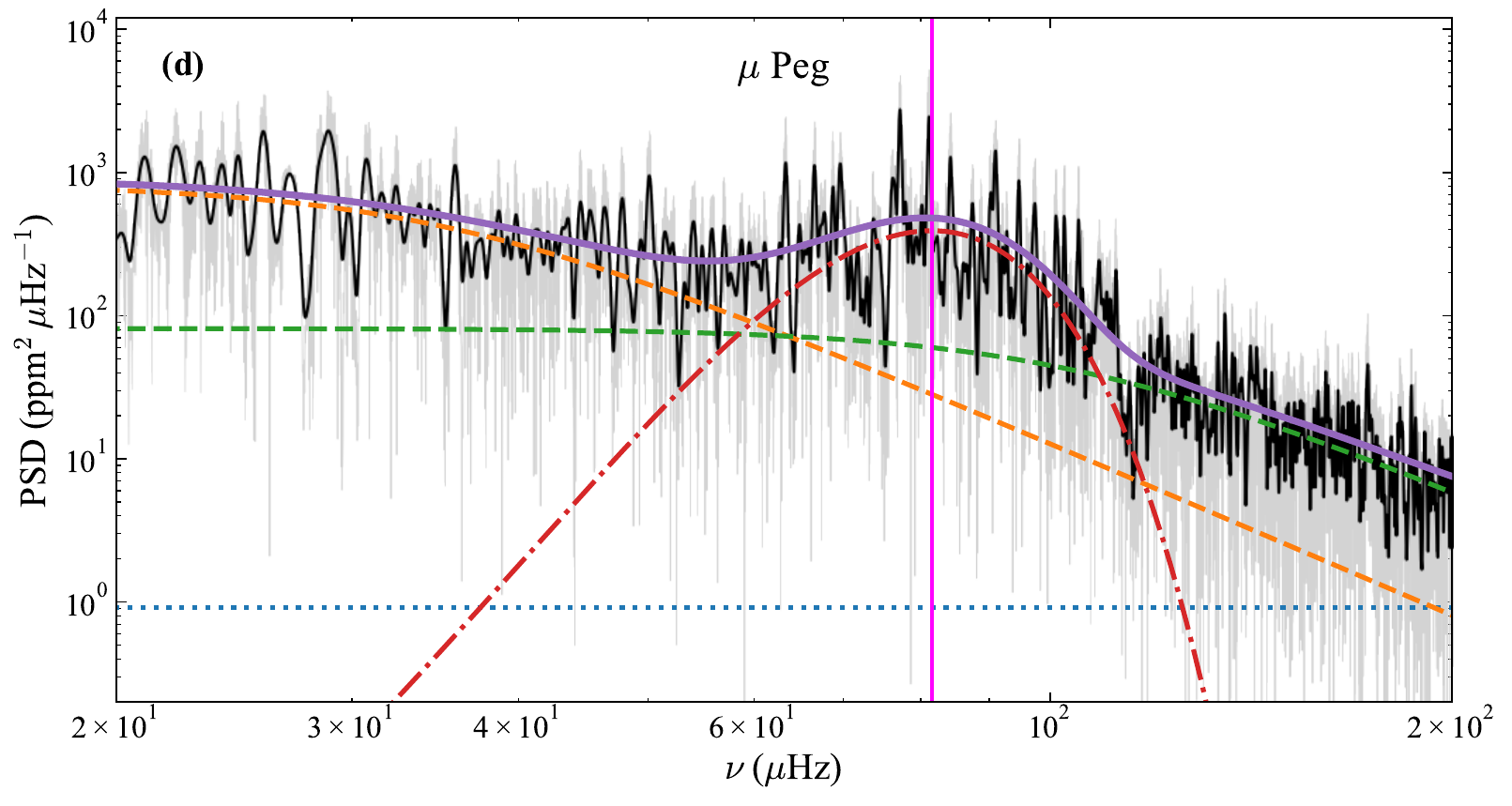}
    \end{minipage}
    \caption{Squared visibility measurements (from PAVO interferometry) and power spectrum (from \tess{} photometry) of $\mu$~Peg.}
    \label{fig:216131}
\end{figure*}

\begin{figure*}
    \centering
    \begin{minipage}{0.49\linewidth}
        \centering
        \includegraphics[width=\linewidth]{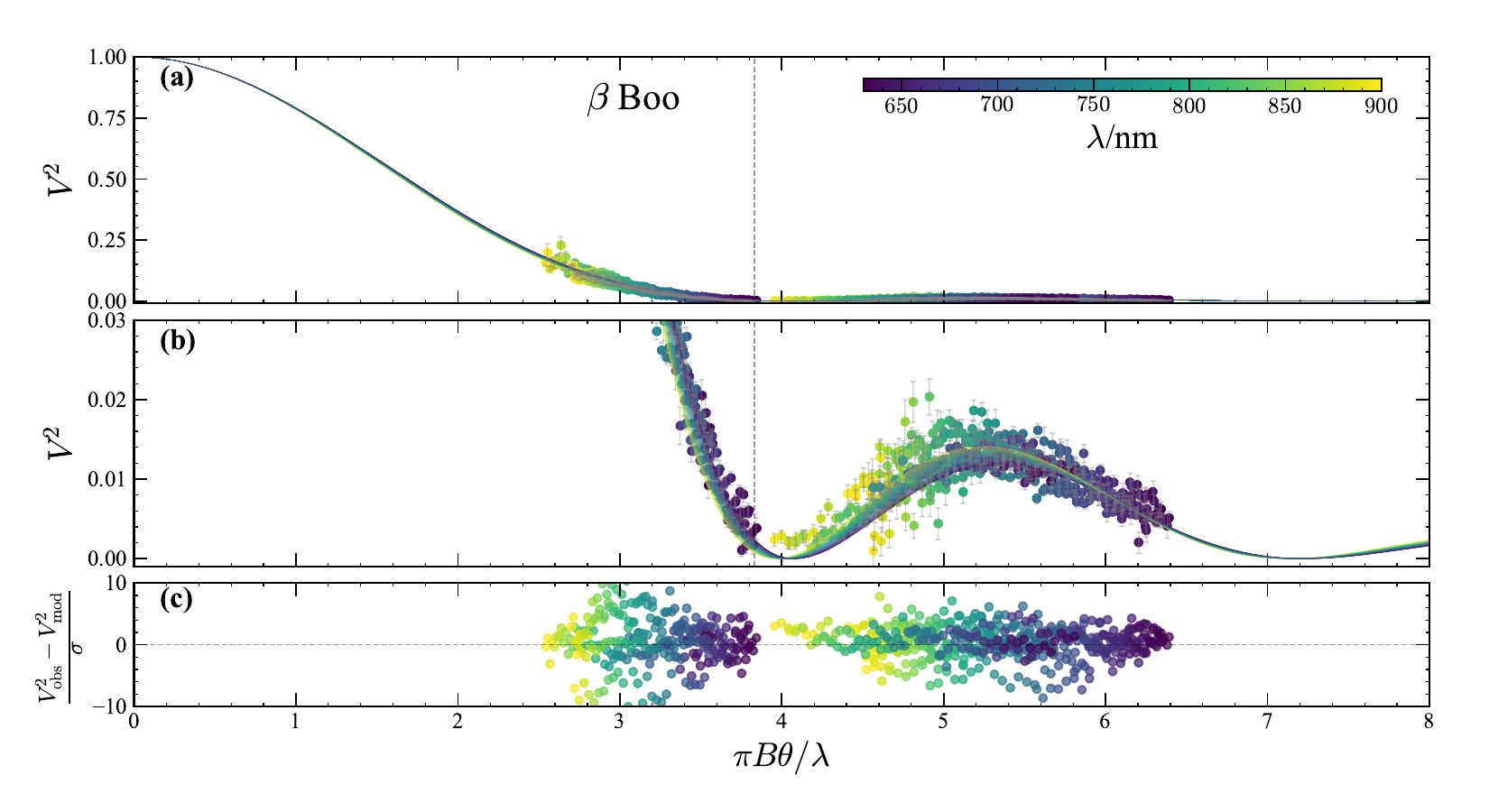}
    \end{minipage}\hfill
    \begin{minipage}{0.49\linewidth}
        \centering
        \includegraphics[width=\linewidth]{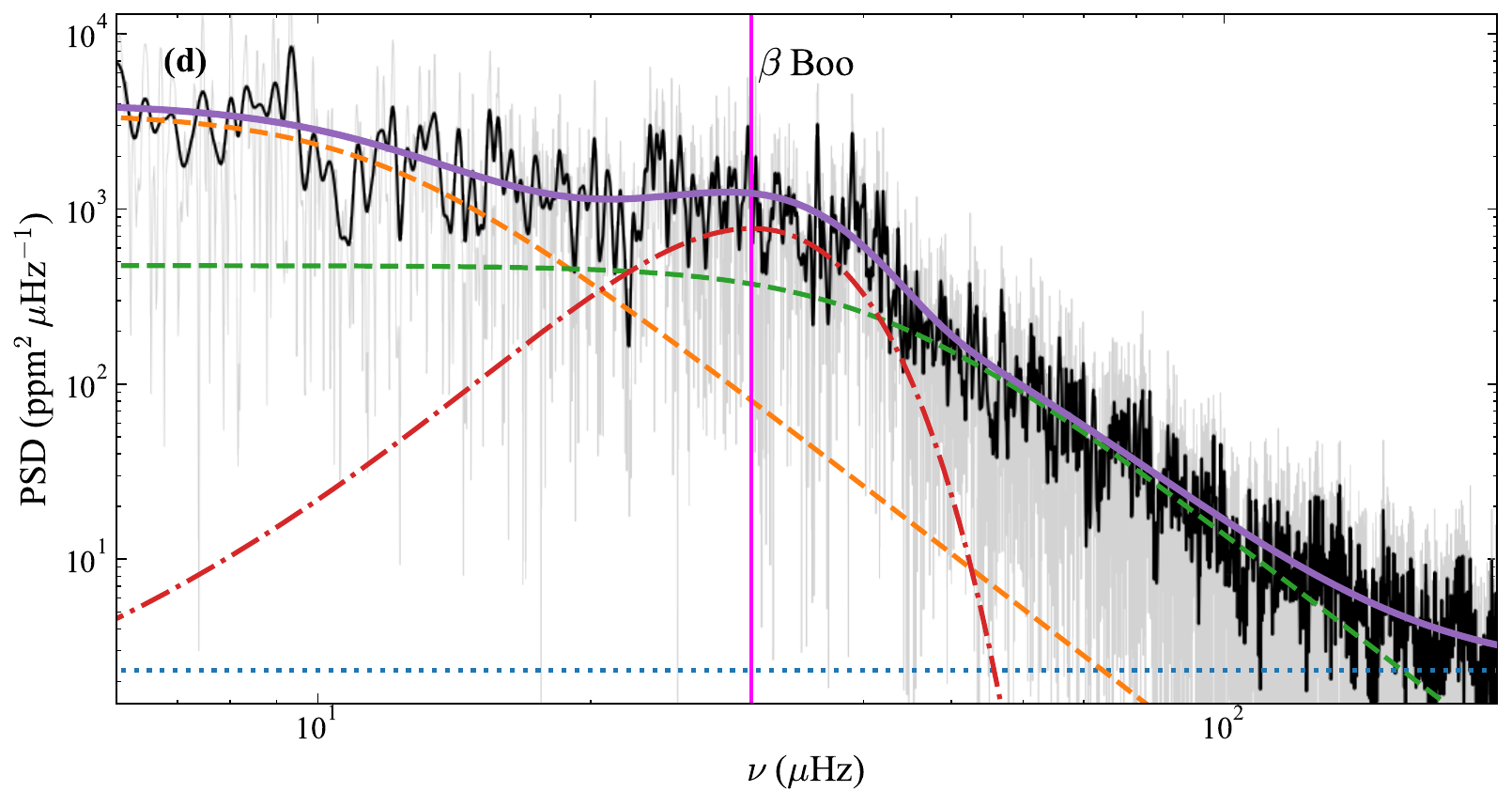}
    \end{minipage}
    \caption{Squared visibility measurements (from PAVO interferometry) and power spectrum (from \tess{} photometry) of $\beta$~Boo.}
    \label{fig:133208}
\end{figure*}

\begin{figure*}
    \centering
    \begin{minipage}{0.49\linewidth}
        \centering
        \includegraphics[width=\linewidth]{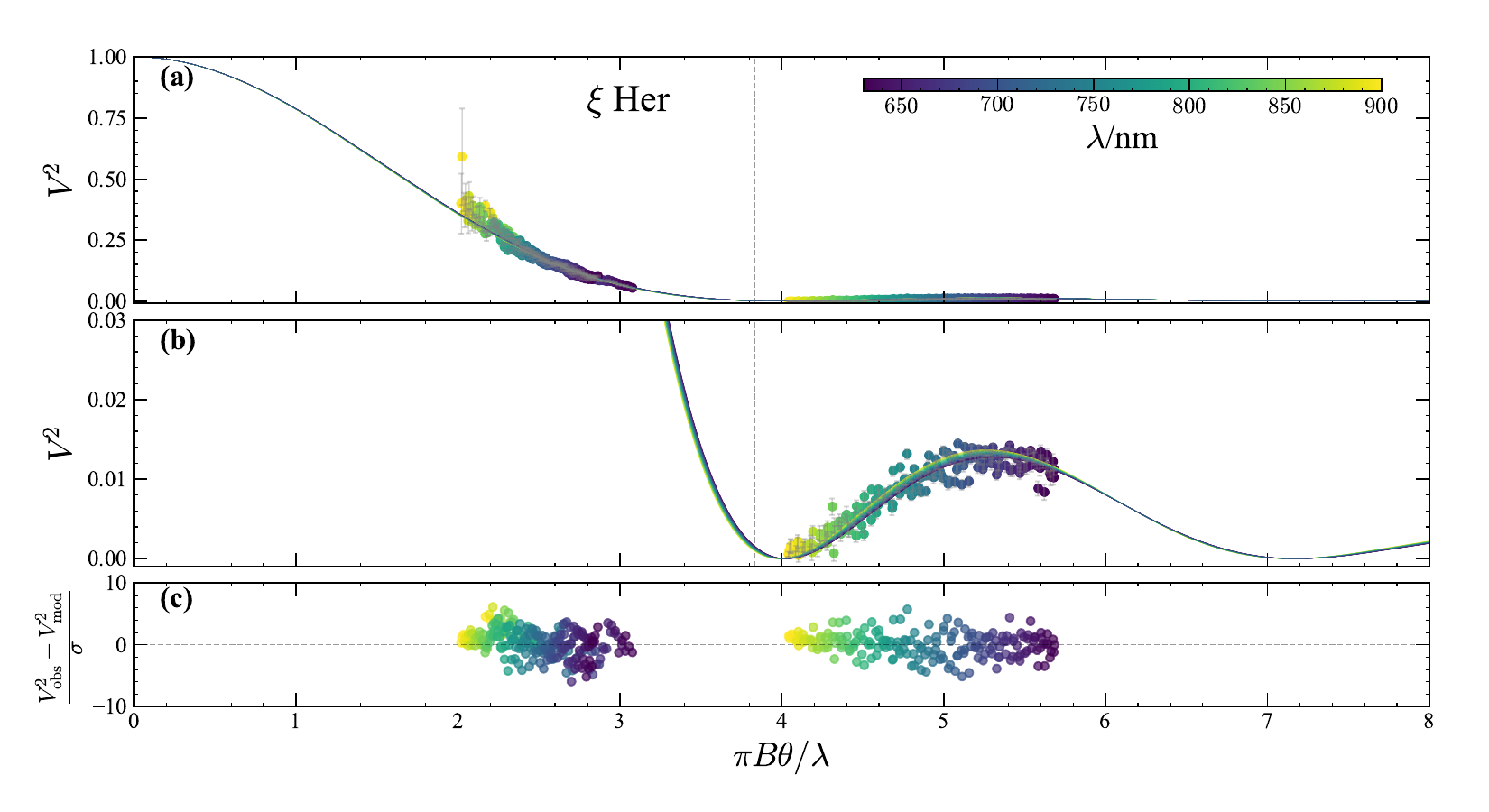}
    \end{minipage}\hfill
    \begin{minipage}{0.49\linewidth}
        \centering
        \includegraphics[width=\linewidth]{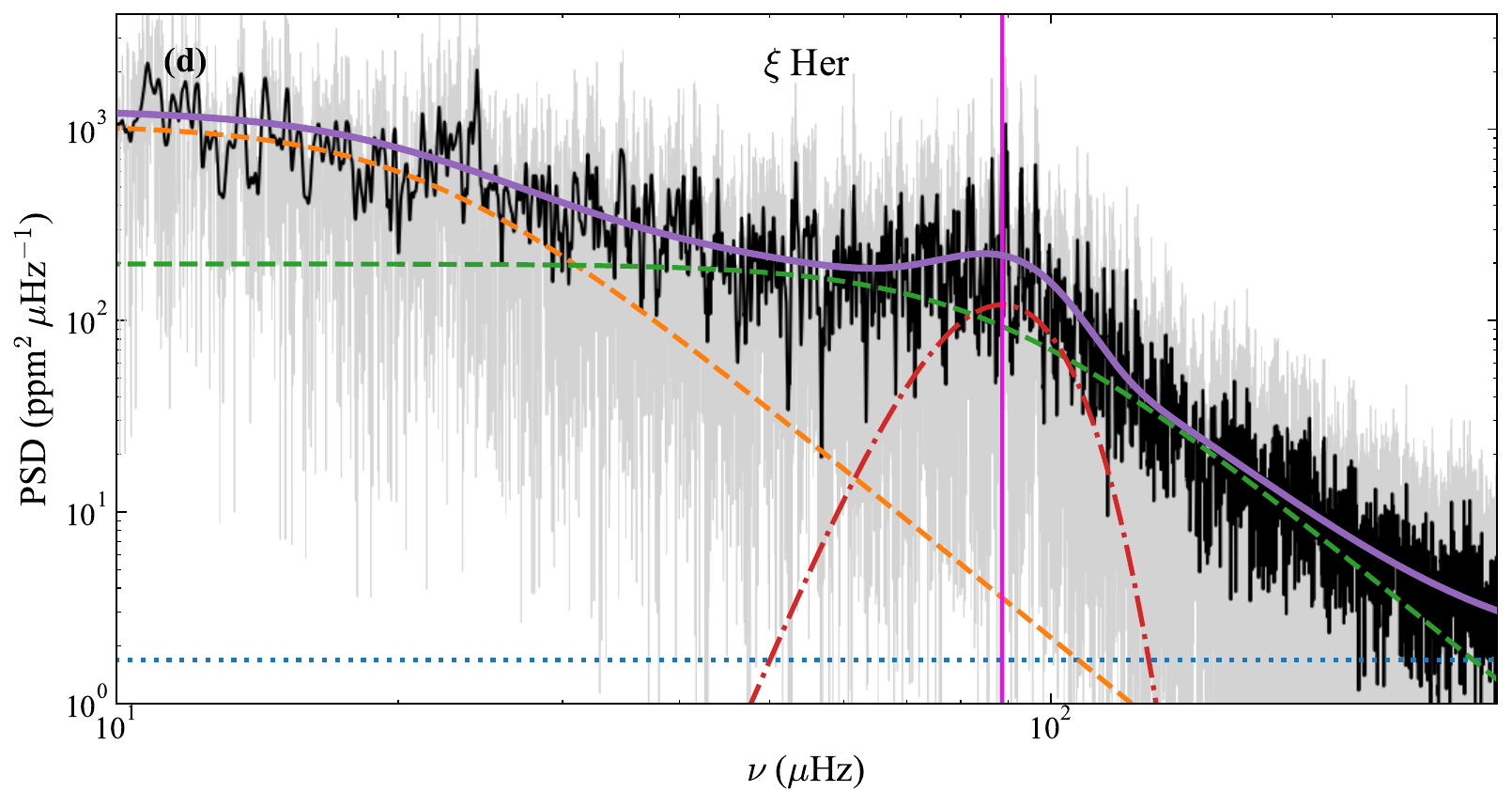}
    \end{minipage}
    \caption{Squared visibility measurements (from PAVO interferometry) and power spectrum (from \tess{} photometry) of $\xi$~Her.}
    \label{fig:163993}
\end{figure*}

\begin{figure*}
    \centering
    \begin{minipage}{0.49\linewidth}
        \centering
        \includegraphics[width=\linewidth]{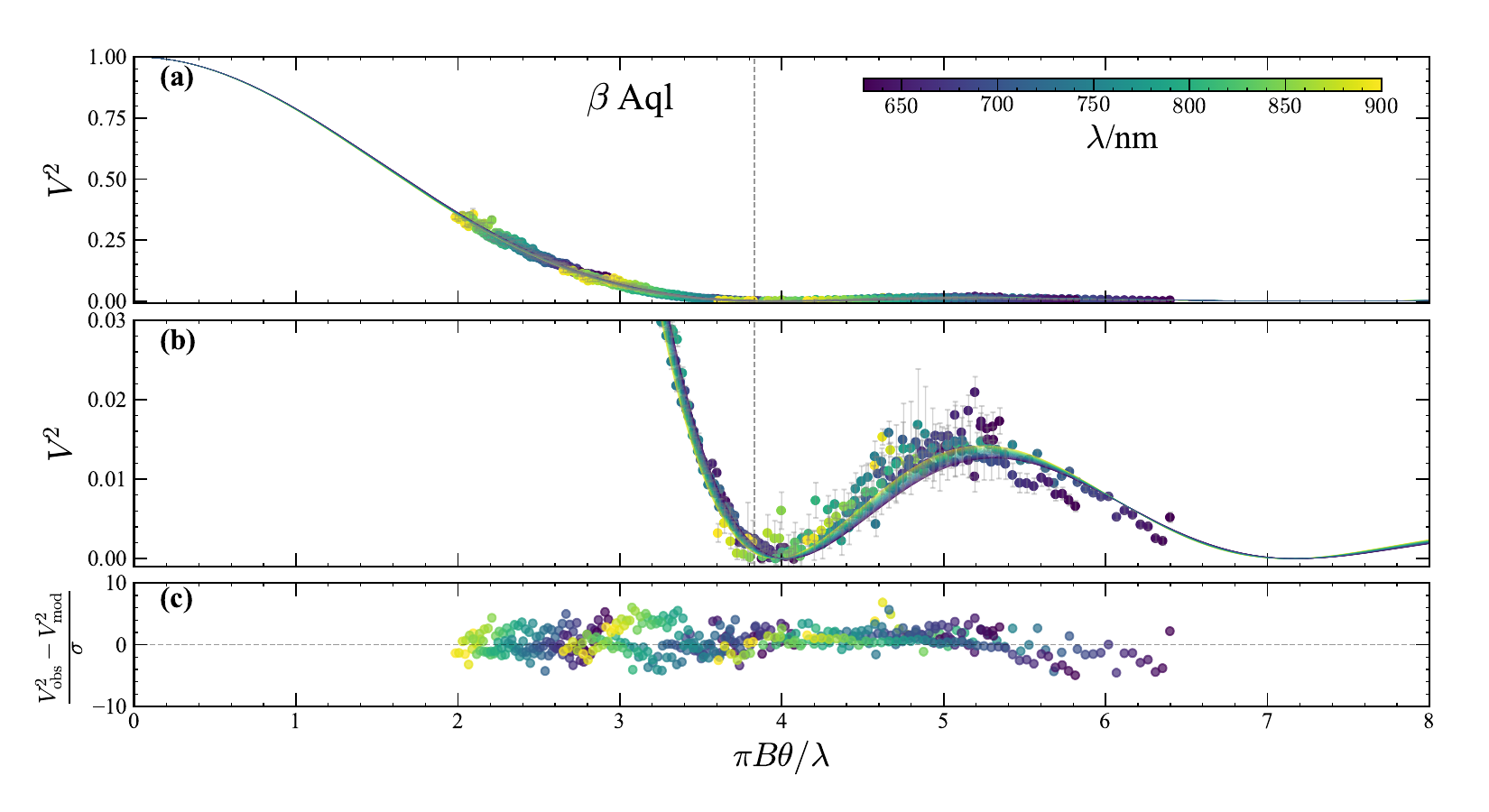}
    \end{minipage}\hfill
    \begin{minipage}{0.49\linewidth}
        \centering
        \includegraphics[width=\linewidth]{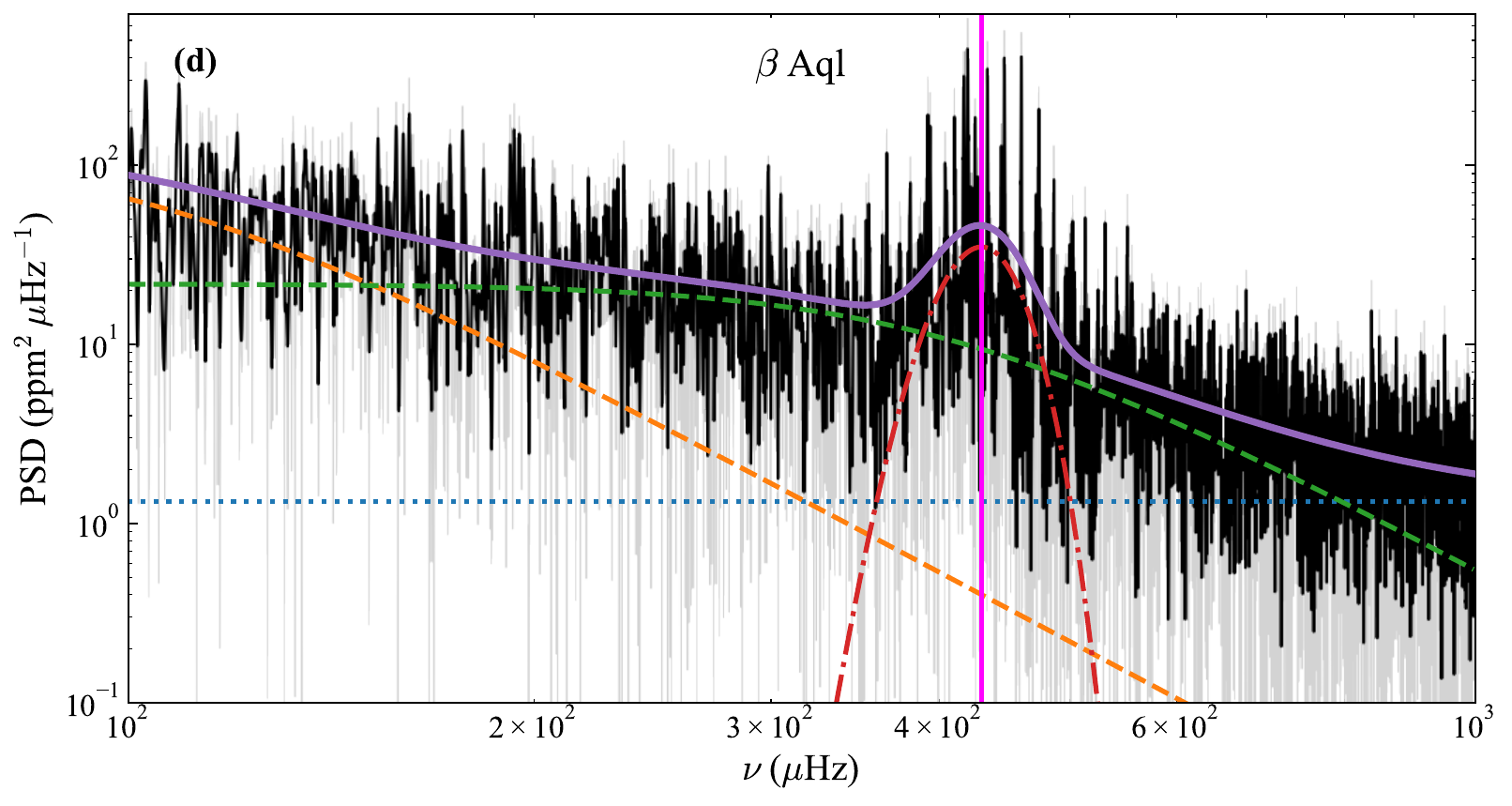}
    \end{minipage}
    \caption{Squared visibility measurements (from PAVO interferometry) and power spectrum (from \tess{} photometry) of $\beta$~Aql.}
    \label{fig:188512}
\end{figure*}

\begin{figure*}
    \centering
    \begin{minipage}{0.49\linewidth}
        \centering
        \includegraphics[width=\linewidth]{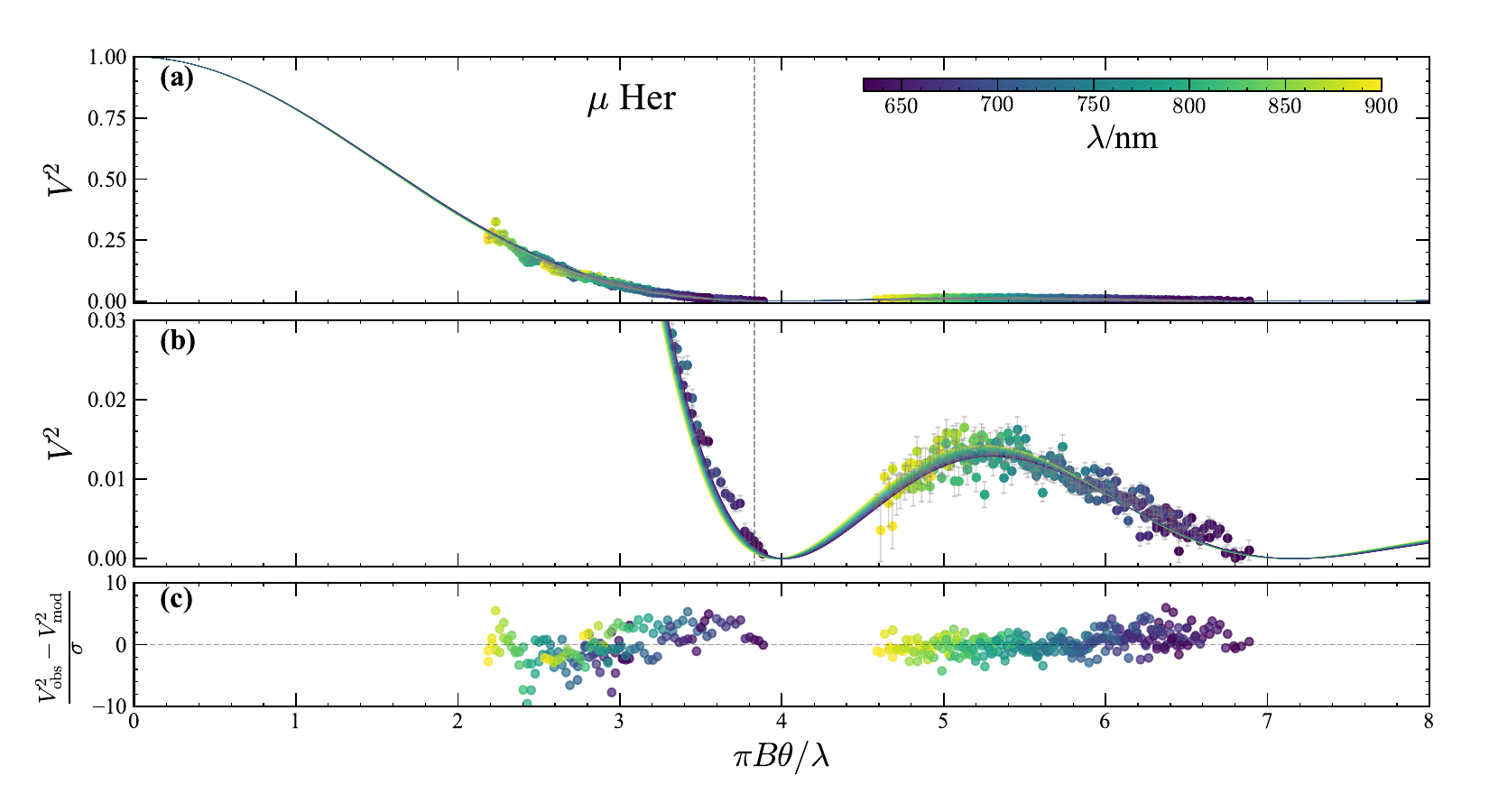}
    \end{minipage}\hfill
    \begin{minipage}{0.49\linewidth}
        \centering
        \includegraphics[width=\linewidth]{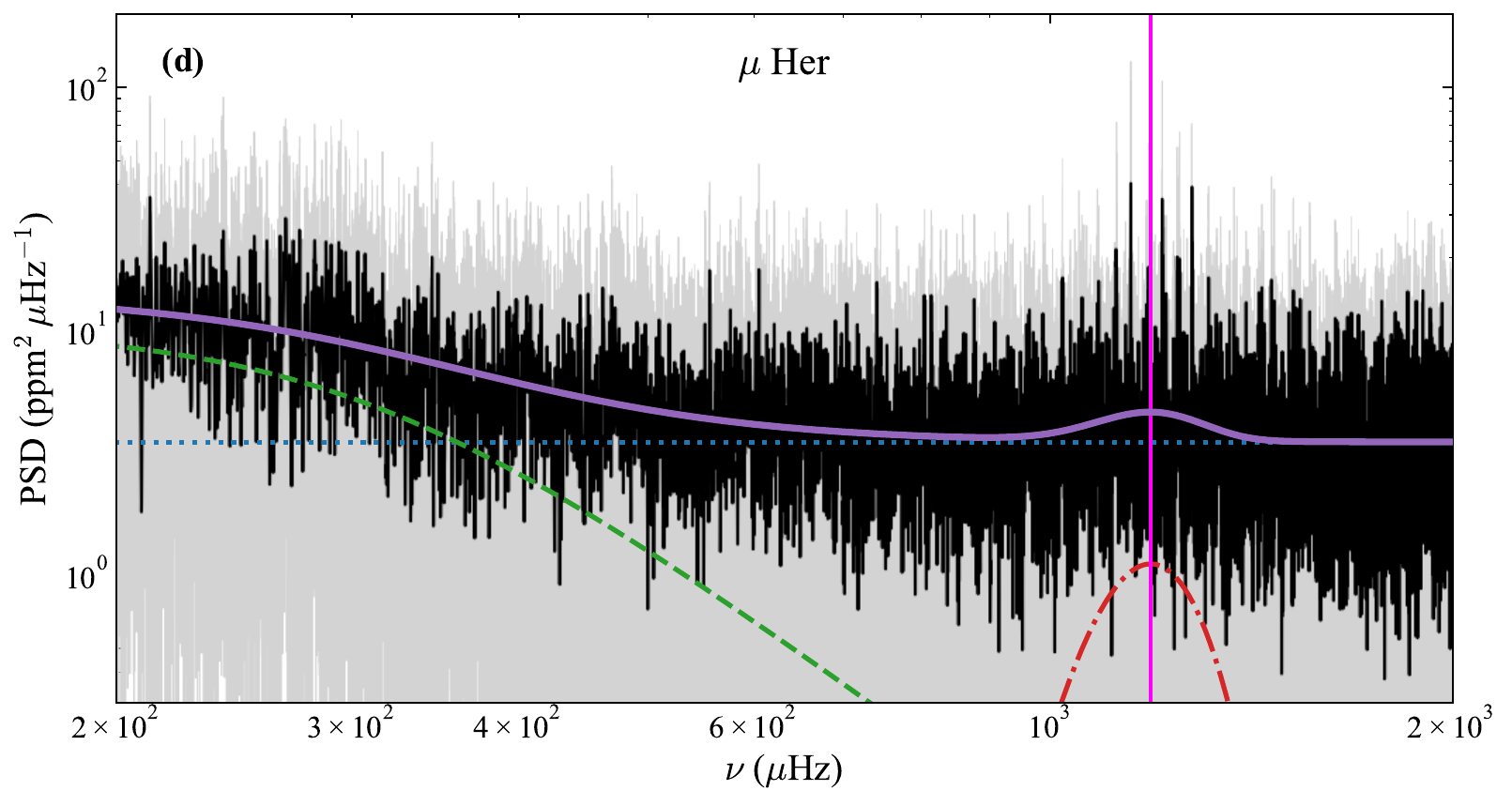}
    \end{minipage}
    \caption{Squared visibility measurements (from PAVO interferometry) and power spectrum (from \tess{} photometry) of $\mu$~Her.}
    \label{fig:161797}
\end{figure*}

\begin{figure*}
    \centering
    \begin{minipage}{0.49\linewidth}
        \centering
        \includegraphics[width=\linewidth]{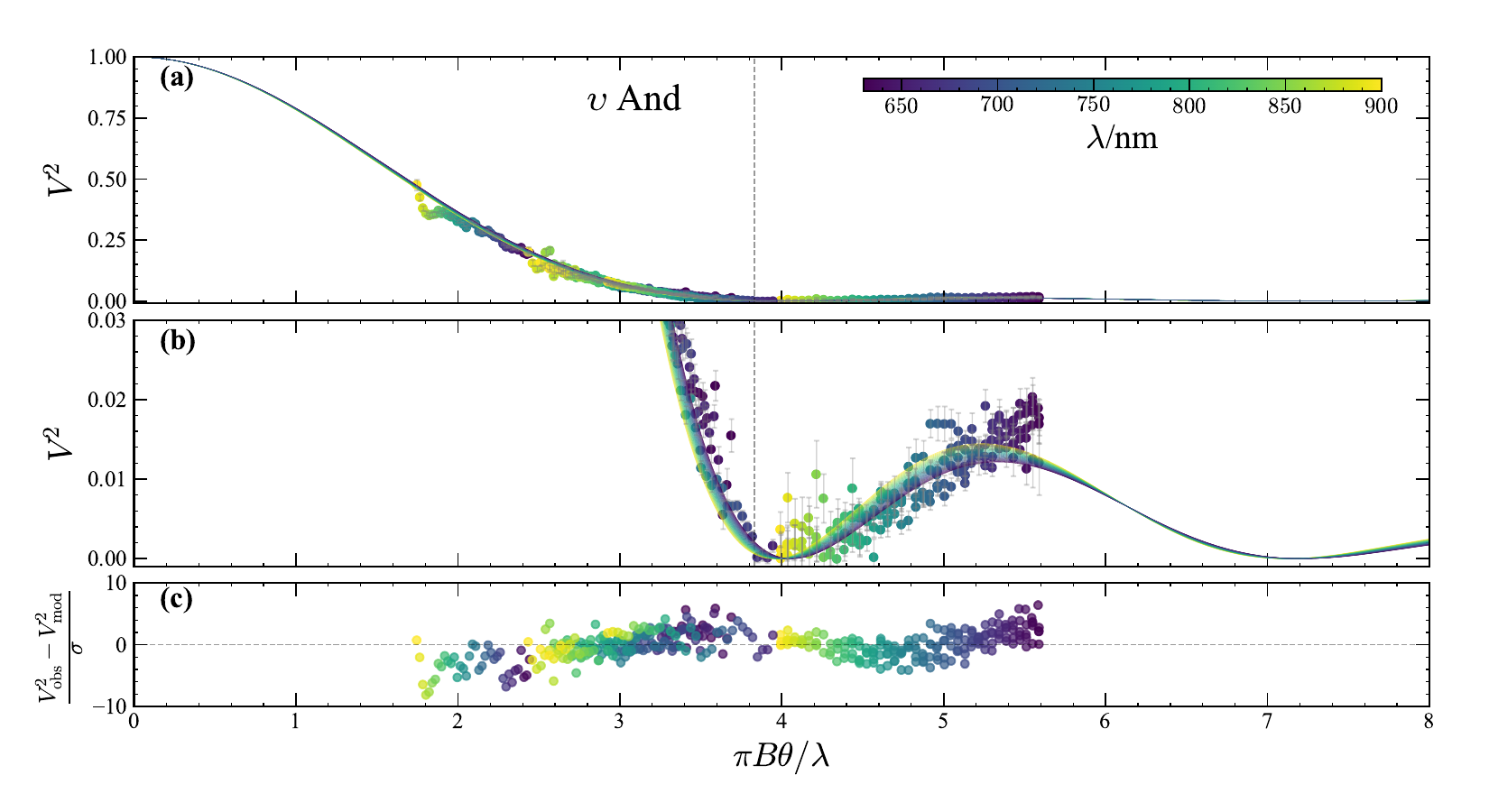}
    \end{minipage}\hfill
    \begin{minipage}{0.49\linewidth}
        \centering
        \includegraphics[width=\linewidth]{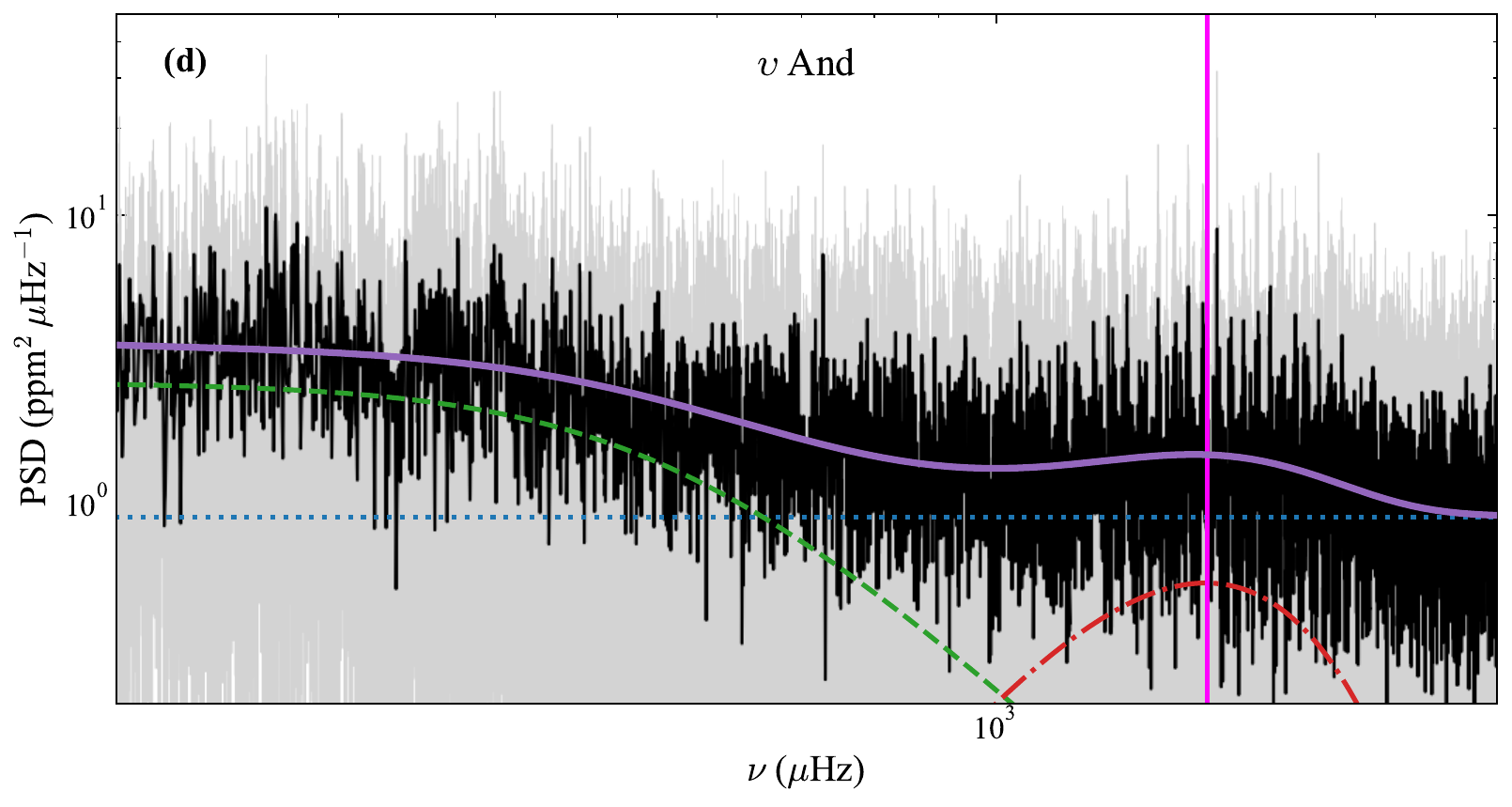}
    \end{minipage}
    \caption{Squared visibility measurements (from PAVO interferometry) and power spectrum (from \tess{} photometry) of $\upsilon$~And.}
    \label{fig:9826}
\end{figure*}


\section{Validating the linear wavelength dependence of LD}
\label{sec:linear}

\begin{figure*}
    \centering

    \begin{minipage}{0.32\linewidth}
        \centering
        \includegraphics[width=\linewidth]{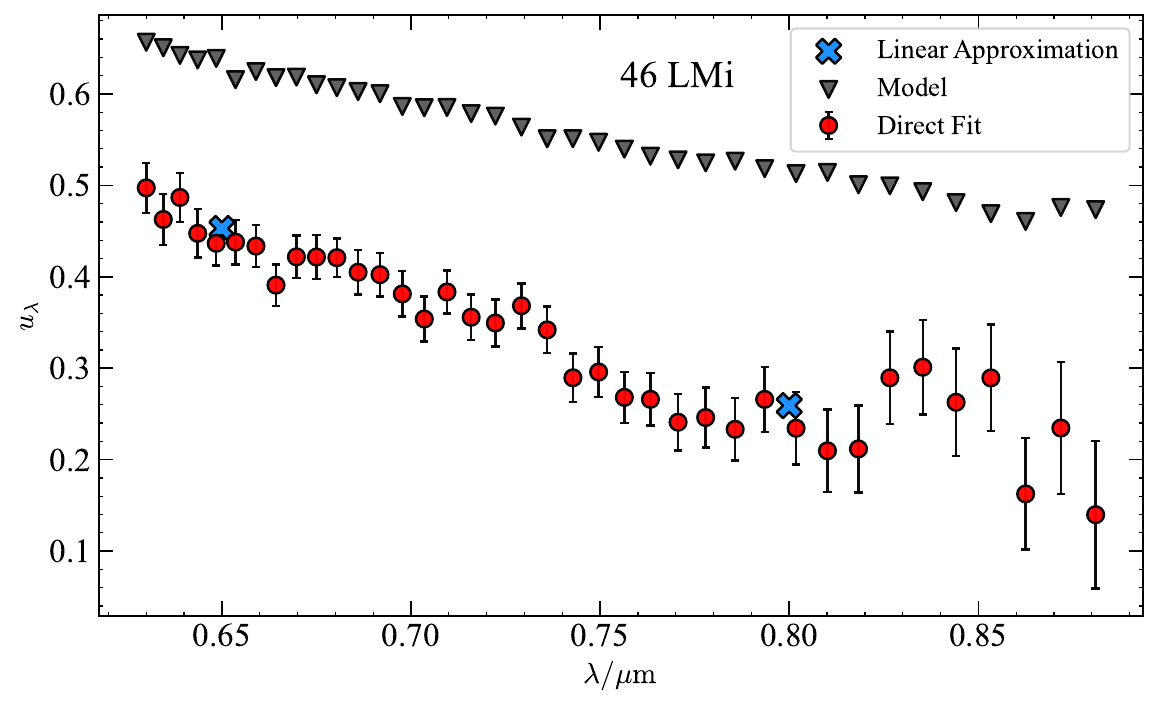}
    \end{minipage}
    \hfill
    \begin{minipage}{0.32\linewidth}
        \centering
        \includegraphics[width=\linewidth]{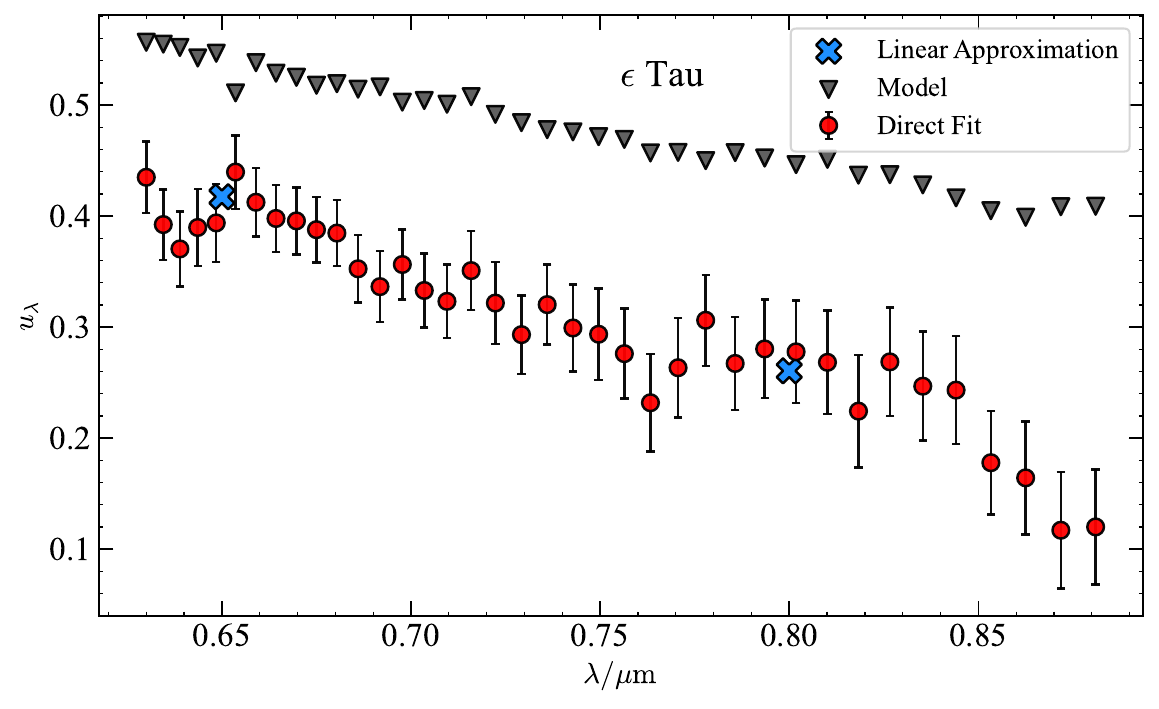}
    \end{minipage}
    \hfill
    \begin{minipage}{0.32\linewidth}
        \centering
        \includegraphics[width=\linewidth]{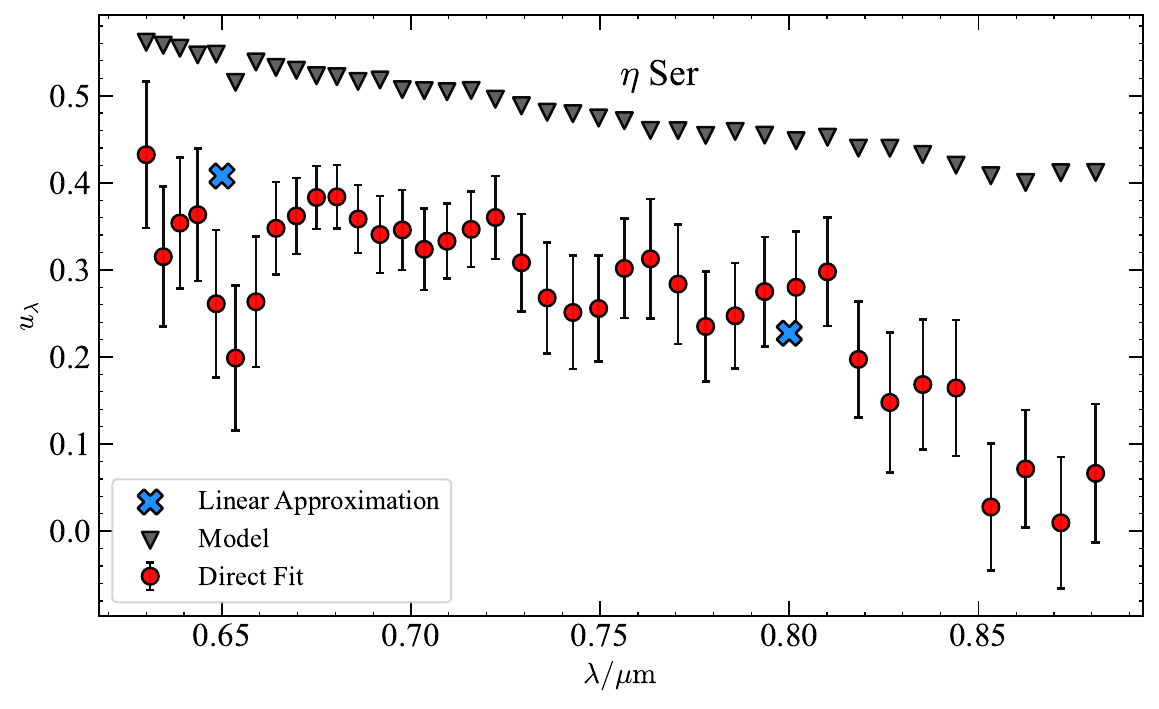}
    \end{minipage}

    \vspace{0.5cm}

    \begin{minipage}{0.32\linewidth}
        \centering
        \includegraphics[width=\linewidth]{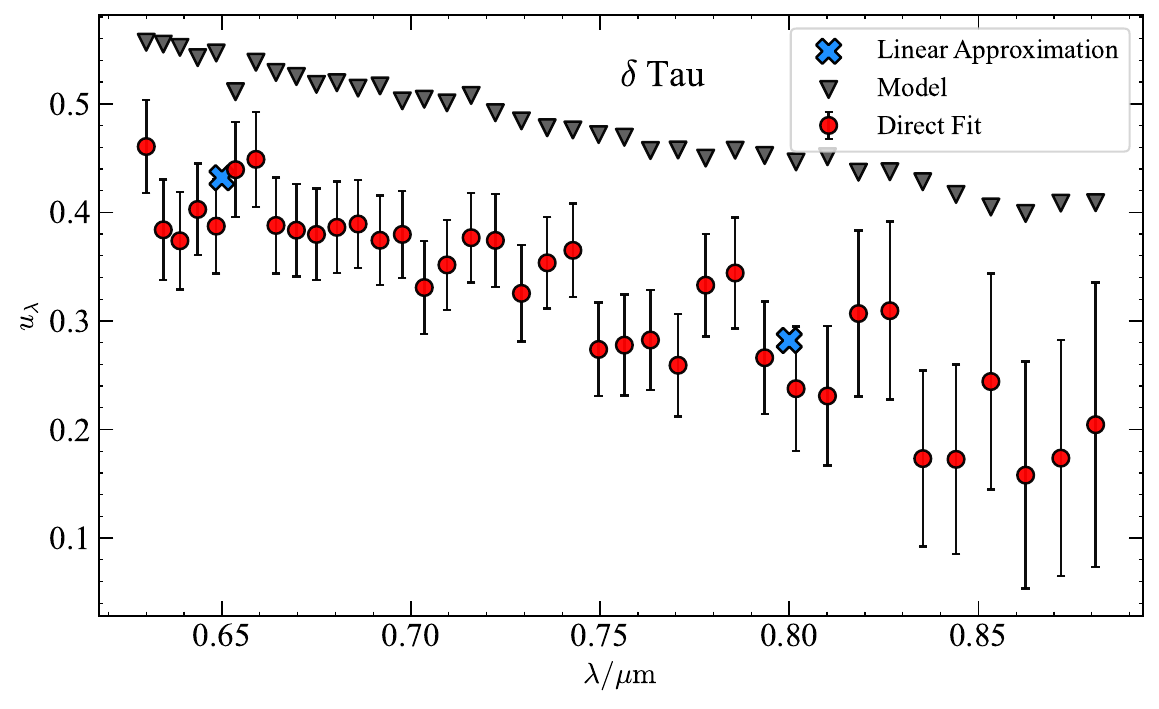}
    \end{minipage}
    \hfill
    \begin{minipage}{0.32\linewidth}
        \centering
        \includegraphics[width=\linewidth]{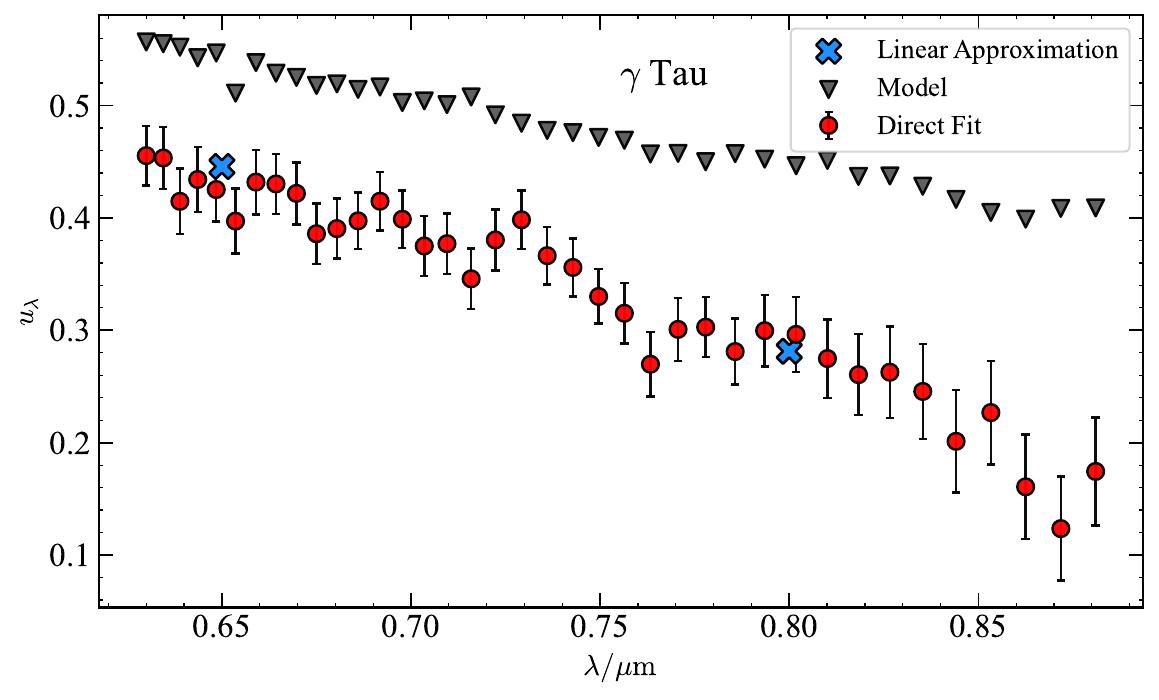}
    \end{minipage}
    \hfill
    \begin{minipage}{0.32\linewidth}
        \centering
        \includegraphics[width=\linewidth]{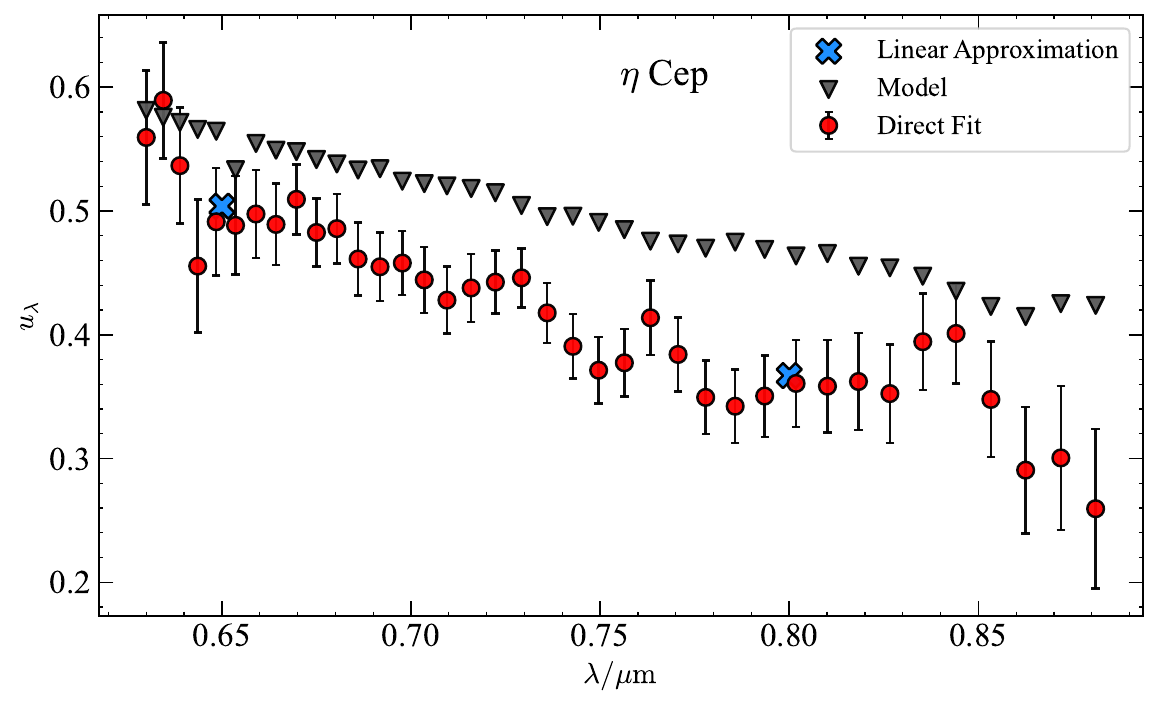}
    \end{minipage}

    \vspace{0.5cm}

    \begin{minipage}{0.32\linewidth}
        \centering
        \includegraphics[width=\linewidth]{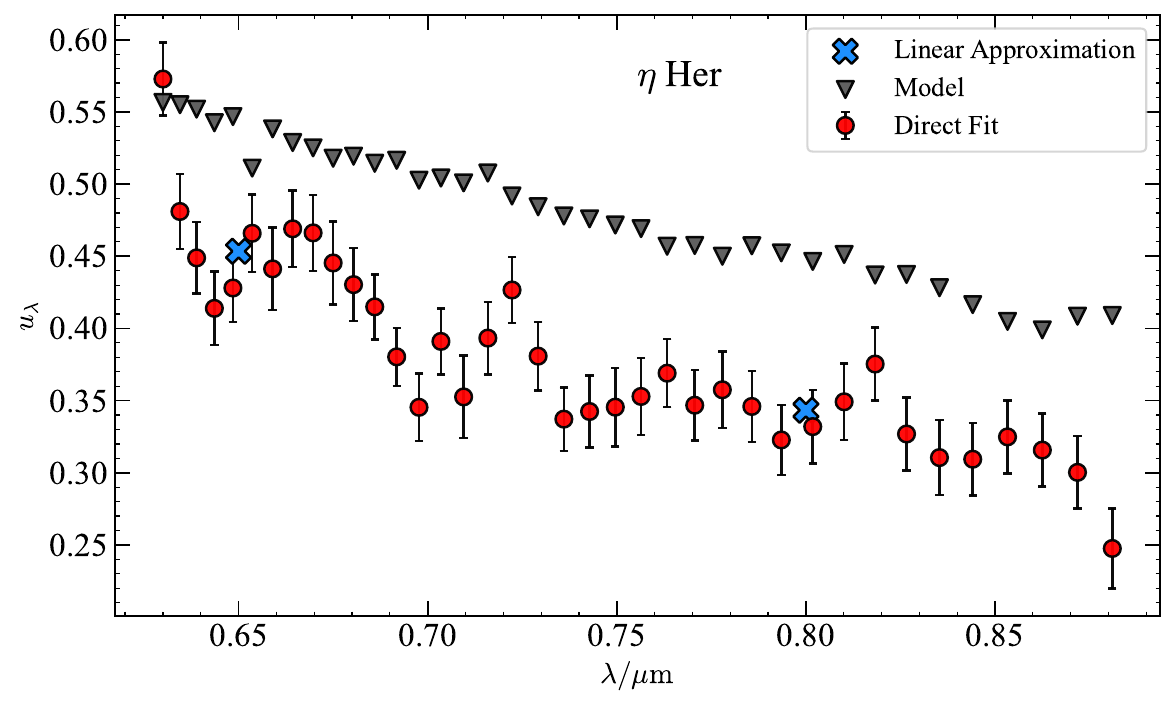}
    \end{minipage}
    \hfill
    \begin{minipage}{0.32\linewidth}
        \centering
        \includegraphics[width=\linewidth]{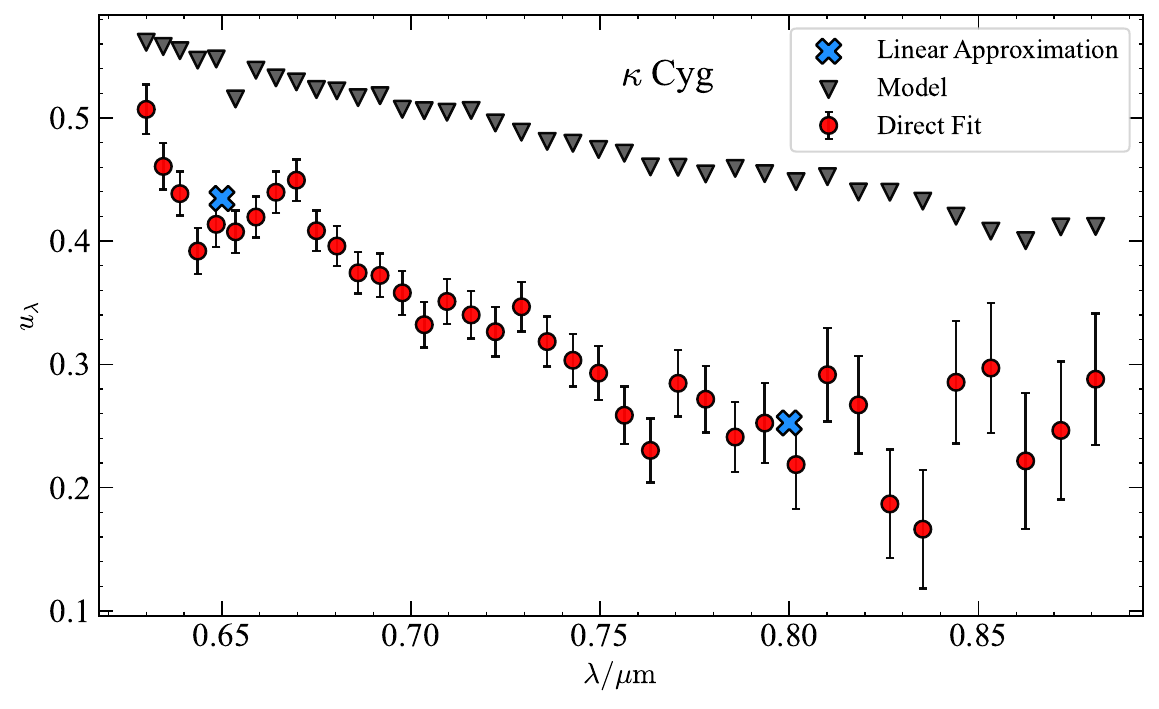}
    \end{minipage}
    \hfill
    \begin{minipage}{0.32\linewidth}
        \centering
        \includegraphics[width=\linewidth]{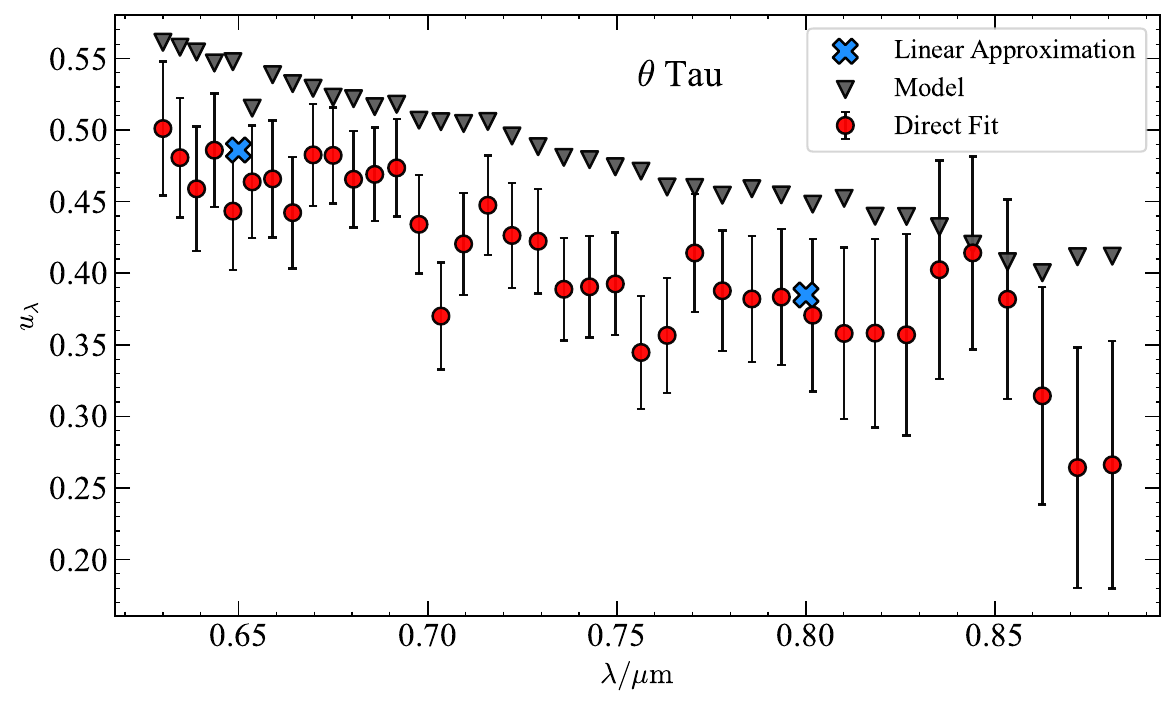}
    \end{minipage}

    \vspace{0.5cm}

    \begin{minipage}{0.32\linewidth}
        \centering
        \includegraphics[width=\linewidth]{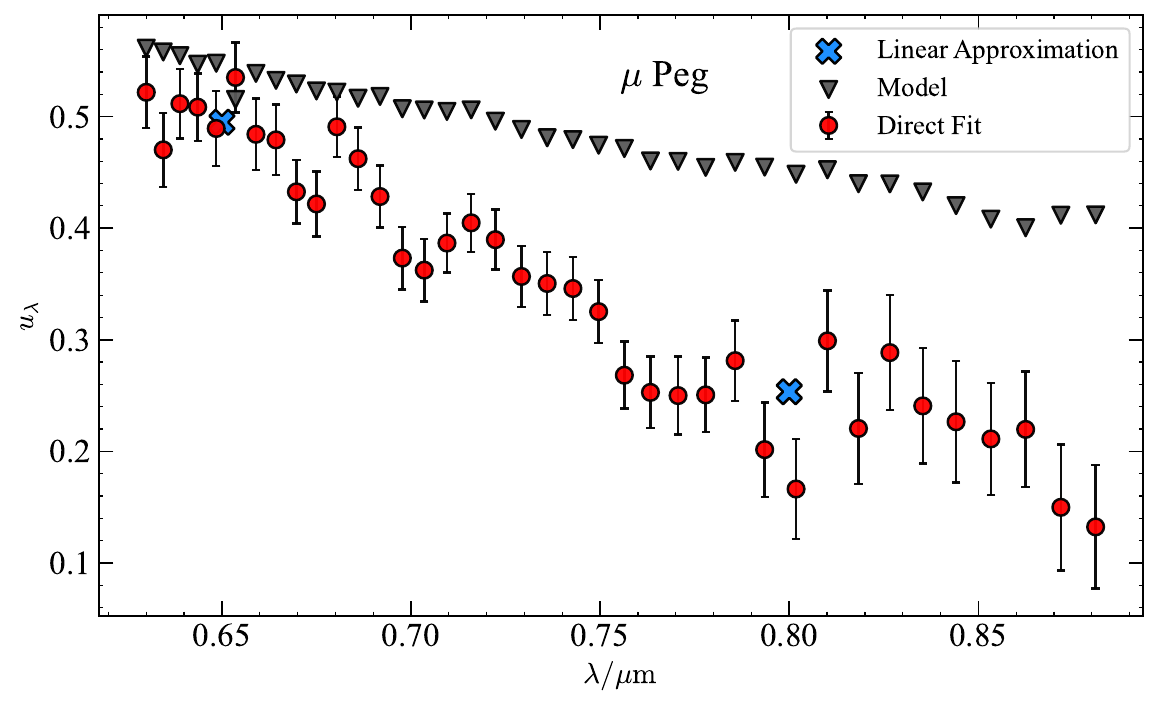}
    \end{minipage}
    \hfill
    \begin{minipage}{0.32\linewidth}
        \centering
        \includegraphics[width=\linewidth]{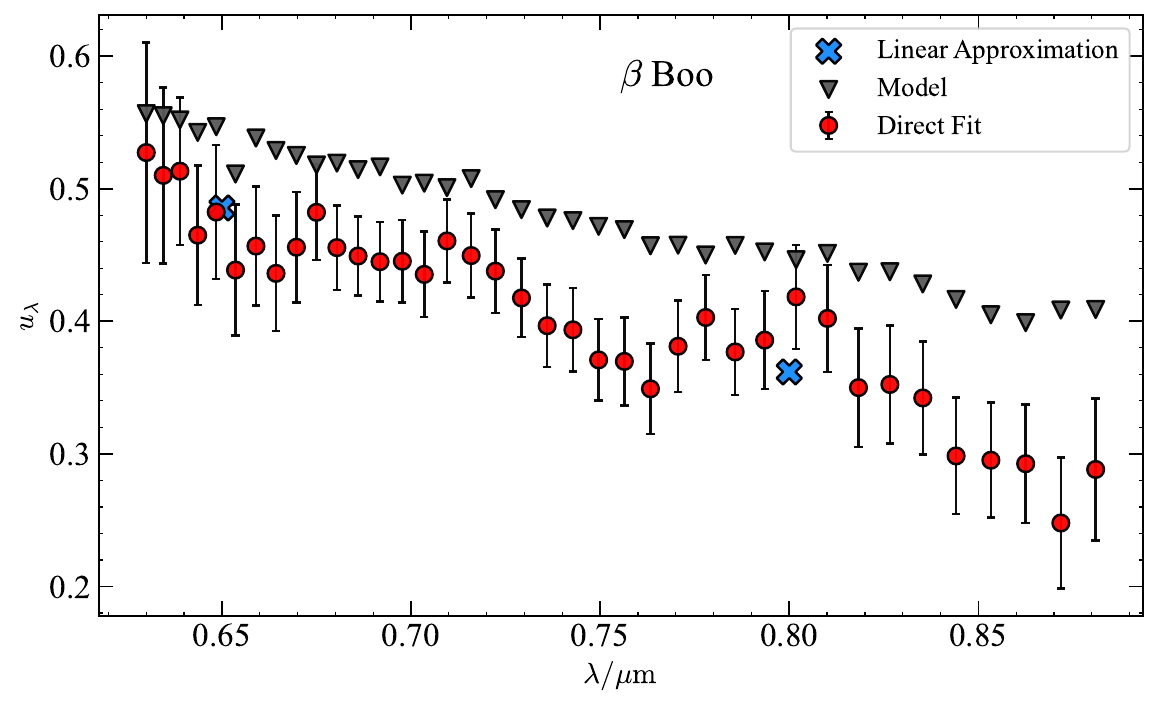}
    \end{minipage}
    \hfill
    \begin{minipage}{0.32\linewidth}
        \centering
        \includegraphics[width=\linewidth]{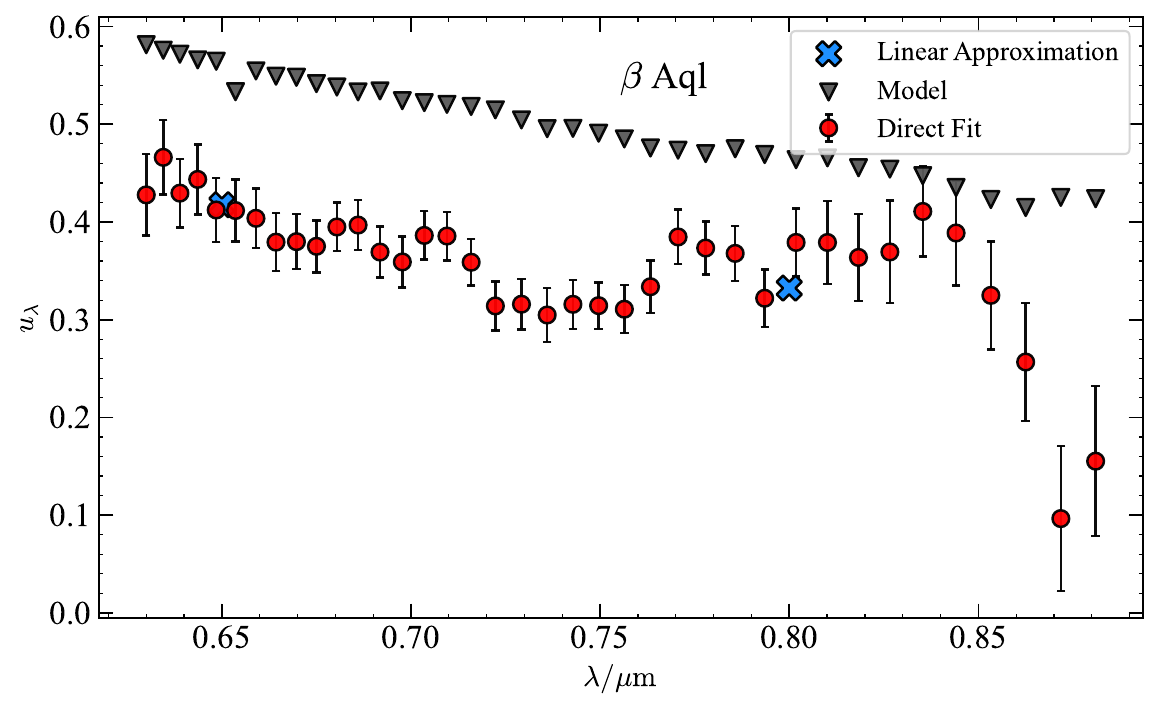}
    \end{minipage}

    \vspace{0.5cm}


\noindent
\makebox[\textwidth][c]{%
    \begin{minipage}{0.32\linewidth}
        \centering
        \includegraphics[width=\linewidth]{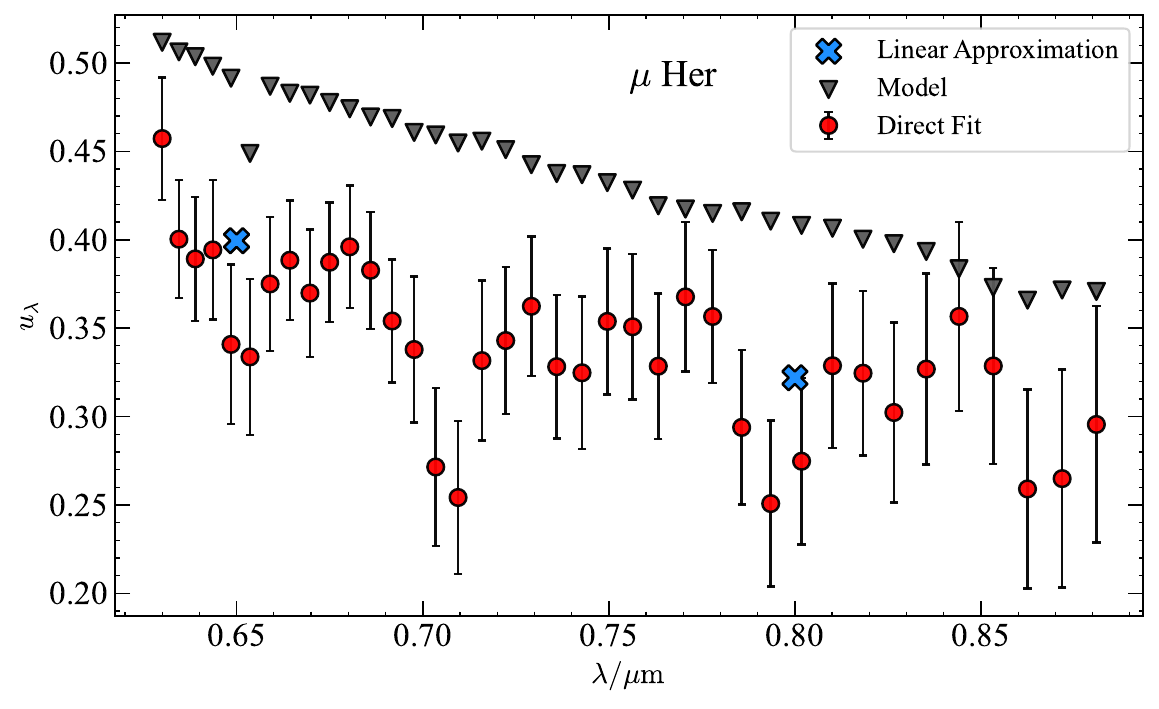}
    \end{minipage}%
    \hspace{0.5cm}%
    \begin{minipage}{0.32\linewidth}
        \centering
        \includegraphics[width=\linewidth]{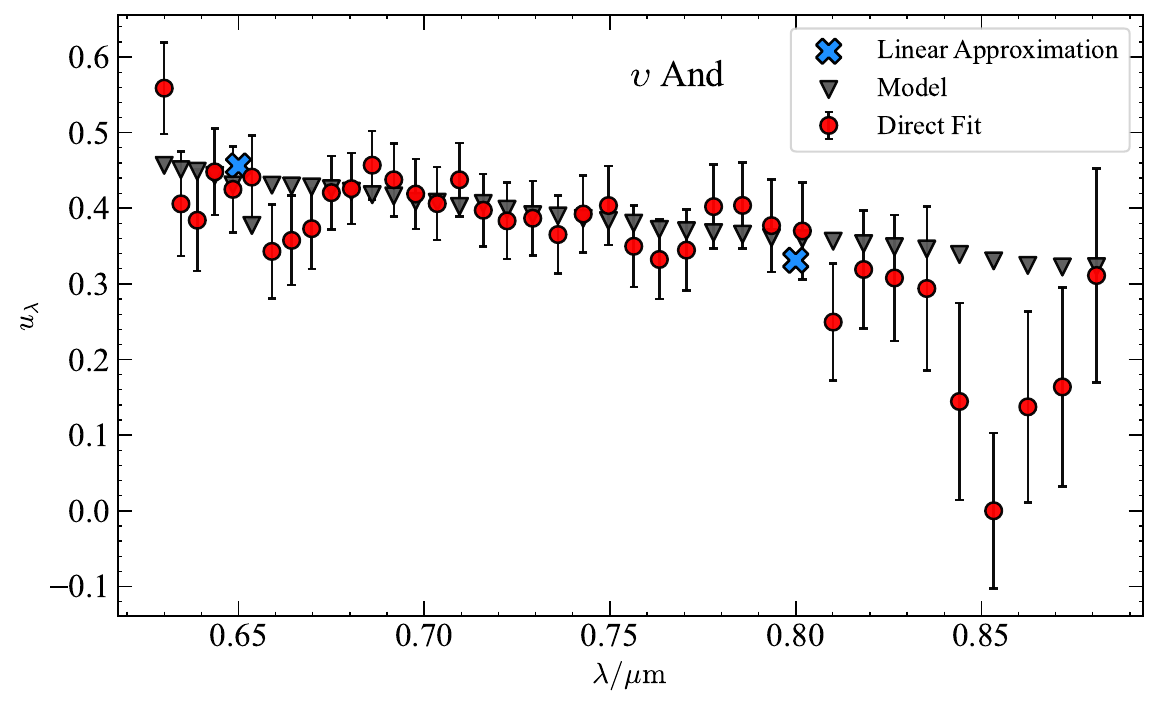}
    \end{minipage}%
}

\caption{LD coefficients versus wavelength: red circles mark the observed coefficients, grey triangles mark the modelled ones, and blue crosses show the obtained $u_R$ and $u_I$ with our linear approximation of wavelength dependence.}

\label{fig:linear}

\end{figure*}

In \figref{fig:linear}, we show the LD coefficients measured in all 38 PAVO wavelength channels for the 14 stars for which we could determine independent wavelength-dependent coefficients (red circles), together with the corresponding model values (grey triangles). The \(u_R\) and \(u_I\) values derived in \secref{sec:obs-interf} are shown as blue crosses. 

\AC{For 14 of the 18 stars, the data had sufficient S/N to fit the visibilities with a single $\theta_{\rm LD}$ shared between channels and an independent LD coefficient for each channel. This is possible because each star was observed on several nights, so every channel samples a range of projected baselines, and hence spatial frequencies, that extends beyond the first null of the visibility. Although the resulting per-channel coefficients are noisy (see \figref{fig:linear}), the wavelength dependence is well described by a linear relation, which we therefore adopted for the whole sample.}



\section{Synthetic Recovery Test}
\label{sec:synthetic_test}

To validate our use of a linear LD law to fit the observed visibilities, we performed synthetic recovery tests. We first generated four-parameter STAGGER CLV profiles for stars spanning a range of spectroscopic parameters, and then took the Fourier transforms to generate synthetic visibility data. We adopted representative baselines, uncertainties, and gaps based on our observations to mimic the PAVO data. Then we fitted the synthetic visibility data with the wavelength-dependent linear LD law (see \eqnref{eq:visibility_polynomial}) and compared the recovered parameters with the input values. We report the results in \tabref{tab:recovery_test}, where we also list the equivalent linear LD coefficients (see \secref{sec:res-interf} for details) corresponding to the input STAGGER CLV profiles.

Across the range of stellar parameters considered, we recovered the input angular diameter of $\theta_{\rm LD}=2$~mas within the uncertainties. We therefore find that the linear LD formalism is adequate to provide sufficiently accurate constraints on $\theta_{\rm LD}$ over the spatial-frequency range probed by our PAVO observations. The recovered LD coefficients are systematically greater than the input values, although they are within their $1\sigma$ uncertainties. This small bias would, if anything, increase the discrepancy between the observed and model LD coefficients presented in \figref{fig:ld_mod_obs} and \figref{fig:transit}.

\begin{table*}
\centering
\renewcommand{\arraystretch}{1.2}
\setlength{\tabcolsep}{8pt}
\begin{tabular}{c c c c c c c c}
\hline
$T_{\rm eff}$ (K) & $\log g$ & [Fe/H] & $u_R^{\rm mod}$ & $u_I^{\rm mod}$ & $u_R^{\rm recovered}$ & $u_I^{\rm recovered}$ & $\theta^{\rm recovered}$ (mas)\\
\hline
4500 & 2.5 & $-0.5$ & $0.62\pm0.01$ & $0.50\pm0.01$ & $0.66^{+0.05}_{-0.07}$ & $0.56^{+0.06}_{-0.09}$ & $2.005^{+0.015}_{-0.022}$\\
5000 & 3 & 0 & $0.55\pm0.02$ & $0.45\pm0.02$ & $0.60^{+0.05}_{-0.07}$ & $0.51^{+0.06}_{-0.06}$ & $2.004^{+0.015}_{-0.014}$\\
5777 & 4.44 & 0 & $0.47\pm0.01$ & $0.39\pm0.01$ & $0.54^{+0.07}_{-0.06}$ & $0.46^{+0.07}_{-0.06}$ & $2.006^{+0.016}_{-0.013}$\\
6000 & 4.5 & $-0.5$ & $0.44\pm0.01$ & $0.36\pm0.01$ & $0.48^{+0.08}_{-0.06}$ & $0.41^{+0.08}_{-0.07}$ & $2.002^{+0.017}_{-0.013}$\\
\hline
\end{tabular}

\caption{Recovery of $\theta_{\rm LD}, u_R, u_I$ from synthetic PAVO observations generated from four-parameter CLV profiles spanning different $T_{\rm eff}$, $\log g$, and [Fe/H], all with an input angular diameter of $\theta_{\rm LD}=2$~mas.}

\label{tab:recovery_test}
    
\end{table*}

\section{Visibilities modelled by Power Law}
\label{sec:power-law}

We repeated the analysis of \secref{sec:obs-interf} using a power law rather than a linear function to model the CLV profile in stars. The power law is given by
\begin{equation}
    I(\mu)=\mu^\alpha,
\end{equation}
which gives a visibility profile 
\begin{equation}
    V(x) = \Gamma\!\left(\nu+1\right)\, \frac{J_{\nu}(x)}{(x/2)^{\nu}},
\end{equation}
where $\nu=\alpha/2+1$. The values of \(\alpha\) inferred from models by fitting the intensity and visibility profiles were more similar to each other than was the case for the linear LD coefficients, suggesting that the power law better captures the non-linearity of the CLV. However, the power-law prescription introduced other difficulties.

We first fitted a wavelength-dependent $\alpha$, but upon performing the synthetic recovery test as in Appendix~\ref{sec:synthetic_test}, we always recovered a $\theta_{\rm LD}$ bigger by 1--1.5 per cent. Therefore, we used a single $\alpha$ for the whole PAVO wavelength range. We found that our $\theta_{\rm LD}$ measurements are $\sim0.7$ per cent larger than those presented in \tabref{tab:interf_res}. This is expected from the power law, which imposes \(I(0)=0\) at the limb and makes the CLV profiles darker at the limb by definition. Additionally, it results in a slightly higher $\chi^2_{\rm red}$ (also shown in fig. 6 of \citealt{Kervella2017} and fig. 2 of \citealt{Anugu2026}), so we retained the linear law for our main analysis. With the power-law fit, we find the same discrepancy that the modelled LD is stronger than the observations, most prominent for red giants with $T_{\rm eff}\sim5000$~K. The results using a power law are given in \tabref{tab:interf_res2}.

\begin{table}
    \centering
    \renewcommand{\arraystretch}{1.2} 
    \setlength{\tabcolsep}{6pt} 
    \begin{tabular}{ccccc}
        \hline
        Star & $\alpha$ & $\theta_{\rm LD}$/mas & $\alpha^{\rm mod}$ & $\theta_{\rm LD}^{\rm mod}$/mas\\
\hline
109 Her & $0.46^{+0.03}_{-0.02}$ & $2.969^{+0.010}_{-0.011}$ & $0.47\pm0.03$ & $2.969^{+0.010}_{-0.012}$ \\
$\mu$ Leo & $0.43^{+0.03}_{-0.03}$ & $2.738^{+0.014}_{-0.010}$ & $0.47\pm0.03$ & $2.755^{+0.009}_{-0.012}$  \\
46 LMi & $0.31^{+0.03}_{-0.02}$ & $2.499^{+0.019}_{-0.008}$ & $0.49\pm0.02$ & $2.564^{+0.014}_{-0.011}$  \\
$\delta$ Boo & $0.32^{+0.04}_{-0.02}$ & $2.727^{+0.017}_{-0.012}$ & $0.41\pm0.04$ & $2.756^{+0.011}_{-0.010}$  \\
$\epsilon$ Tau & $0.28^{+0.09}_{-0.03}$ & $2.505^{+0.040}_{-0.010}$ & $0.41\pm0.04$ & $2.553^{+0.012}_{-0.012}$  \\
$\eta$ Ser & $0.24^{+0.10}_{-0.05}$ & $2.843^{+0.046}_{-0.017}$  & $0.42\pm0.04$ & $2.909^{+0.011}_{-0.012}$ \\
$\delta$ Tau & $0.30^{+0.06}_{-0.06}$ & $2.214^{+0.024}_{-0.019}$ & $0.41\pm0.04$ & $2.254^{+0.010}_{-0.012}$ \\
$\gamma$ Tau & $0.31^{+0.08}_{-0.05}$ & $2.344^{+0.025}_{-0.017}$  & $0.41\pm0.04$ & $2.379^{+0.011}_{-0.011}$ \\
$\eta$ Cep & $0.36^{+0.05}_{-0.03}$ & $2.570^{+0.015}_{-0.006}$  & $0.43\pm0.03$ & $2.594^{+0.012}_{-0.010}$ \\
$\eta$ Her & $0.31^{+0.04}_{-0.03}$ & $2.473^{+0.015}_{-0.012}$  & $0.42\pm0.04$ & $2.505^{+0.009}_{-0.008}$  \\
$\kappa$ Cyg & $0.34^{+0.03}_{-0.03}$ & $2.149^{+0.012}_{-0.011}$  & $0.42\pm0.04$ & $2.175^{+0.008}_{-0.010}$  \\
$\theta$ Tau & $0.40^{+0.06}_{-0.05}$ & $2.096^{+0.022}_{-0.017}$  & $0.42\pm0.04$ & $2.101^{+0.010}_{-0.010}$ \\
$\mu$ Peg & $0.35^{+0.04}_{-0.06}$ & $2.445^{+0.016}_{-0.015}$ & $0.42\pm0.04$ & $2.472^{+0.010}_{-0.013}$  \\
$\beta$ Boo & $0.35^{+0.04}_{-0.05}$ & $2.472^{+0.015}_{-0.017}$ & $0.41\pm0.04$ & $2.492^{+0.013}_{-0.018}$  \\
$\xi$ Her & $0.32^{+0.04}_{-0.02}$ & $2.195^{+0.026}_{-0.009}$  & $0.42\pm0.04$ & $2.224^{+0.010}_{-0.010}$  \\
$\beta$ Aql & $0.30^{+0.05}_{-0.03}$ & $2.065^{+0.015}_{-0.011}$ & $0.43\pm0.03$ & $2.101^{+0.008}_{-0.009}$ \\
$\mu$ Her & $0.29^{+0.02}_{-0.03}$ & $1.934^{+0.005}_{-0.010}$ & $0.37\pm0.03$ & $1.954^{+0.009}_{-0.008}$  \\
$\upsilon$ And & $0.34^{+0.08}_{-0.04}$ & $1.104^{+0.003}_{-0.010}$ & $0.32\pm0.01$ & $1.101^{+0.006}_{-0.005}$  \\
        \hline
    \end{tabular}
\caption{The power law LD coefficients ($\alpha$), and angular diameters ($\theta_{\rm LD}$)  of the stars from direct fits and the 3D STAGGER model (denoted by the superscript ``mod'').}
    \label{tab:interf_res2}
\end{table}

\section{\'{E}chelle diagrams}
\label{sec:echelle}

We present the \echelle{} diagrams for the 8 stars in our sample that had asteroseismic data good enough for $\Delta\nu$ determination.

\begin{figure*}
    \centering

    \begin{minipage}{0.32\linewidth}
        \centering
        \includegraphics[width=\linewidth]{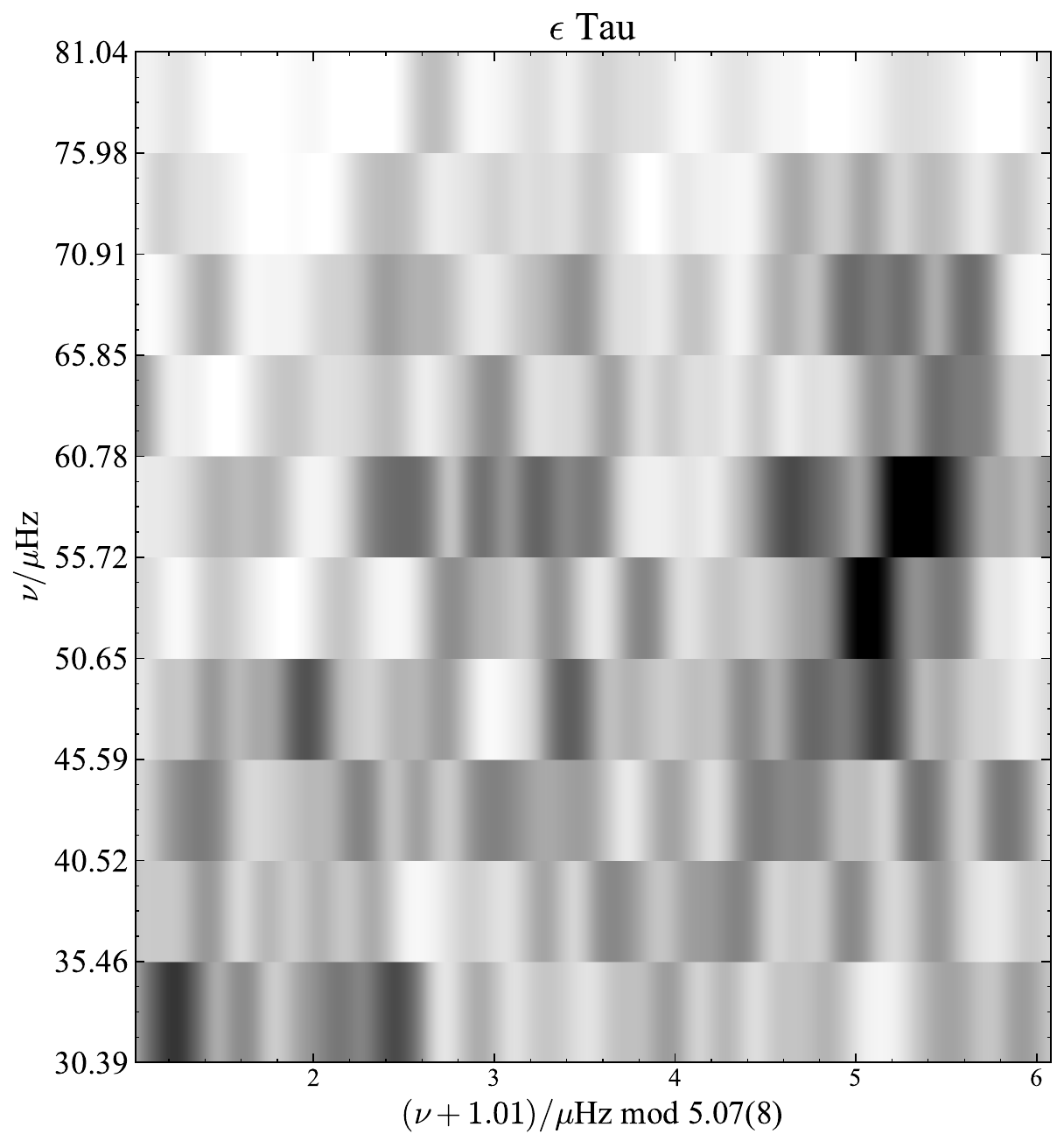}
    \end{minipage}
    \hfill
    \begin{minipage}{0.32\linewidth}
        \centering
        \includegraphics[width=\linewidth]{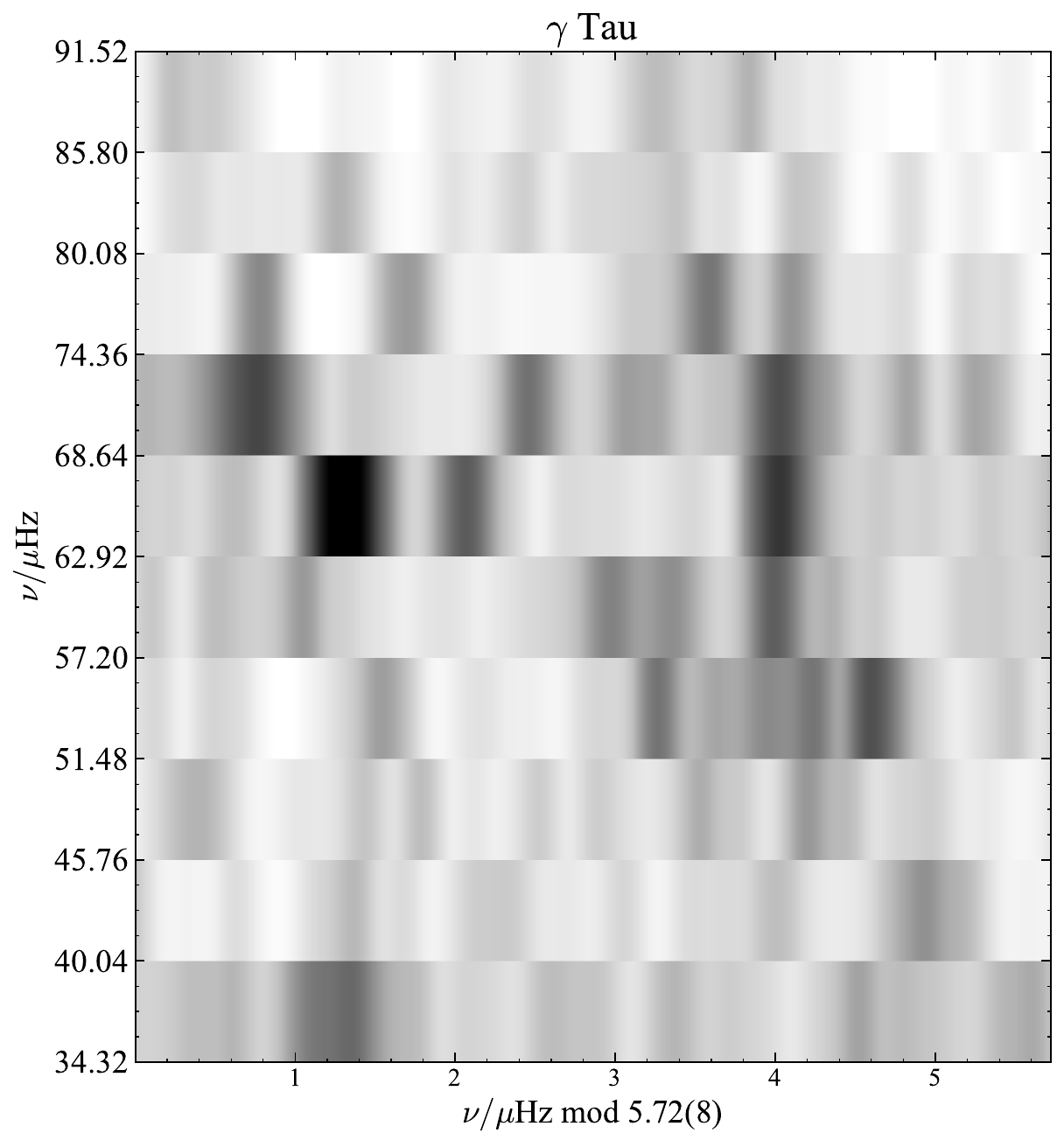}
    \end{minipage}
    \hfill
    \begin{minipage}{0.32\linewidth}
        \centering
        \includegraphics[width=\linewidth]{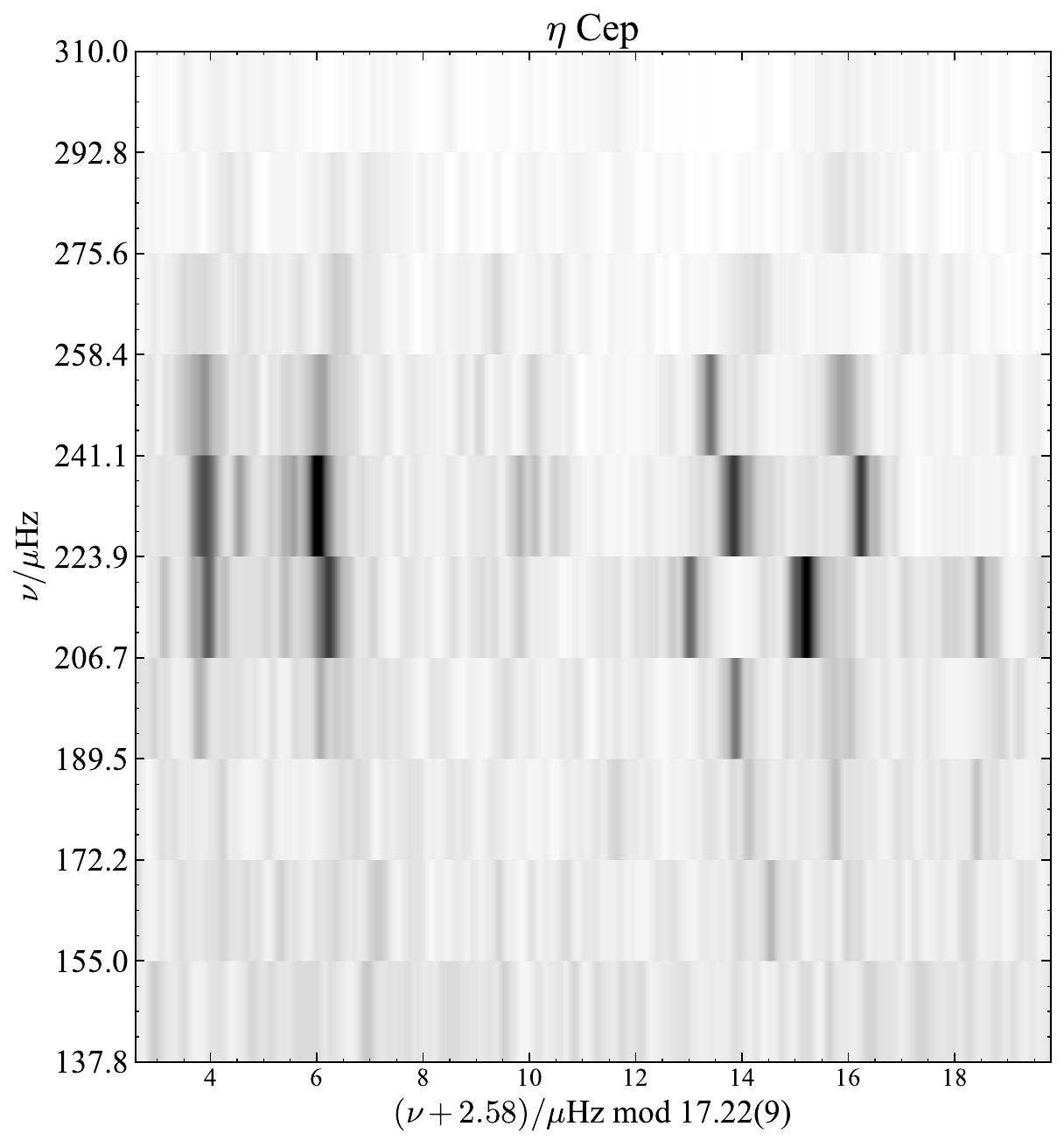}
    \end{minipage}

    \vspace{0.5cm}

    \begin{minipage}{0.32\linewidth}
        \centering
        \includegraphics[width=\linewidth]{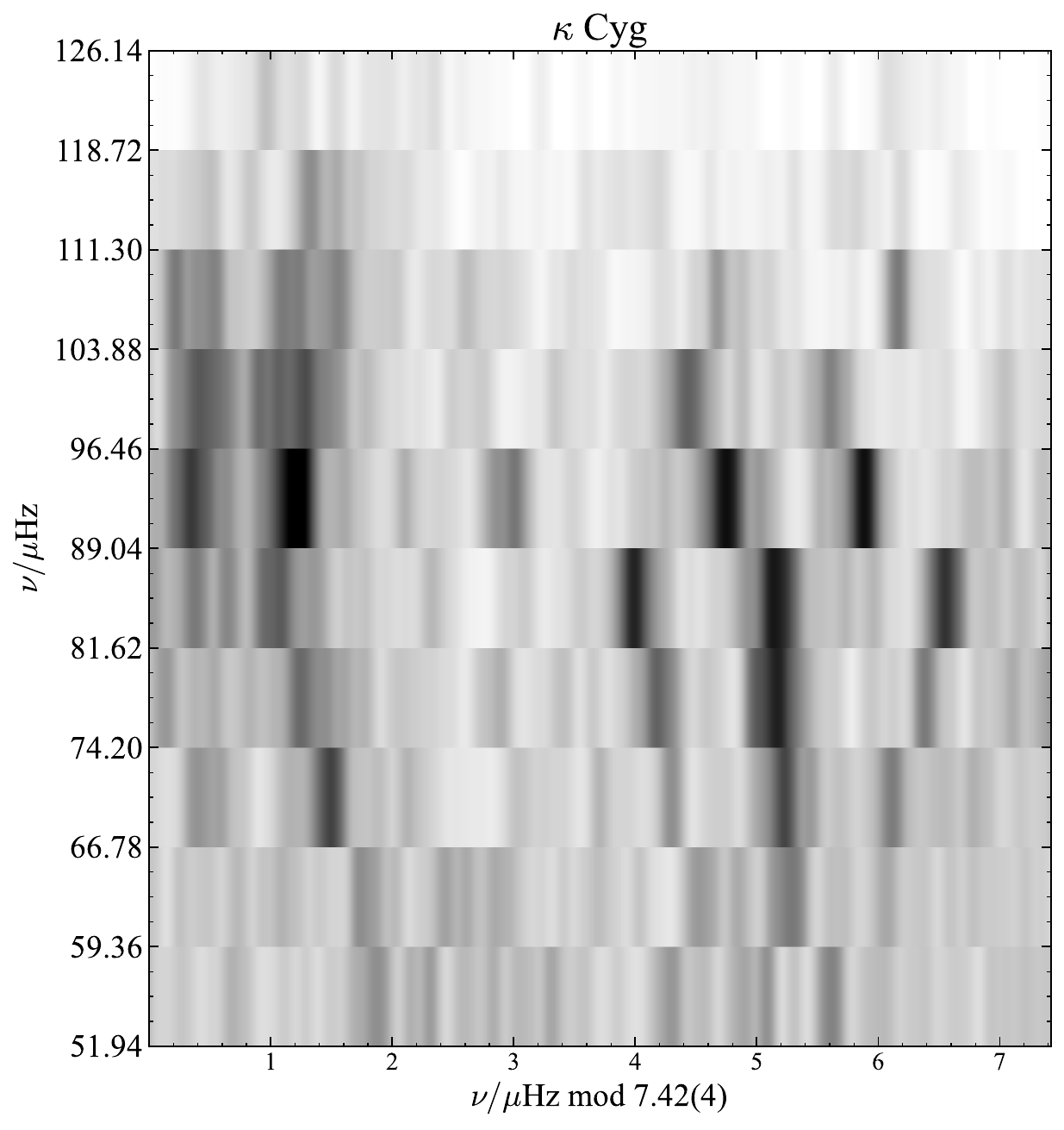}
    \end{minipage}
    \hfill
    \begin{minipage}{0.32\linewidth}
        \centering
        \includegraphics[width=\linewidth]{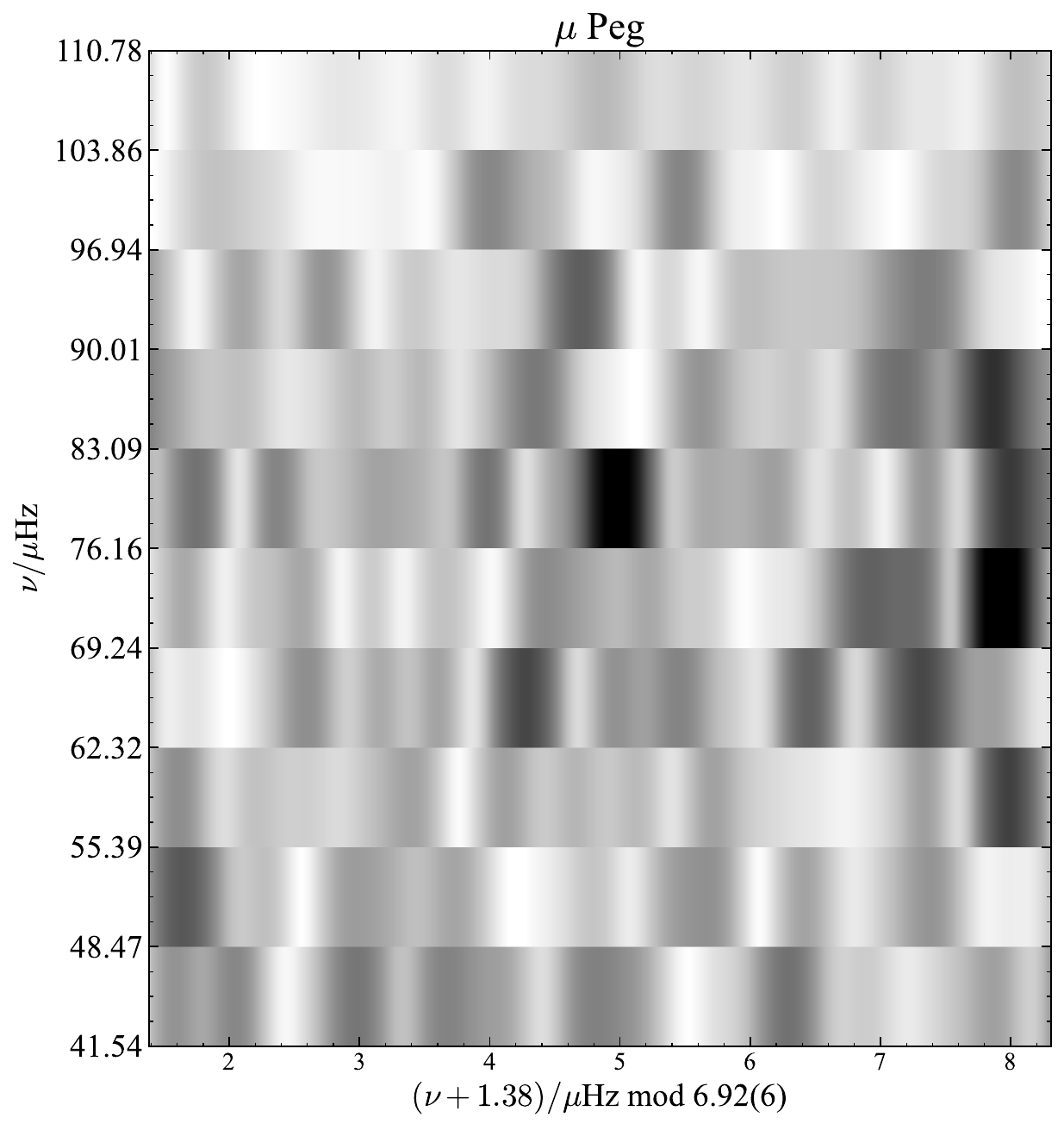}
    \end{minipage}
    \hfill
    \begin{minipage}{0.32\linewidth}
        \centering
        \includegraphics[width=\linewidth]{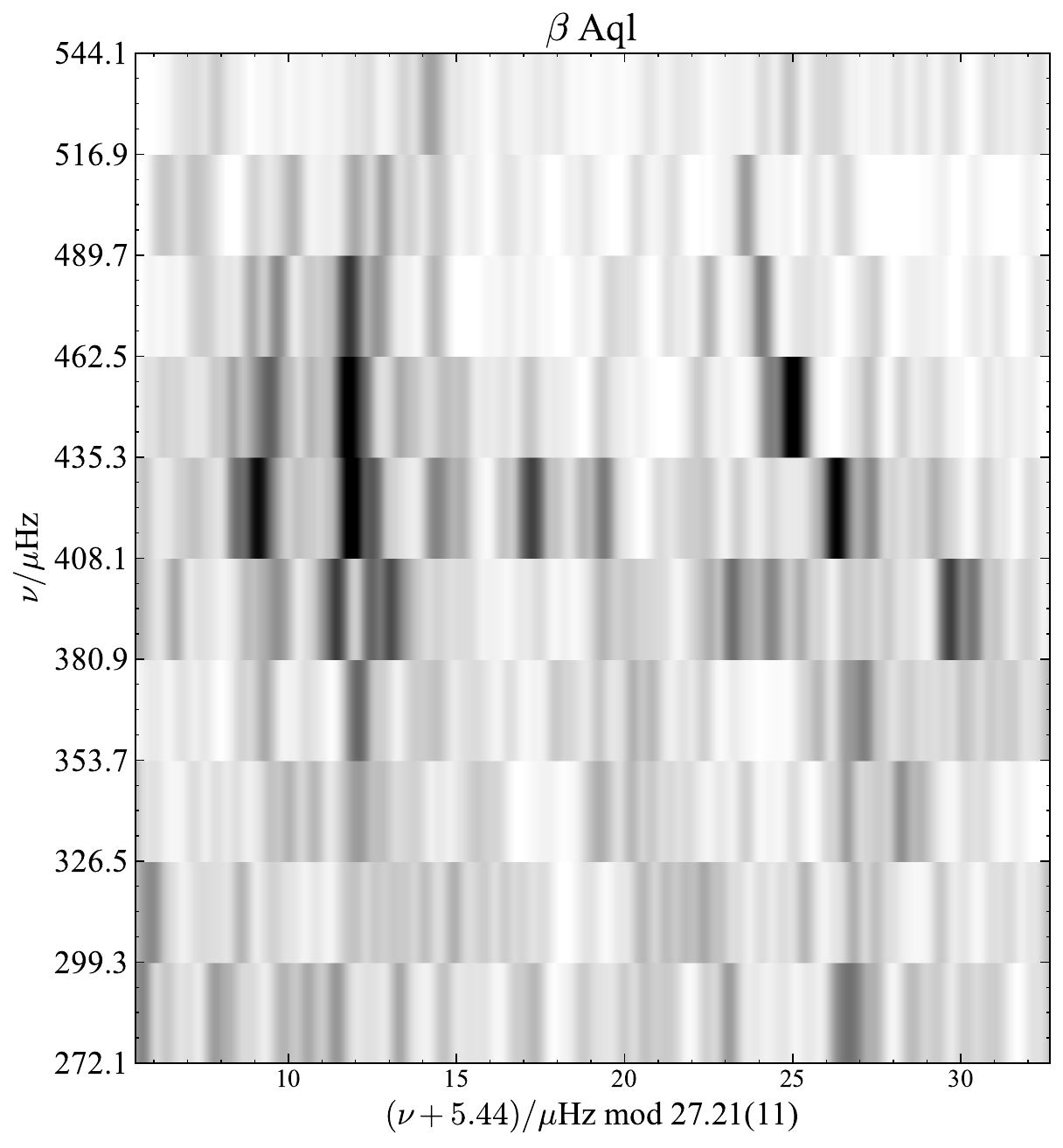}
    \end{minipage}

    \vspace{0.5cm}


\noindent
\makebox[\textwidth][c]{%
    \begin{minipage}{0.32\linewidth}
        \centering
        \includegraphics[width=\linewidth]{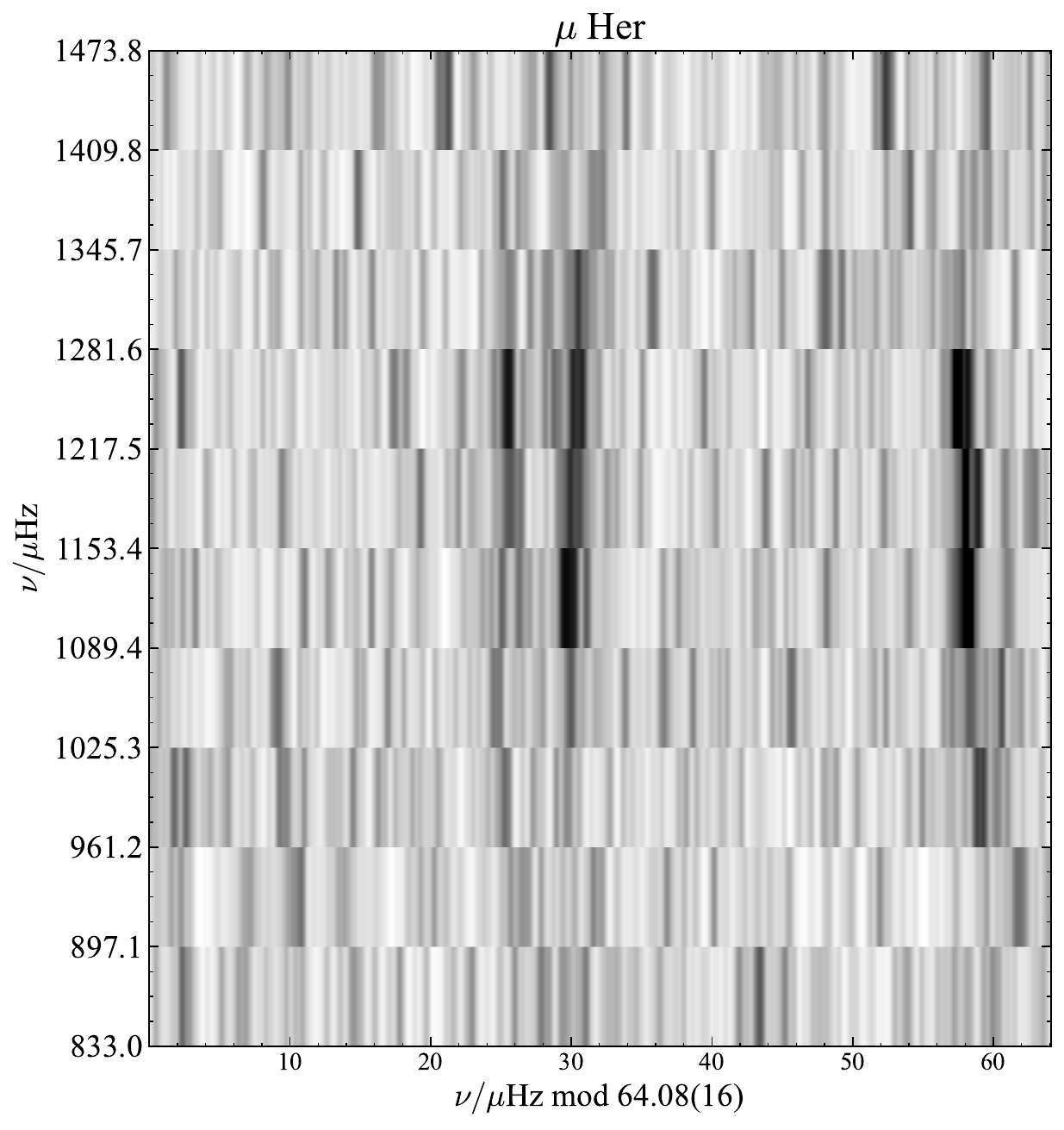}
    \end{minipage}%
    \hspace{0.5cm}%
    \begin{minipage}{0.32\linewidth}
        \centering
        \includegraphics[width=\linewidth]{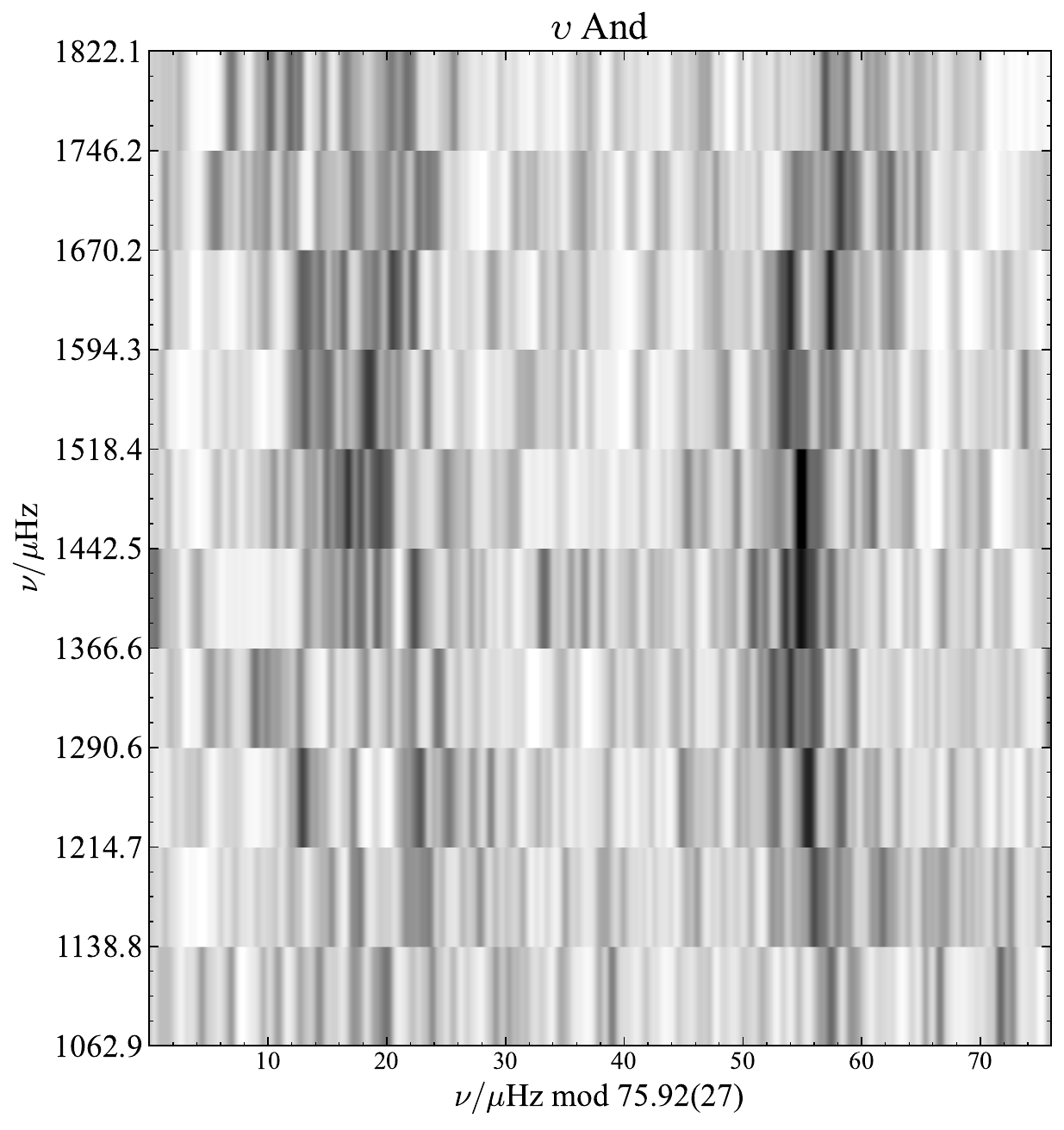}
    \end{minipage}%
}

\caption{The \echelle{} diagrams of the stars with detected $\Delta\nu$. Some of the \echelle{} diagrams have been horizontally shifted for better visualization.}

\label{fig:echelles}

\end{figure*}


\bsp	
\label{lastpage}
\end{document}